\documentclass[aps,nofootinbib,prb,reprint,superscriptaddress,longbibliography]{revtex4-2}
\usepackage{amsmath}
\usepackage{graphicx}
\usepackage{amsfonts}
\usepackage{color}
\usepackage{bm}
\usepackage{dsfont}
\usepackage{amssymb}
\usepackage{braket}
\usepackage{mathtools}
\usepackage{times}
\usepackage{enumerate}
\usepackage[colorlinks,linkcolor=blue,urlcolor=blue,citecolor=blue]{hyperref}
\usepackage{tikz}
\usetikzlibrary{quantikz2}
\newcommand{\bea}{\begin{eqnarray}}
\newcommand{\eea}{\end{eqnarray}}

\definecolor{yzcolor}{rgb}{0.85,0.4,0}

\begin{document}

\title{From Optical Noise to Fault-Tolerant Logical Gates in Photonic Quantum Computing}

\author{Jakub Garwo\l a$^\times$}
\email{jakub.garwola@mail.utoronto.ca}
\affiliation{Department of Physics and Centre for Quantum Information and Quantum Control, University of Toronto, 60 Saint George St., Toronto, Ontario, M5S 1A7, Canada}

\author{Xiang Zou$^\times$}
\email{xiang.zou@mail.utoronto.ca}
\affiliation{Department of Physics and Centre for Quantum Information and Quantum Control, University of Toronto, 60 Saint George St., Toronto, Ontario, M5S 1A7, Canada}

\author{Yuxuan Zhang}
\email{quantum.yxz@gmail.com}
\affiliation{Institute of Physics, Ecole Polytechnique Federale de Lausanne, Lausanne, Switzerland}
\affiliation{Department of Physics, Princeton University, Princeton, New Jersey, USA}
\affiliation{Department of Physics and Centre for Quantum Information and Quantum Control, University of Toronto, 60 Saint George St., Toronto, Ontario, M5S 1A7, Canada}
\affiliation{Vector Institute, W1140-108 College Street, Schwartz Reisman Innovation Campus, Toronto, Ontario M5G 0C6, Canada}

\author{Dvira Segal}
\email{dvira.segal@utoronto.ca}
\affiliation{Department of Chemistry,
University of Toronto, 80 Saint George St., Toronto, Ontario, M5S 3H6, Canada}
\affiliation{Department of Physics and Centre for Quantum Information and Quantum Control, University of Toronto, 60 Saint George St., Toronto, Ontario, M5S 1A7, Canada}

\def\thefootnote{$\times$}\footnotetext{These authors contributed equally to this work. }

\date{\today}

\begin{abstract}
In fault-tolerant measurement-based quantum computation, logical qubits can be encoded as topological defects in a three-dimensional cluster state, and logical gates are implemented by manipulating these defects. While previous studies have established fault-tolerance thresholds for photonic quantum memories, noise benchmarks of a complete defect-based gate set under noise have not been explored.
Here, we extend a physics-informed noise model for physical qubits encoded in Gottesman--Kitaev--Preskill states and derive the measurement error probabilities as functions of a single noise parameter. We compile the Clifford logical gates on the Raussendorf--Harrington--Goyal lattice, including a phase gate without magic states, outline how a non-Clifford gate can be added by state injection, verify the logical action of the Clifford gates, and simulate the Clifford gates under this noise. 
Assuming noiseless temporal boundaries and a computational depth that grows with the lattice size, we obtain a fault-tolerance threshold of the quantum memory of approximately $18.2$~dB in the noise parameter per optical element. 
At $21.4$~dB,  we estimate that achieving a logical error probability per gate of $10^{-6}$  in the $\bar X$ sector for a gate spanning ten measurement layers requires  a lattice size $d=21$, corresponding to approximately $3.2\times10^3$ physical qubits per logical qubit. This estimate does not account for $\bar Z$ errors, whose code distance remains fixed in our construction.
By connecting physical optical noise to logical gate performance and resource requirements, our results provide a quantitative framework for assessing the feasibility and guiding the development of fault-tolerant photonic quantum processors.
\end{abstract}

\maketitle

\section{Introduction}\label{sec:intro}

Quantum computers promise substantial speedups for a wide range of computational problems~\cite{Montanaro_2016,Dalzell_2025}. The most prominent examples are prime factorization~\cite{Shor_1997,Gidney_2021,Gidney_2025} and the simulation of quantum many-body systems~\cite{Feynman_1982,Lloyd_1996,Childs_2018,Daley_2022,zhang_2024_sequential_cqed,zhang_2025_nonhermitian}, which underpins applications in chemistry~\cite{Aspuru_Guzik_2005,Kassal_2011,Reiher_2017,Cao_2019,McArdle_2020,Lee_2021}, materials science~\cite{Babbush_2018,Bauer_2020,Alexeev_2024,niu_2022_holographic,zhang_2022_thermal}, and high-energy physics~\cite{Jordan_2012,Bauer_2023}. Beyond these, quantum algorithms have been proposed for unstructured search~\cite{grover1996fastquantummechanicalalgorithm}, optimization~\cite{Farhi_2014,Abbas_2024,zhang_2021_qaoa}, linear algebra~\cite{Harrow_2009}, machine learning~\cite{Biamonte_2017,zhang_2026_qml_compilation}, and finance~\cite{Herman_2023}. However, resource estimates for leading applications call for billions of logical operations~\cite{Reiher_2017,Gidney_2021,Lee_2021,Babbush_2021,Beverland_2022}, far beyond what unencoded physical qubits can reliably support. Realizing this potential therefore requires fault-tolerant architectures that encode quantum information in error-correcting codes and process it through logical operations on the encoded qubits~\cite{shor_1996_ft,kitaev_2003_anyons}. Provided the physical error rate lies below a threshold, such architectures can suppress logical errors by increasing the code distance to the level required for reliable computation~\cite{aharonov_benor_1997,knill_laflamme_zurek_1998}.

Measurement-based quantum computing (MBQC)~\cite{PhysRevLett.86.5188} offers a compelling alternative to the standard circuit model. Rather than executing a sequence of unitary operations on a static data register, MBQC processes information by performing adaptive, single-qubit measurements on a highly entangled resource state~\cite{briegel_raussendorf_2001,PhysRevA.68.022312}. This paradigm suits hardware platforms in which two-qubit deterministic gates are difficult to engineer~\cite{PhysRevApplied.23.034036, PhysRevResearch.6.043143}. 
The most notable example is photonics, where entangling operations between photons using passive linear optics are generally probabilistic~\cite{knill_laflamme_milburn_2001,browne_rudolph_2005,kok_2007_loqc_review,bartolucci_2023_fbqc,PhysRevLett.130.110602,niu_2023_repeaters}. MBQC shifts the computational burden from active real-time quantum control to preparation of the initial state and to classical feed-forward processing~\cite{PhysRevA.74.052310,browne_generalized_2007}.

Although universal MBQC can be achieved using two-dimensional cluster states~\cite{PhysRevLett.86.5188,vandennest_2006_universal,jozsa2005introductionmeasurementbasedquantum}, topological fault tolerance with a local resource state is naturally obtained in three dimensions~\cite{raussendorf_harrington_goyal_2006_ftoqc,raussendorf_harrington_goyal_2007}, for example with the Raussendorf--Harrington--Goyal (RHG) lattice~\cite{raussendorf_harrington_goyal_2006_ftoqc,raussendorf_harrington_goyal_2007,PhysRevLett.98.190504}, which natively supports topological quantum error correction (TQEC)~\cite{kitaev_2003_anyons,dennis_kitaev_landahl_preskill_2002,bombin_martin_delgado_2007_homological,PhysRevA.73.062303}. The lattice realizes a (2+1)-dimensional spacetime code, in which space-like plaquettes and time-like checks are treated on the same footing~\cite{dennis_kitaev_landahl_preskill_2002,raussendorf_harrington_goyal_2006_ftoqc}. Logical qubits are encoded as pairs of topological defects, which are macroscopic tubes of modified measurement bases that propagate through the lattice.
Logical gates are implemented through the manipulation of these defects, including braiding these defect tubes~\cite{raussendorf_harrington_goyal_2007,fowler_goyal_2009_topological_cluster,Tournaire2026dlatticedefect}. This is an alternative to lattice surgery on planar code patches~\cite{horsman_fowler_devitt_vanmeter_2012,fowler_gidney_2018_lattice_surgery,litinski_2019_game}. A topological gate set for fusion-based photonic architectures was compiled in Ref.~\cite{bombin_2023_logical_blocks}.

Photonic platforms are particularly well-suited for realizing such large-scale 3D cluster states~\cite{bourassa_blueprint_2021,PRXQuantum.2.040353,bartolucci_2023_fbqc}. When physical qubits are encoded in continuous-variable (CV) Gottesman--Kitaev--Preskill (GKP) states of light~\cite{gottesman_kitaev_preskill_2001,menicucci_2014_fault_tolerant_cv}, entanglement can be generated deterministically with Gaussian operations, beam splitters, and optical delay lines~\cite{Asavanant2019,Larsen2019,PRXQuantum.2.040353}. Deterministic entanglement reduces the need for fast, coherent switching. Furthermore, the robust room-temperature operation of optical fibers and the availability of high-efficiency homodyne detectors make photonic platforms a prime candidate for scalable fault tolerance.

Experimentally, the main building blocks of this approach have so far been demonstrated separately. Deterministic CV cluster states have progressed from one-dimensional time-domain-multiplexed chains \cite{Yokoyama2013, Yoshikawa2016} to two-dimensional lattices \cite{Asavanant2019, Larsen2019}. A CV cluster state with three-dimensional connectivity was recently generated in the time-frequency modes of ultrafast light \cite{Roh25}. GKP states have been prepared in trapped ions and superconducting circuits \cite{Fluhmann2019, CampagneIbarcq2020, Sivak2023}, and more recently in propagating light \cite{Konno2024} and on an integrated silicon-nitride chip \cite{Larsen2025}. A modular photonic machine has also combined squeezed-light sources, photon-number-resolving detection, and real-time feed-forward to entangle 86.4 billion modes across separate chips and to run a distance-2 repetition code with real-time decoding \cite{AghaeeRad2025}. No experiment has yet combined GKP states of fault-tolerant quality with a 3D cluster state. The full RHG computation therefore remains a theoretical program. It requires preparing a sufficiently large 3D cluster, encoding logical qubits as defects, braiding them to implement logical gates, continuously extracting and decoding syndrome information, and showing that logical errors are suppressed as the lattice grows.

On the theory side, several architectures embed GKP qubits in CV cluster states and express fault-tolerance thresholds in terms of the required squeezing \cite{Fukui2018, bourassa_blueprint_2021, PRXQuantum.2.040353, Andersen-PRX21}. Larsen \textit{et al.}~\cite{Andersen-PRX21} proposed a 3D cluster-state architecture in which gates are implemented by gate teleportation. They simulated it with the surface-GKP code, including noise from finite GKP squeezing and gate noise from finite squeezing of the cluster state, and found a squeezing threshold of 12.7~dB. Their simulation, however, covered only a logical memory, i.e., the identity gate. Clifford gates by braiding or lattice surgery, and non-Clifford gates by magic-state injection, were discussed but not simulated. Tzitrin \textit{et al.}~\cite{PRXQuantum.2.040353} removed the need for inline squeezing and reconfigurable optics, and combined finite squeezing with uniform photon loss in their threshold estimates. Later proposals reduced the squeezing threshold to about 10~dB using hybrid cluster states of GKP qubits and squeezed states \cite{Du2025}, or introduced magic-state generation protocols for switchless photonic architectures \cite{Renault2025}. To our knowledge, the performance of individual logical gates implemented by defect braiding on a noisy photonic RHG lattice has not been simulated, and it is not known how their logical error probabilities compare with those of a memory. In particular, it is unclear how the manipulation of topological defects affects the protection of encoded quantum information and how the error probabilities of logical gates compare with those of a quantum memory. This is the gap that we address in this work.

In this work, we analyze the proposed protocol and implementation of fault-tolerant logical gates via 3D lattice defects braiding in a state-of-the-art photonic architecture. We extend a comprehensive, physics-informed noise model of Ref.~\cite{PhysRevLett.130.110602} that maps realistic continuous-variable imperfections, such as finite GKP squeezing ($\Delta$)~\cite{tzitrin_2020_approximate_gkp}, noisy squeezing, and controlled phase (CZ) operations onto basis-dependent measurement error probabilities $e_X$, $e_Y$, and $e_Z$ on the cluster-state graph.
For simplicity, we characterize the elementary noise channels by a common effective noise parameter, $\sigma_0$. We compile the Clifford gates into defect measurement patterns, outline how the $T$ gate can be added by magic-state injection~\cite{bravyi_kitaev_2005_magic}, and simulate the Clifford gates through the complete TQEC cycle with minimum-weight perfect matching~\cite{edmonds_1965,higgott_pymatching_2022,higgott_gidney_sparse_blossom_2025}. We determine the fault-tolerance threshold of the quantum memory from the scaling of its logical error probability with the lattice size $d$, and we express it both as a value of the noise parameter and in decibels. We benchmark each gate against a memory operation of the same depth on the same lattice. We verify the logical action of every gate exactly at zero noise from the full logical channel or in both conjugate bases. This is indispensable, because a pattern that measures and re-prepares its qubits reproduces perfect single-basis fidelity while destroying the encoded state.
Finally, we estimate the number of physical qubits required to reach a target logical error probability, which gives a performance baseline for scalable photonic processors.

The paper is organized as follows. Section~\ref{sec:MBQC} reviews measurement-based quantum computation and fixes the notation. Section~\ref{sec:noise_model} derives the photonic noise model. Section~\ref{sec:error_correction} reviews topological error correction on the RHG lattice and the defect encoding of logical qubits. Section~\ref{sec:mbqc_model} specifies the compilation of the gate library and the two-basis verification protocol. Section~\ref{sec:theory_fidelity} derives leading-order error budgets for every gate, and Sec.~\ref{sec:results} reports the Monte Carlo benchmarks. These include the threshold fits of the memory, the comparison of each gate with its matched memory, and the first noisy benchmark of the magic-state-free phase gate. Section~\ref{subsec:overhead} gives the resource overhead and Sec.~\ref{sec:discussion} concludes. Appendices~\ref{app:noise_model} to \ref{app:notation} provide detailed information on the noise model, the RHG lattice cluster state, and the theory of topological QEC. Table~\ref{tab:notation} in App.~\ref{app:notation} collects the recurring symbols of the paper, grouped by the sections that introduce them.

\section{Measurement-based 
quantum computer: Formalism}
\label{sec:MBQC}

In this section, we review the core ideas behind MBQC and introduce the notation used in the rest of the paper. Let us denote by $G=(V,E)$ a graph with a set of vertices $V$ and a set of edges $E$. We partition the set of vertices as $V = I \cup B \cup O$, where we  refer to $I$ as the set of inputs, $B$ the set of bulk nodes, and $O$ the set of outputs. We define a cluster state on $G$ with input state $|\psi_{\text{in}}\rangle$ on $I$ as 
\begin{equation}
    |\psi_G\rangle = \prod_{(i,j)\in E} \text{CZ}_{i,j} \Big(|\psi_{\text{in}}\rangle_I \otimes \bigotimes_{v\in V\setminus I} |+_v\rangle\Big).
    \label{eq:cluster}
\end{equation}
The inputs are entangled with the rest by the same CZ gates, and for $|\psi_{\text{in}}\rangle=|+\rangle^{\otimes|I|}$ this is the usual graph state. For every $v\notin I$, this state is stabilized by
\bea
K_v = X_v \prod_{w\in \text{nbh}(v)}Z_w, \,\,\,\,\,\,
K_v |\psi_G\rangle = |\psi_G\rangle,
\eea
where $\text{nbh}(v)$, the neighborhood of $v$, 
is the set of vertices adjacent to $v$ in $G$.
We now define a measurement pattern by choosing projection operators on all qubits in $O^c$ (complement set to the output qubits). We denote such a choice by $M = \prod_{v\in O^c} M_v^{\lambda(v)}$, where $\lambda(v)$ denotes the  measurement basis for qubit $v$.

For a measurement pattern implementing a deterministic unitary gate $U_g$ between input and output registers of equal dimension, $\dim \mathcal{H}_I=\dim \mathcal{H}_O$, the normalized output state conditioned on the measurement pattern $M$ encodes a gate $g$ on the Hilbert space of the input qubits according to 
$|\psi_{\text{out}}\rangle = U_\Sigma U_g |\psi_{\text{in}}\rangle$, where $|\psi_{\text{in}}\rangle$ is the state of the input qubits before the measurement, $|\psi_{\text{out}}\rangle$ is the state of the output qubits after the measurement, $U_g$ is the desired unitary logical operation that we want to encode with $M$, and $U_\Sigma$ is the so-called byproduct operator, which 
arises from the intrinsic randomness of the measurement outcomes and, in general, depends on the outcomes of measurements performed on the qubits in  $O^c$. 

One counteracts the effect of $U_\Sigma$, making the computation deterministic, by using conditional Pauli corrections. For a measurement of vertex $v$ in basis $\lambda(v)$ with outcome $s_v\in{0,1}$, the correction operator is given by
\begin{equation}
    M_v^{\lambda(v)} \rightarrow X^{s_v}_{g(v)\cap \{w:w>v\}} Z^{s_v}_{\text{Odd}(g(v))\cap\{w:w>v\}} M_v^{\lambda(v)},\label{eq:adaptive_measurement}
\end{equation}
where a set-valued subscript denotes a product of the corresponding Pauli operators ($X_A=\prod_{w\in A}X_w$). Here, $\text{Odd}(A)=\{w\in V : |\text{nbh}(w)\cap A| \text{ odd}\}$ is the odd neighborhood of a set $A$, and the pair $(g,>)$ defines the Pauli flow~\cite{browne_generalized_2007}, consisting of a generalized flow $g$ (assigning to each measured qubit $v$ a correcting set $g(v)\subseteq V$) and a partial order $>$ on $G$. This scheme essentially amounts to applying a series of single-qubit gates after each measurement, or equivalently, tracking the cumulative correction that has to be carried out on the output qubits after the measurements. 
With measurement-dependent byproducts treated in this way, the computation becomes deterministic, and in the absence of physical noise, the output realizes the desired transformation,
\bea|\psi_{\text{out}}\rangle = U_g |\psi_{\text{in}}\rangle.\eea 

In this work, we choose $G$ to be the RHG lattice~\cite{raussendorf_harrington_goyal_2006_ftoqc,raussendorf_harrington_goyal_2007}, with $(s_1,s_2,s_3)$ unit cells along the three lattice directions. The first two directions define the spatial dimension of the encoded operation, while the third direction represents the progression of the computation. The edges $E$ connect nearest neighbors in this lattice. Figure~\ref{fig:cube_stabilizers}(a) shows one primal cell of this lattice, with the primal qubits on its edges (black dots), the dual qubits on its faces (red dots) and the cluster edges (blue lines). We discuss the role of the two types of vertices in Sec.~\ref{sec:error_correction}. Note that in the RHG lattice, the partial order of all qubits can be determined by the z-layer, which represents the flow of quantum information, or the flow of time; within each layer, all qubits are incomparable.

When the measurements are performed in $X,Y,Z$ bases, this procedure is sufficient to implement any Clifford gate $U_g$. Implementing gates beyond this set, which is necessary for any advantage over classical simulation~\cite{aaronson_gottesman_2004,Bravyi_2016,zhang_2025_magic_depth}, requires magic resources to be injected into the lattice~\cite{Tournaire2026dlatticedefect}; we describe the injection route in Sec.~\ref{subsec:magic_T}, but exclude \emph{noisy simulations} of non-Clifford gates from this work for two reasons. First, we wish to analyze the physical qubit overhead and the error probability threshold as a function of the lattice size, which does not require any magic resource. Second, an injected magic state is not a stabilizer state, so it cannot be sampled with the stabilizer simulators that make our lattice sizes tractable. It needs extended-stabilizer or tensor-network methods, which we leave for future work.

Having established the computational scheme on the level of individual qubits, we move on to discuss how to implement this scheme using continuous-variable states of light and how we model noise present during cluster state preparation and measurement.

\section{Experimental implementation and noise model}
\label{sec:noise_model}

One of the currently developed platforms for fault-tolerant MBQC is based on encoding physical qubits in Gottesman–Kitaev–Preskill (GKP) states, entangling them using beam splitters and phase delay lines, and measuring them using homodyne and photon-number-resolving measurement devices \cite{bourassa_blueprint_2021}. In this section, we outline these components and derive the resulting measurement error probabilities for qubits in the cluster state as functions of the underlying graph ($G$) and measurement pattern ($M$). Details of the derivation are provided in App.~\ref{app:noise_model}.
 
We start by considering the initialization of the $|V|$ qubits comprising the cluster state using continuous-variable states of light. The first stage of this protocol involves using Gaussian boson samplers (GBS) to probabilistically generate approximate GKP states; in the second stage, a multiplexer selects the highest quality state from $n$ candidate GKP output states ($n=4$ in the architecture we model here). If all $n$ GBS state generation attempts fail, the output state from the multiplexer is a squeezed vacuum state. 
Let $p_{\mathrm{fail}}$ denote the probability that a single GBS attempt fails to produce a GKP state (not to be confused with the per-measurement error probability used from Sec.~\ref{sec:error_correction} onward). Assuming that the $n$ attempts are statistically independent and have identical failure probabilities, the probability that at least one of the $n$ candidate output states is a GKP state is
\begin{equation}
    p(\ge\text{1 GKP}) = 1-p_{\mathrm{fail}}^n.\label{eq:p_GKP}
\end{equation}
In this work, we assume $p_{\text{fail}}=0$
such that every state-generation attempt successfully produces a GKP state. This assumption allows us to isolate the effects of finite squeezing and optical noise from those associated with probabilistic state generation. 

Ideally, each state source would produce an ideal GKP state,
\begin{equation}
    \begin{aligned}
        |\mu_{\text{gkp}}\rangle = \sum_n |(2n+\mu)\sqrt{\pi}\rangle_x, \; \mu\in\{0,1\},
    \end{aligned}
\end{equation}
with $[x,p]=i$.
Here, $|x\rangle_x$ denotes an eigenstate of the position quadrature and $\mu\in\{0,1\}$ labels the two logical GKP basis states. An ideal GKP state includes an infinite comb of infinitely narrow peaks, which requires infinite energy. As such, experimentally, it is approximated by a coherent superposition of Gaussian peaks with an overall Gaussian envelope
that suppresses peaks far from the origin,
\begin{equation}
    \begin{aligned}
        |\mu_{\text{gkp}}^\Delta \rangle \propto{}& \int_{-\infty}^\infty ds\sum_n e^{-\Delta [(2n+\mu)\sqrt{\pi}]^2/2}\\
        &\times e^{-[s-(2n+\mu)\sqrt{\pi}]^2/2\Delta}|s\rangle_x.
        \label{eq:gkp_delta}
    \end{aligned}
\end{equation}
Here, $\Delta$ is the GKP squeezing parameter. The best squeezed-vacuum sources reported to date achieve ${\approx}15$~dB of squeezing~\cite{PhysRevLett.117.110801}; optically generated GKP states remain well below this level~\cite{Konno2024}. Finite squeezing represents a state-preparation imperfection rather than a dynamical noise process. For the purpose of estimating measurement error probabilities, we model its effects through an effective Gaussian displacement channel by acting on an ideal GKP state with an incoherent mixture of random displacement errors as
\begin{equation}
    \begin{aligned}
        |\mu_{\text{gkp}}^\Delta \rangle \langle \mu_{\text{gkp}}^\Delta | \approx \mathcal{G}[\Sigma_{\text{gkp}},0](|\mu_{\text{gkp}}\rangle\langle\mu_{\text{gkp}}|),
    \end{aligned}
\end{equation}
where the noise variance is taken to be isotropic in phase space, satisfying $\Sigma_{\text{gkp}} = \sigma^2_{\text{gkp}} \boldsymbol{1} = \boldsymbol{1} \Delta/2 $ (App.~\ref{app:noise_model}).  Here $\mathcal{G}[\Sigma,0]$ is the random Gaussian displacement channel with covariance $\Sigma$ and zero mean, which adds $\Sigma$ to the covariance matrix of the state. 
If the array of GBS devices, together with the multiplexer fails to produce a GKP state, it produces a squeezed vacuum state $|0_p\rangle$. We model the noise channel for the creation of such a state with the following covariance matrix $\Sigma_p = \text{diag} (\epsilon^{-1},\delta)$, where $\delta\ll1$ is the variance of the squeezed $p$ quadrature and $\epsilon^{-1}$ the correspondingly large variance of the antisqueezed $x$ quadrature.

In this way, all successfully prepared qubits are initialized in the logical zero state by setting $\mu=0$ in Eq.~\eqref{eq:gkp_delta}. Next, all qubits are transformed into plus states and entangled according to the set of edges $E$ of the cluster-state graph. Physically, a phase delay line rotates each $|0\rangle$ into $|+\rangle$, and each edge is a continuous-variable controlled-phase gate $CZ=\exp(i x_i x_j)$, which an optical circuit realizes with beam splitters and single-mode squeezers. We treat each controlled-phase gate as one optical element. We model the effect of each of these optical elements together with their corresponding noise and loss processes, using a Lindbladian~\cite{Nitzan_Book}. We derive the corresponding transformations of the quadrature covariance matrices in App.~\ref{app:noise_model}. 

In the macronode lattice architecture of Ref.~\cite{PRXQuantum.2.040353}, each node $v$ consisted of a central mode and $|\text{nbh(v)}|-1$ satellite modes. Then, each macronode was measured with a homodyne measurement, which realistically, introduced errors. We model detector imperfections as an additive Gaussian noise, with the transformation of the state's covariance matrix $\Sigma \rightarrow \Sigma + \sigma^2_m \boldsymbol{1}$, where $\sigma_m$ is the standard deviation of the noise added by the homodyne detector, followed by an ideal measurement. More details on the effects of the introduction of macronodes are presented in App.~\ref{app:macronodes}. From now on, we assume no macronode architecture in our model.

The resulting covariance matrix $\Sigma_G$ characterizes the accumulated Gaussian noise associated with preparation of the cluster state. From $\Sigma_G$, we can determine the probability of an erroneous measurement outcome when measuring qubit $v$ in the basis $\lambda(v)$. 

The flip probability of a single measurement depends only on the $2\times2$ block of the final covariance that belongs to its mode. We write this reduced covariance matrix as
\begin{equation}
    \begin{aligned}
        \Sigma_v = \begin{pmatrix}
            \Sigma_{v,xx} & \Sigma_{v,xp} \\
            \Sigma_{v,px} & \Sigma_{v,pp}
        \end{pmatrix}.
    \end{aligned}
\end{equation}
Let us define a unit vector $\vec{v}_\theta = (\cos \theta, \; \sin \theta)^T$ and a mixed quadrature $u_\theta = \cos(\theta)\, x + \sin (\theta)\, p$. The variance of this quantity is $\sigma^2_{v,\theta} = \vec{v}_\theta^T \Sigma_v \vec{v}_\theta$. Then the probability of a flip error associated with quadrature $u_\theta$ and qubit $v$ is
\begin{equation}
    \begin{aligned}
        p_{v,\text{err}}(\theta) =  \frac{1}{\sqrt{2\pi } \sigma_{v,\theta}} \sum_{n\in \mathbb{Z}} \int_{(2n+1/2)\ell_\theta}^{(2n+3/2)\ell_\theta}\exp \left(  -\frac{z^2}{2\sigma^2_{v,\theta}} \right)dz, \label{eq:p_theta}
    \end{aligned}
\end{equation}
where $\ell_\theta$ is the spacing between neighboring peaks of opposite logical value along $u_\theta$. For the square GKP code, $\ell_0=\ell_{\pi/2}=\sqrt{\pi}$ and $\ell_{\pi/4}=\sqrt{\pi/2}$, as explained below. The intuitive picture behind Eq.~\eqref{eq:p_theta} is that it represents the sum of overlaps of the displaced mode quadrature with the wrong bins, corresponding to a flipped state in basis $\lambda(v)$. Finally, the flip error probabilities associated with measuring Pauli operators on that qubit are

\begin{equation}
    \begin{aligned}
        e_{v,X} &=  p_{v,\text{err}}(\pi/2), \\
        e_{v,Y} &=  p_{v,\text{err}}(\pi/4), \\
        e_{v,Z} &=  p_{v,\text{err}}(0).
    \end{aligned}\label{eq:pauli_errors}
\end{equation}
The $Y$ measurement is intrinsically more sensitive to displacement noise than the $X$ and $Z$ measurements due to the geometry of the GKP lattice. The logical operators of the square GKP code, $\bar{Z}=\exp(i\sqrt{\pi}\,x)$ and $\bar{X}=\exp(-i\sqrt{\pi}\,p)$, displace the state by $\sqrt{\pi}$ along the $p$ and $x$ axes of phase space, respectively. On the code space, $\bar{X}^\dagger=\bar{X}$, because $\bar{X}^2$ is a stabilizer. Hence, up to a sign, $\bar{Y}\propto\bar{Z}\bar{X}^\dagger=\exp\left(i\sqrt{2\pi}\,u_{\pi/4}\right)$, so the $Y$ eigenvalue is set by $u_{\pi/4}$ modulo $\sqrt{2\pi}$. Here, $u_{\pi/4}$ is the quadrature operator corresponding to a direction rotated by $45^\circ$ in the position–momentum phase space of the GKP oscillator.
Peaks of opposite eigenvalues therefore alternate along $u_{\pi/4}$ with spacing $\ell_{\pi/4}=\sqrt{2\pi}/2=\sqrt{\pi/2}$. This is smaller by a factor $\sqrt{2}$ than the spacing $\sqrt{\pi}$ along the $x$ and $p$ axes. Equivalently, the logical $\bar{Y}$ displacement is longer by $\sqrt{2}$ than that of $\bar X$ and $\bar Z$, leading to a faster phase variation along the corresponding quadrature,  $u_{\pi/4}$. As a result, the readout bins conjugate to it are narrower by the same factor. The $Y$-basis rate is thus obtained from Eq.~\eqref{eq:p_theta} with the bin boundaries rescaled as $\sqrt{\pi}\to\sqrt{\pi/2}$. For isotropic noise, a $Y$ measurement fails once the displacement along $u_{\pi/4}$ exceeds $\sqrt{\pi/8}\approx 0.63$, compared with $\sqrt{\pi}/2\approx 0.89$ for $X$ and $Z$. Choosing $\theta=-\pi/4$ instead gives the same error probability, since $\exp(i\sqrt{\pi}(x-p))$ is also proportional to $\bar{Y}$ on the code space. 

Given a graph $G$ and a measurement pattern $M$, we can find the probability of measurement error for all qubits, in their respective measurement basis. These values will be used to perform error correction on the cluster state measurement result in Sec.~\ref{sec:error_correction}, and perform stabilizer simulation of example gate implementations, studied in Sec.~\ref{sec:results}.

In our numerical experiments, we set the {\it dimensionless} standard deviations of all elementary displacement channels equal (state preparation, optical elements, and homodyne measurements) and denote the common value by $\sigma_0$, the noise parameter. Each element contributes additively to the accumulated covariance $\Sigma_G$, and photon loss and gain at equal rates $\kappa$ during an element of operation time $\Delta t$ enter that covariance as $\sigma^2 = \kappa\Delta t$. The two rates are taken equal so that the element acts as a pure displacement channel; loss alone would also rescale the quadratures. Details are discussed in App.~\ref{app:noise_model}. The single parameter $\sigma_0$ should be read as a noise parameter that combines squeezing and loss per element rather than as state-preparation noise alone. 

Because every physical operation element is characterized by the standard deviation $\sigma_0$, the noise seen by a measurement is larger than $\sigma_0$: assembling $\Sigma_G$ for the lattices of Sec.~\ref{sec:results} gives a $d$-independent accumulated per-qubit variance along the measured quadrature. In the bulk of the lattice, with the controlled-phase gates applied in four rounds, it is $\tfrac{67}{3}\,\sigma_0^{2}\approx22.3\,\sigma_0^{2}$ for an $X$ measurement, which reads $p$, and $7\,\sigma_0^{2}$ for a $Z$ measurement, which reads $x$ (App.~\ref{app:noise_model}). The bulk $X$ measurements that carry the syndrome therefore see $\sigma_{\mathrm{eff}}\approx4.7\,\sigma_0$, and the $Z$ measurements see $\sigma_{\mathrm{eff}}\approx2.6\,\sigma_0$. Thus, the per-element requirements quoted below (Sec.~\ref{subsec:overhead}) are substantially more demanding than per-state preparation targets. Following Refs.~\cite{menicucci_2014_fault_tolerant_cv,PRXQuantum.2.040353}, we convert $\sigma_0$ to decibels by
\begin{equation}
    s\,[\mathrm{dB}] = -10\log_{10}\!\left(2\sigma_0^2\right).
    \label{eq:dB_convention}
\end{equation}

In these units the thresholds of Ref.~\cite{PRXQuantum.2.040353}, $10.1$~dB with GKP states on all modes and $13.6$~dB with one GKP state per macronode, correspond to $\sigma\approx0.22$ and $0.15$. These values combine the finite squeezing of the GKP states with uniform loss, in a macronode architecture decoded with analog information, and are not directly comparable to $\sigma_0$. The ${\approx}15$~dB of the best squeezed-vacuum sources~\cite{PhysRevLett.117.110801} corresponds to $\sigma_0\approx0.126$.

\section{
Topological Error Correction and Logical Qubit Encoding}
\label{sec:error_correction}

In this section, we review the topological error-correction framework of the RHG lattice and establish the geometric and encoding conventions used throughout this work. We first introduce the primal and dual sublattices, the associated cube stabilizers, and the detection and decoding of error syndromes. We then describe how logical qubits are encoded using pairs of topological defect tubes.
Building on this established framework, we specify the defect geometry, logical register layout, and initialization and readout procedures adopted in our simulations. These choices define the computational setting for the logical gate constructions of Sec.~\ref{sec:mbqc_model} and the analysis of logical error probabilities in Sec.~\ref{sec:theory_fidelity}. 
Defect tubes act as internal boundaries of the code, on which the logical operators terminate~\cite{raussendorf_harrington_goyal_2007,Zou_2026_algebraic_topology_principles}.
Throughout this paper, we use the convention that logical operators carry bars and physical operators do not.
\subsection{The RHG cluster state}
\label{subsec:rhg}

The RHG lattice~\cite{raussendorf_harrington_goyal_2007,PhysRevLett.98.190504,PhysRevA.68.022312,Tournaire2026dlatticedefect} is a three-dimensional cluster state whose topology supports a surface code~\cite{kitaev_2003_anyons,dennis_kitaev_landahl_preskill_2002,PhysRevA.86.032324} in every
time slice and a measurement-based realization of fault-tolerant quantum computation. The lattice is built from two interpenetrating cubic sublattices, which we call \emph{primal} and \emph{dual}. In our convention, each primal cell, as in Fig.~\ref{fig:cube_stabilizers}(a), has its vertices lying on integer coordinates; more concretely:
\begin{itemize}
    \item The \textbf{primal sublattice} has vertices at integer positions $(x,y,z)\in\mathbb{Z}^3$. Qubits live on the midpoints of its edges. The elementary 3-cells are cubes whose centers sit at half-integer positions $(x+\tfrac12,y+\tfrac12,z+\tfrac12)$; each such cube has six \emph{face qubits}, one at the center of each of its faces---these are midpoints of dual edges, i.e., qubits of the dual sublattice below.
    \item The \textbf{dual sublattice} is obtained by translating the primal by the body vector $(\tfrac12,\tfrac12,\tfrac12)$. Its vertices sit at half-integer positions, its qubits at the midpoints of dual edges, and its 3-cells (\emph{dual cubes}) have integer-valued centers.
\end{itemize}
The two sublattices are interlocked so that every primal face is pierced by a dual edge and vice versa. Figure~\ref{fig:cube_stabilizers}(a) shows a single primal cell. The full lattice with $(s_1,s_2,s_3)$ unit cells in the three spatial directions therefore contains $O(s_1 s_2 s_3)$ primal and dual qubits in roughly equal numbers. In what follows, we identify the third coordinate $z$ with a \emph{simulated time} direction: each constant-$z$ slice is measured in sequence, and the stabilizer checks propagate information between slices. The products of the cluster stabilizers supported on two-dimensional sheets of lattice cells relate the logical operators on a given time slice to their images at a later time; these sheets, called \emph{correlation surfaces}~\cite{raussendorf_harrington_goyal_2007}, are the objects along which logical information is transported through the lattice, and organize every gate construction of Sec.~\ref{sec:mbqc_model}. Their boundaries fix the logical operators supported on the input and output planes, and their deformation around topological defects fixes the logical transformation that the measurement pattern implements.

\subsection{Cube stabilizers and the topological code}
\label{subsec:stabilizers}

\begin{figure*}[!t]
    \centering
    \includegraphics[width=1.0\linewidth]{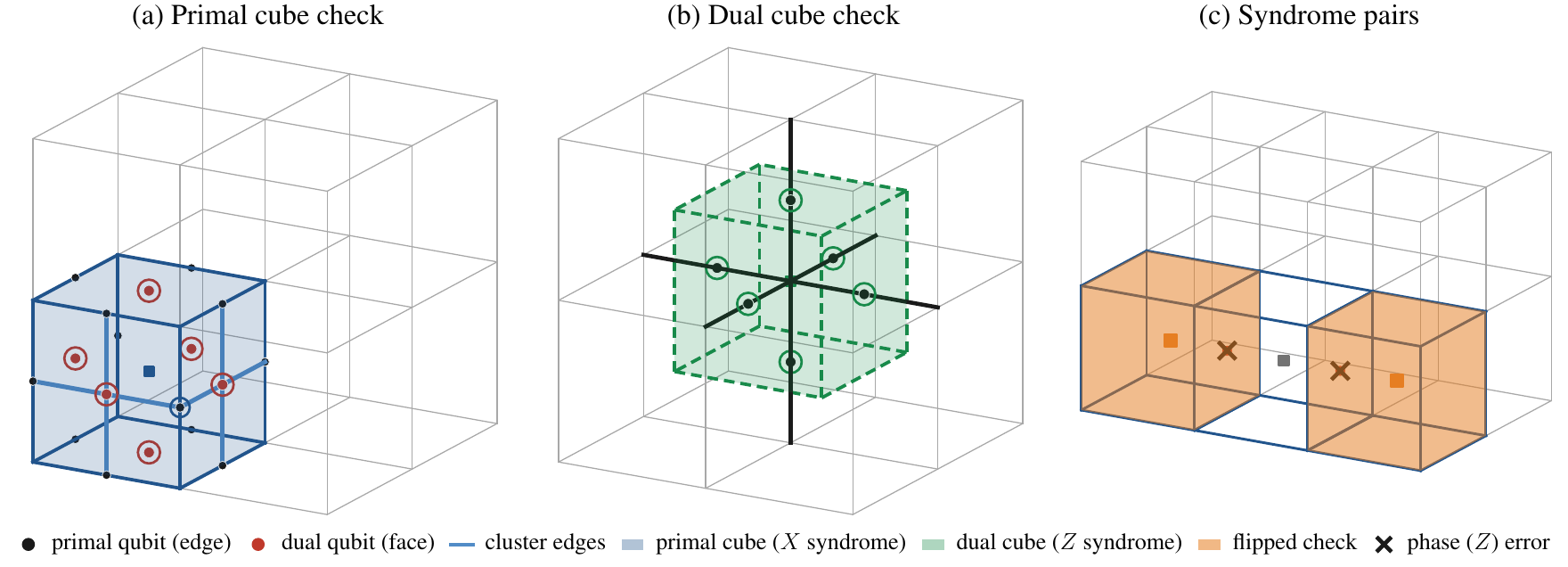}
    \caption{The two cube stabilizers of the RHG lattice. (a) Primal cube (blue) with its six \emph{dual} face qubits (red). (b) Dual cube (green), centered \emph{on} a primal vertex, with its six \emph{primal} face qubits (rings). (c) Two adjacent phase ($Z$) errors (black crosses) forming an error chain. Only the cubes at its two endpoints (orange) have violated checks~\cite{dennis_kitaev_landahl_preskill_2002,higgott_pymatching_2022}.}
    \label{fig:cube_stabilizers}
\end{figure*}

Cluster-state stabilizers $K_v$ can be multiplied together around the six faces of any elementary cube $c$ to produce low-weight check operators that act only on qubits of \emph{one} sublattice, $S_c = \prod_{f\in\partial c} X_f$, where $\partial c$ denotes the set of six face qubits of the cube. For an ideal cluster state, the eigenvalue of $S_c$ is $+1$, corresponding to an even parity of the $X$-measurement outcomes. Both primal and dual cubes support such checks. As detailed below, the two types of cube checks detect errors associated with different logical Pauli operators. Figure~\ref{fig:cube_stabilizers} illustrates the construction for both cube types, where:
\begin{itemize}
    \item Measuring every qubit of the RHG lattice in the $X$ basis, a \textbf{primal cube} yields a six-body parity check on the \emph{dual} qubits forming its faces. The product of the outcomes flips when an odd number of those qubits suffer a phase ($Z$ or $Y$) error that flips an $X$-measurement outcome. Undetected chains of such errors on the dual sublattice implement logical $\bar{X}$-type failures, i.e., they apply $\bar{X}$ and flip the $\bar{Z}$ readout, and therefore we refer to primal cubes as carriers of the \emph{X-type} syndrome.
    \item A \textbf{dual cube} analogously gives a six-body check on the \emph{primal} qubits forming its faces; it detects phase errors on the primal sublattice, whose undetected chains implement logical $\bar{Z}$-type failures, which apply $\bar{Z}$ and flip the $\bar{X}$ readout (\emph{Z-type} syndrome).
\end{itemize}

Because each constant-$z$ slab of cubes implements one round of a 2D surface code~\cite{dennis_kitaev_landahl_preskill_2002,PhysRevA.86.032324} and consecutive slabs are stitched together by the vertical edges, the RHG lattice realizes a $(2{+}1)$D topological code in which space-like plaquettes and time-like checks are treated on the same footing~\cite{raussendorf_harrington_goyal_2007}. A single phase error on a bulk qubit flips a pair of cube-syndrome bits, because each qubit sits on a face of exactly two same-type cells. As such, error configurations appear as chains of defects in the 3D syndrome graph, and the decoding problem can be solved with a matching decoder, such as the minimum-weight perfect matching, on this graph~\cite{edmonds_1965,dennis_kitaev_landahl_preskill_2002}. Our decoder uses the cube parities that the cluster stabilizers fix. At the input and output planes, at the side faces and next to defects, some faces of a cube are missing or measured in $Z$. The product of the stabilizers $K_f$ of the remaining $X$-measured faces then leaves $Z$ factors on neighboring qubits. Whenever all of these qubits are measured in $Z$, the parity of the $X$ outcomes on the faces and the $Z$ outcomes on those qubits is fixed, and it is a check. Where the cells are deformed beyond cubes, as at the dislocation of Sec.~\ref{subsec:logical_H}, a local search over the graph finds the smallest such product around every qubit that no cube covers. 
Both syndrome species enter a single matching graph, because across a dislocation a qubit is a face of one primal and one dual cell. We decode it with the \texttt{PyMatching} library~\cite{higgott_pymatching_2022,higgott_gidney_sparse_blossom_2025}, with the edge weight $\log[(1-e_v)/e_v]$ of each qubit set by its marginal error probability. The simulated noise also contains the correlations between measurement errors that the CZ gates create (App.~\ref{app:noise_model}), which the decoder does not use. The matched correction flips the measured outcomes in the classical record, and logical outcomes are read from the corrected record, so no real-time feed-forward operations are required on the physical lattice.

\subsection{Logical qubits from primal defect tubes}\label{subsec:defect_tubes}

Logical qubits are encoded into the RHG lattice by creating defects, which are implemented by removing qubits in that region~\cite{raussendorf_harrington_goyal_2007,Tournaire2026dlatticedefect}, where the rest of the bulk is measured in the $X$ basis. Without noise, removing a qubit is equivalent to measuring it in $Z$. In our noise model it also removes the CZ and readout noise of that qubit. We adopt this removal as part of our construction, and Sec.~\ref{subsec:kept_tubes} shows how the benchmarks change when the defect qubits are instead measured in $Z$. For a primal defect, one selects a connected tube $T$ of primal edges that penetrates the lattice, connecting boundaries in the $z$ direction, and removes every qubit on those edges instead of measuring in the $X$ basis. 
In a constant-$z$ cross-section, the tube punctures the code plane, and we refer to the cut of the defect tubes as holes. Each of the removed qubits sits on a primal edge, which is a face of exactly two dual cubes. Removing such a qubit removes the two dual cube checks that contain it, so the tube acts as a boundary of the dual-cube code. The primal cube checks are unaffected, since they have no support on primal-edge qubits.

In this work, the $N$-logical-qubit register is laid out as a line of $N$ primal defect-tube pairs along the $x$-direction, each tube being specified by its cross-sectional rectangle in the $xy$-plane and by the range of $z$-layers over which qubits are removed. A logical qubit prepared in the $\ket{+}$ or $\ket{0}$ eigenstate is initialized at the $z=0$ input boundary by measuring the corresponding boundary qubits in $X$ or $Z$, respectively, and read out symmetrically at the top boundary~\cite{raussendorf_harrington_goyal_2007,PhysRevLett.98.190504,PhysRevA.86.032324}. We remark that this implementation is neither the only nor the optimal way to encode logical qubits in the RHG lattice; other defect geometries and measurement patterns are possible~\cite{Tournaire2026dlatticedefect}. We choose this particular layout for its simplicity and because it is sufficient to implement a universal gate set~\cite{raussendorf_harrington_goyal_2007,PhysRevLett.98.190504}. Optimizing the layout and measurement pattern for a given gate set is an interesting and meaningful future direction.

\section{MBQC with the RHG lattice state}\label{sec:mbqc_model}

The defect formalism of Sec.~\ref{sec:error_correction} discussed encoding but did not prescribe how a logical circuit is turned into a pattern of $X$- and $Z$-basis measurements on the cluster state. 
In this section, we specify the compilation for the Clifford logical gate library $\{\bar{X},\bar{Z},\overline{\mathrm{CNOT}},\bar{H},\bar{S}\}$, together with an outline of how magic-state injection extends it to the non-Clifford $\bar{T}$ in Sec.~\ref{subsec:magic_T}.

The braided CNOT, the mixed-sublattice braid, the dislocation Hadamard, the rebit phase gate and magic-state injection are known constructions~\cite{raussendorf_harrington_goyal_2007,fowler_goyal_2009_topological_cluster,Tournaire2026dlatticedefect}. New here is their compilation into complete measurement patterns that our decoder runs, a dislocation Hadamard whose two converted strands are closed into each other by an arch, the rebit $\bar{S}$ with a primal register and a dual $I/R$ rebit, and layout rules that give the CNOT, the Hadamard and $\bar{S}$ the overall distance of the quantum memory.

Each logical qubit occupies a pair of parallel primal defect tubes at $(x_0,y_1)$ and $(x_0,y_2)$, extended along $z$. 
The logical $\bar{Z}$ is the $Z$-string on the $y_2-y_1$ primal qubits joining the two tubes within a single $z$-slice, and the logical $\bar{X}$ is the $X$-star on the four primal qubits surrounding one tube in that slice. Both of these logical operators commute with every surviving cube check and intersect each other in exactly one qubit, reproducing the encoded Pauli algebra~\cite{raussendorf_harrington_goyal_2007,Tournaire2026dlatticedefect,Zou_2026_algebraic_topology_principles}. A register qubit may equivalently be encoded on the dual sublattice as a pair of dual defect tubes, with the supports of $\bar{X}$ and $\bar{Z}$ interchanged; we call the two options primal- and dual-encoded, labeled $V$ and $F$ in the figures. The mixed-sublattice braid below combines one qubit of each type.

\begin{figure*}[!t]
    \centering
    \includegraphics[width=0.75\textwidth]{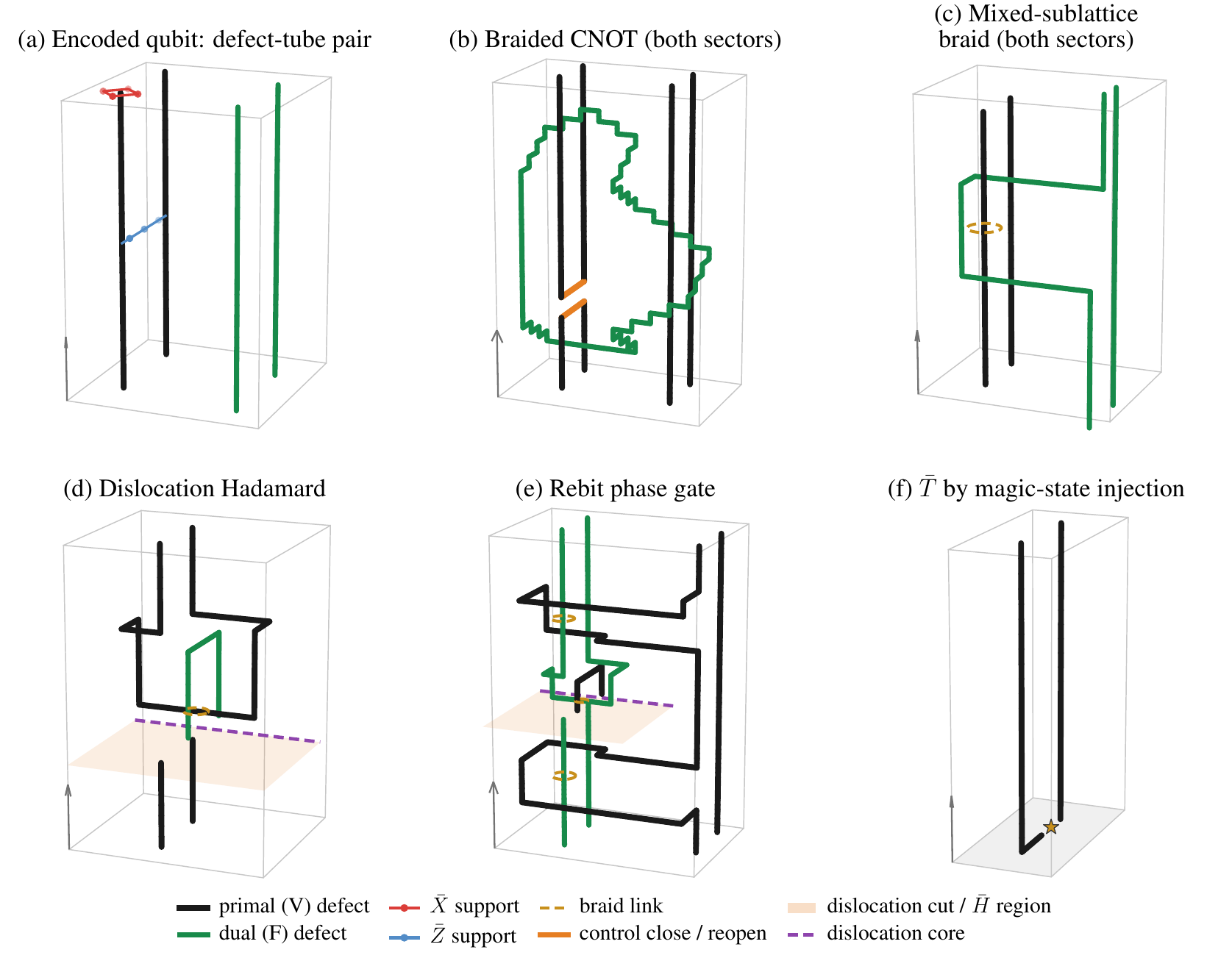}
    \caption{Defect geometry of the logical-gate library, drawn from the simulated measurement patterns at $d=9$ (panel (c) on a $9\times6$ lattice). The vertical axis $z$ is time. Black tubes are primal ($V$) defects and green tubes are dual ($F$) defects, and each parallel pair encodes one logical qubit.
\textbf{(a)} A primal-encoded and a dual-encoded qubit, with the $\bar{X}$ star (red) and the $\bar{Z}$ string (blue) on the readout plane.
\textbf{(b)} Braided $\overline{\mathrm{CNOT}}$ between two primal-encoded qubits. The orange bridges close and reopen the control pair, and the green ring is the closed dual defect.
\textbf{(c)} CNOT by mixed-sublattice braiding, with a dual-encoded control and a primal-encoded target. The ring marks where one control tube winds around one target tube.
\textbf{(d)} Arch Hadamard. The orange plane is the half-cell cut and the purple line the dislocation core. The ring marks where the fresh primal pair is created through the dual arch.
\textbf{(e)} Rebit phase gate. The rings mark the two braids of the primal rebit $j$ around the dual $I/R$ rebit, below and above the dislocation Hadamard on $I/R$.
\textbf{(f)} State injection. The star marks the qubit $q^{\star}$ in the gap of the connector on the input plane.}
    \label{fig:gate_geometry}
\end{figure*}

Each gate appends a certain number of $z$-layers of measurement pattern (defect qubits are removed, other qubits in the bulk in $X$) and records Pauli byproducts in a classical frame~\cite{knill_2005}, so no mid-circuit feed-forward is required. Two independent pipelines consume the compiled pattern. The noise pipeline simulates it with a stabilizer circuit simulator (\texttt{Stim}~\cite{gidney_2021_stim}, with \texttt{Qiskit Aer} as a fallback), decodes cube syndromes by minimum-weight perfect matching (MWPM)~\cite{edmonds_1965,higgott_pymatching_2022,higgott_gidney_sparse_blossom_2025}, and produces the logical error probabilities analyzed in Sec.~\ref{sec:results}. Independently, a \emph{logical stabilizer tracker} built on the Aaronson--Gottesman tableau formalism~\cite{aaronson_gottesman_2004,gidney_2021_stim} simulates the same pattern exactly at zero noise and extracts the compiled gate's complete Heisenberg action on \emph{both} conjugate logical bases. We apply this two-basis verification to every construction below, and for the CNOT we also test the full logical channel (Sec.~\ref{subsec:logical_cnot}). The simulation code is publicly available (see Data availability). Figure~\ref{fig:gate_geometry} collects the defect-tube and braid geometry of every gate in the library; the individual constructions are described in the following subsections.

\subsection{Logical Pauli $\bar{X}$ and $\bar{Z}$ gates}\label{subsec:logical_X_Z}

Since $\bar{X}$ and $\bar{Z}$ are products of Pauli operators acting on cluster-state qubits, there are two equivalent compilations. Under the \emph{frame tracking} approach, the logical gate is recorded in the classical Pauli frame and applied to the readout bits during post-processing; no additional operations are  scheduled on the lattice. As is standard in fault-tolerant quantum computing architectures~\cite{knill_2005,PhysRevA.86.032324,litinski_2019_game}, measurement byproducts, decoder corrections, and circuit-level Pauli operators are tracked in a single classical register and physically implemented only when a pending Pauli correction would alter a subsequent non-Clifford operation or the final readout. A frame-tracked Pauli operation occupies zero lattice volume, and its noise statistics coincide with that of the identity operation 
by construction.

Under \emph{physical support}, the pipeline instead applies the logical representative as physical gates in the $z$-layer where the operation is scheduled, for example, a physical $Z$ on each qubit of the $\bar{Z}$ string, or a physical $X$ on the four qubits of the logical $\bar{X}$ star. Because the inserted operator is a logical representative, it commutes with every cube stabilizer and does not trigger syndrome. In the absence of noise, the only effect of the physically-supported gate is the deterministic eigenvalue flip of the conjugate readout ($\bar{Z}$ flips an $\bar{X}$-basis readout and vice versa), which the pipeline cancels compared to the expected output parity. Under noise, the only additional error mechanism is the imperfection of the applied physical gates on the support, quantified in Sec.~\ref{subsubsec:xz_scaling}.

Our simulations support both modes. Composite circuits and the benchmarks of Sec.~\ref{sec:results} use frame tracking, and Sec.~\ref{subsubsec:xz_scaling} also estimates the cost of the physically supported compilation. The agreement between the two modes in the ideal, noise-free limit of $p=0$, as well as between the surface readout and the stabilizer tracker, serves throughout as a consistency check for both the compiler and the decoder.

\subsection{Logical CNOT from defect braiding}\label{subsec:logical_cnot}

Entangling gates are implemented by braiding defect tubes~\cite{raussendorf_harrington_goyal_2007,PhysRevLett.98.190504,fowler_goyal_2009_topological_cluster,Tournaire2026dlatticedefect}. In the correlation-surface picture of Sec.~\ref{subsec:rhg}, each logical input operator is transported to the output plane along a compatible two-dimensional surface, and the braiding determines how the input logical operator is spread to other primal defect tubes. For $\overline{\mathrm{CNOT}}(c\!\to\!t)$ the required Heisenberg action is
\begin{align}
  \bar{X}_c &\mapsto \bar{X}_c\bar{X}_t, & \bar{Z}_t &\mapsto \bar{Z}_c\bar{Z}_t, \nonumber\\
  \bar{X}_t &\mapsto \bar{X}_t, & \bar{Z}_c &\mapsto \bar{Z}_c.
  \label{eq:cnot_heisenberg}
\end{align}
The two non-trivial propagations in Eq.~\eqref{eq:cnot_heisenberg} are carried by correlation surfaces of \emph{opposite} sublattice type, and a surface can terminate only on defect tubes of its own type~\cite{raussendorf_harrington_goyal_2007,Tournaire2026dlatticedefect}. In particular, propagating $\bar{X}_c\to\bar{X}_c\bar{X}_t$ between primal-encoded qubits requires a dual surface whose boundary is a dual $Z$-measured line linking the two qubits. A braided CNOT therefore needs a dual defect. It can be provided in two ways. Either the control is itself encoded on dual tubes, which gives the mixed-sublattice braid described next, or both qubits stay primal and a closed dual ring is added, which gives the all-primal braid of the following paragraph. We use the first inside the rebit $\bar{S}$ and the second for CNOTs between register qubits.

In the mixed-sublattice braid, the control is encoded in a dual defect-tube pair and the target in a primal pair, and one of the control's dual tubes winds once around one hole of the target, as shown in Fig.~\ref{fig:gate_geometry}(c). The stabilizer tracker confirms all four rules of Eq.~\eqref{eq:cnot_heisenberg} simultaneously, so the braid is a CNOT coherent in both logical sectors. At zero noise, the decoded simulation also reproduces the $X$-sector propagation. Inside the rebit $\bar{S}$ of Sec.~\ref{subsec:logical_S}, the braid keeps the clearances from holes and boundaries that the separation rules of that section prescribe, so that $\bar{S}$ has the distance of memory. Figure~\ref{fig:gate_geometry}(c) shows the braid alone, at its smallest size on a $9\times6$ lattice and without these clearances. 

The register qubits of our model are primal-encoded (only the $I/R$ rebit of the $\bar{S}$ gate below is dual-encoded), so the CNOT between two register qubits is the all-primal braid of Refs.~\cite{raussendorf_harrington_goyal_2007,PhysRevLett.98.190504,fowler_goyal_2009_topological_cluster}. It realizes the circuit in which a dual ancilla prepared in $\ket{+}$ controls three CNOTs onto the control input, the target, and a fresh control output prepared in $\ket{0}$, after which the control input is measured in $Z$ and the ancilla in $X$~\cite{fowler_goyal_2009_topological_cluster}. On the lattice, the control pair is closed by a straight primal bridge between its two holes and later reopened by another, and a closed dual ring winds once around the closing pair, once around one tube of the target, and once around the reopened pair. This is a CNOT in both logical sectors. Figure~\ref{fig:gate_geometry}(b) shows its defect geometry as we simulate it at $d=9$, with the closed dual ring and the closing and reopening of the control pair.

We test the compiled pattern without assuming any input state. We simulate the cluster state with every bulk qubit measured, but the input and output planes left open, so that their joint state is the Choi state of the logical channel, and we list every product of input and output logical operators that it fixes. As a reference, we use a quantum memory of $N=2$ logical qubits, two defect-tube pairs that are stored without any gate. Its Choi state fixes, for each qubit, the products $\bar{X}_{\mathrm{in}}\bar{X}_{\mathrm{out}}$ and $\bar{Z}_{\mathrm{in}}\bar{Z}_{\mathrm{out}}$, and these four products generate every product it fixes. A coherent CNOT instead fixes the four products given by Eq.~\eqref{eq:cnot_heisenberg}, namely $\bar{X}_{c,\mathrm{in}}\bar{X}_{c,\mathrm{out}}\bar{X}_{t,\mathrm{out}}$, $\bar{X}_{t,\mathrm{in}}\bar{X}_{t,\mathrm{out}}$, $\bar{Z}_{t,\mathrm{in}}\bar{Z}_{c,\mathrm{out}}\bar{Z}_{t,\mathrm{out}}$ and $\bar{Z}_{c,\mathrm{in}}\bar{Z}_{c,\mathrm{out}}$, and no other independent product.

We lay out the braid by the separation rule of Ref.~\cite{raussendorf_harrington_goyal_2007}, Sec.~6, so that every defect segment stays clear of every other and of the lattice boundary. A primal chain that leaves a hole, wraps a dual strand at clearance $\delta$ and returns, has length $2\delta+2$, and so does a dual chain from the ring around a primal hole and back. The ring therefore keeps the clearance $\delta=3/2$ from every hole, which allows distance four. A dual chain between the ring and a lattice boundary, including the time boundaries, has length $c+1/2$ at clearance $c$, so the ring stays $7/2$ cells from every boundary, which we provide by padding the lattice around the braid. A dual chain straight across between the ring's two strands closes a loop around the control's lower hole, so the strands are at least four cells apart. We use five, because closing the ring in a single step requires an odd separation. The control pair closes and reopens through a single straight primal bridge between its two holes. With these rules, the braid passes the channel test at $d=6$, $9$ and $12$, so it is a coherent CNOT in both sectors at every size.

For lattice sizes $d=6$, $9$ and $12$, the CNOT has $\bar{X}\!\to\!\bar{X}$ code distances of $2$, $3$ and $4$, respectively, and 
 $\bar{Z}\!\to\!\bar{Z}$ distances of $3$, $4$ and $4$. As a comparison, the corresponding distances of the logical memory are $2$, $3$ and $4$, and $4$, $4$ and $4$. 
 At $d=6$, the dual defect ring must pass between the control's two holes, which are separated by only two cells. The ring therefore passes within half a cell of a hole, creating a shorter potential error path and reducing the $\bar{Z}$-sector distance from $4$ to $3$. Nevertheless, the overall code distance, defined as the minimum of the two sector distances, remains equal to that of the logical memory for all three lattice sizes. The CNOT construction therefore preserves the minimum error protection of the memory, although the protection in individual sectors may differ. The corresponding noisy benchmarks are presented in Sec.~\ref{subsec:cnot_results}.

\subsection{Single-qubit logical Hadamard from a lattice dislocation}\label{subsec:logical_H}

The Hadamard exchanges $\bar{X}\leftrightarrow\bar{Z}$. The RHG lattice implements this exchange natively along the time direction, when between two planes separated by a half-integer number of unit cells, the primal and dual sublattices trade places, mapping primal qubits into dual qubits. 
Extending the measurement pattern by half a unit cell therefore applies one \emph{global} Hadamard $\bar{H}^{\otimes N}$~\cite{Tournaire2026dlatticedefect,raussendorf_harrington_goyal_2007,delfosse_iyer_poulin_2016_generalized_surface}. This half-cell extension acts as a terminal, register-wide Hadamard, read on the dual plane at $z=s_3+\tfrac12$ with role-swapped readout operators. It is not part of our library.

\begin{figure*}[!t]
    \centering
    \includegraphics[width=\textwidth]{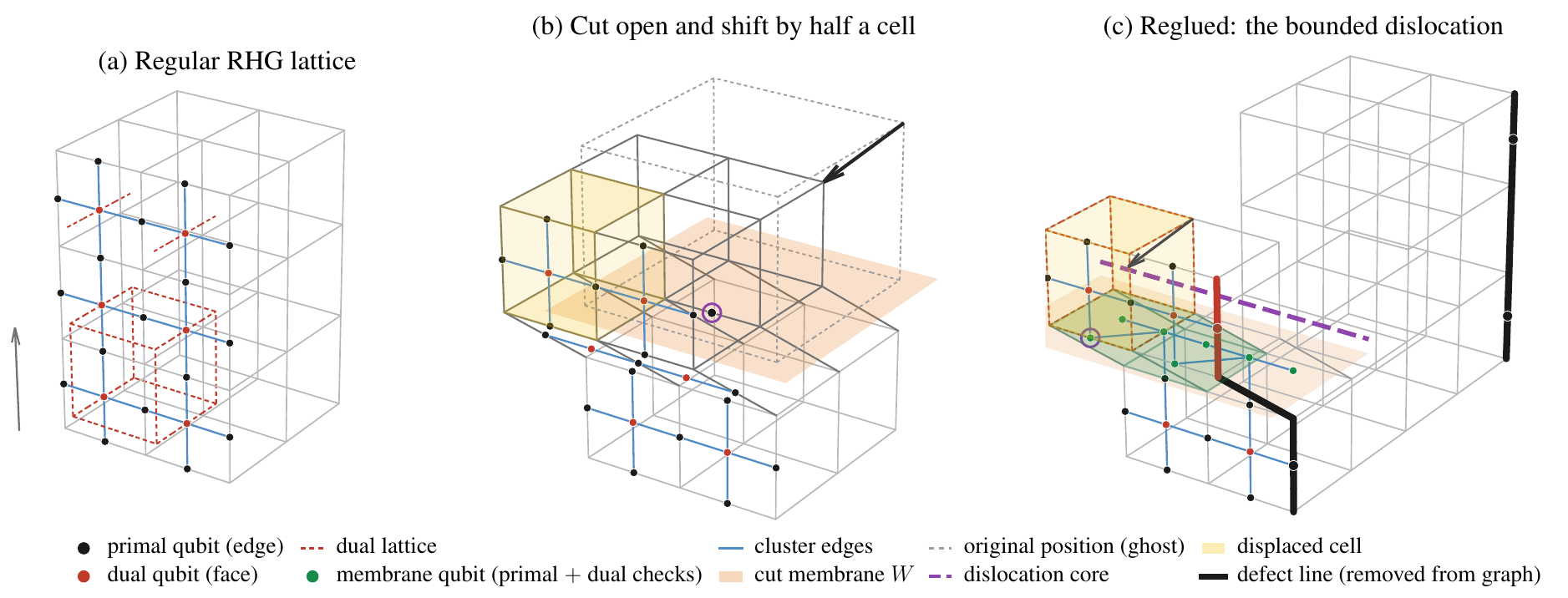}
    \caption{Lattice dislocation and primal--dual exchange underlying the logical Hadamard. \textbf{(a)} Regular RHG block, before introducing the dislocation, with primal qubits on the edges (black) and dual on the faces (red) of each primal cell. The dual lattice is shown as red dashed lines, and the cluster edges as blue lines on the front plane. \textbf{(b)} The lattice region is cut along the membrane $W$ (orange) and the upper piece shifted by half a unit cell length \emph{into} the cut (light gray dashed line $=$ original position). Shifted edge qubits land on ambient face sites (purple ring). \textbf{(c)} The rejoined lattice. The coincident qubit planes at $W$ merge (the Burgers deficit), and the yellow cell is an ambient dual cell. Only the core (purple), the edge of $W$, is irregular. The thick defect line at the front, whose qubits are removed from the graph, crosses $W$ once, and the other line avoids it.
    }
    \label{fig:dislocation_lattice}
\end{figure*}

A Hadamard on a single qubit, which unlike the half-cell extension can be followed by further gates, is obtained by embedding the half-cell shift as a bounded lattice dislocation~\cite{Tournaire2026dlatticedefect}. The shift is applied across a surface, such that the lattice on one side of a cut membrane $W$ is displaced by half a body diagonal, as shown in Fig.~\ref{fig:dislocation_lattice}. Here, $W$ is a bounded patch. A bounded patch has an edge, a closed loop along which the displacement terminates; the edge is the dislocation core. It is not an added ingredient, but rather it appears automatically once the shifted region is finite. Correlation surfaces accordingly do not terminate at $W$ but continue across it with their sublattice type exchanged, the incoming primal and outgoing dual pieces fusing into a single stabilizer-compatible surface~\cite{Tournaire2026dlatticedefect}. Consequently, a defect tube or correlation surface that crosses $W$ exactly once emerges with its sublattice type and hence its logical role exchanged, while all other qubits, whose surfaces avoid $W$, are untouched. The high-level schematics of a single-qubit Hadamard are shown in Fig.~\ref{fig:gate_geometry}(d) and the lattice-level implementation in Fig.~\ref{fig:dislocation_lattice}.

In the construction we adopt in Fig.~\ref{fig:gate_geometry}(d), the cut spans both tubes of the target qubit, so both strands cross $W$ and convert from primal to dual defect tubes. Thus, above the cut, the qubit is switched to dual-encoded, with the supports of $\bar{X}$ and $\bar{Z}$ interchanged, which is already a Hadamard up to the change of encoding from primal to dual. The gate is completed by a one-bit teleportation back to the primal encoding. The two converted dual lines are closed into each other. A freshly opened primal pair, whose creation bridge pierces the resulting closed dual loop exactly once, inherits the encoded state Hadamard-conjugated through that single link, and winds back to the qubit's original columns. The whole gate occupies four measurement layers at $d=6$ and $9$, and five at $d=12$, where the arch needs the larger clearance below. It can be followed by further gates. We verified it alone and stacked as $\bar{H}\bar{H}$ on a single logical qubit. In the noiseless case, the stabilizer tracker shows that the gate maps $\bar{X}\!\to\!\bar{Z}$ and $\bar{Z}\!\to\!\bar{X}$ deterministically, so it is coherent on both input bases. Operators that are not mapped onto the readout come out random, as expected.

Stabilizer checks extend across the dislocation with no modification of the physical measurement pattern. Every bulk qubit, including those on $W$, is measured in $X$, and every check remains a classical parity of those outcomes. The gluing at $W$ identifies the boundary plane of the displaced block with the ambient plane on which it lands, so each qubit of $W$ is a single physical qubit carrying two identities before and after the membrane that differ by the half lattice diagonal, and are therefore of opposite sublattice type.

In the layer bisected by the cut, the true checks of the merged lattice are half-lattice shifted cells, whose lower frame lies on the ambient grid and whose upper frame lies on the landed plane of the shifted block. The axis-aligned cubes there are not stabilizers. Our decoder finds the shifted cells with the local graph search of Sec.~\ref{subsec:stabilizers}, and it matches both syndrome species in one graph, so it follows an error string that changes sublattice type at $W$. A dislocation can also leave $X$-measured qubits that belong to no local stabilizer. Such a qubit lies only in stabilizers that run from the input plane to the output plane, which are representatives of the logical operator, so a single error on it flips the readout undetected. A layout must therefore place every qubit in a local check. The deterministic parities of a run form the null space of a GF(2) matrix built from the graph and the measurement bases. For the gate below we verified exactly that every $X$-measured qubit lies in a check of the decoder.

The arch Hadamard is itself a braid. The two converted strands, closed by the arch, form a dual loop, and the fresh primal pair is created through it. The separation rule of the CNOT therefore applies, with the target distance $T=\min(s_{\mathrm{intra}},4)$, the memory's distance in both directions. The fresh pair opens $T$ cells apart. A primal chain from a hole around the arch at clearance $c$ and back has length $2c+2$, so the arch keeps $c\ge T/2-1$ from every hole. The clearance $c=1/2$ meets this for $T\le3$. For $T=4$ ($d=12$) the creation bridge sits in the middle of the pair, the fresh holes stay $3/2$ from the plane of the loop, and the walk-back starts $3/2$ above the arch, which adds one layer. The arch also stays $7/2$ cells from every boundary and $3/2$ from the dislocation core. With these rules, the exact distance equals that of the memory in both directions, namely $2$, $3$ and $4$ at $d=6$, $9$ and $12$. The stabilizer tracker certifies a Hadamard, a control without the closing bridge decoheres, and the decoded pipeline is deterministic at $p=0$ with and without further layers after the gate. Two stacked gates need the same separation in time, between the two arches and between the two fresh pairs, which takes $0$, $1$ and $2$ identity layers between them at $d=6$, $9$ and $12$, respectively. With these gaps, $\bar{H}\bar{H}$ is a coherent identity with distances $2$, $3$ and $4$, equal to the memory's. The noisy benchmark is included in Sec.~\ref{subsec:arch_results}.

\subsection{Logical phase gate via the rebit encoding}\label{subsec:logical_S}

Every operation above, Pauli gates, CNOT, Hadamard, and $X$/$Z$-basis preparation and readout, is real in the computational basis. Correlation surfaces compatible with $X$/$Z$ measurement patterns implement only real Clifford gates~\cite{Tournaire2026dlatticedefect}. The phase gate $\bar{S}=\mathrm{diag}(1,i)$ is complex, so no braid or dislocation pattern can realize it directly, and in the original proposal it consumes distilled magic states~\cite{raussendorf_harrington_goyal_2007,bravyi_kitaev_2005_magic}. Following Ref.~\cite{Tournaire2026dlatticedefect}, we instead use the Rudolph--Grover rebit encoding~\cite{rudolph_grover_2002_rebit,delfosse_2015_rebit_wigner}, which stores an $n$-qubit state in $n+1$ rebits by separating real and imaginary parts,
\begin{align}
  \ket{\psi}&=\sum_{v\in\mathbb{Z}_2^n} r_v e^{i\theta_v}\ket{v}\nonumber\\
  \longmapsto\;
  \ket{\psi^{\mathrm{RE}}}&=\sum_{v\in\mathbb{Z}_2^n} r_v\bigl(\cos\theta_v\ket{v}\otimes\ket{R}+\sin\theta_v\ket{v}\otimes\ket{I}\bigr),
  \label{eq:rebit_encoding}
\end{align}
with $\ket{R}\equiv\ket{0}$ and $\ket{I}\equiv\ket{1}$ on one ancillary $I/R$ rebit. Real gates and $X$/$Z$ measurements act on the computational rebits without touching the $I/R$ rebit, and multiplication by $i$ acts on the encoding as $\mathbf{1}\otimes XZ$. Hence $Y_j=iX_jZ_j$ encodes as the real CSS operator $Y_j^{\mathrm{RE}}=(XZ)_j\otimes(XZ)_{I/R}$, the $+1$ $\bar{Y}$ eigenstate $(\ket{0}+i\ket{1})/\sqrt{2}$ encodes as a Bell pair $(\ket{0}\otimes\ket{R}+\ket{1}\otimes\ket{I})/\sqrt{2}$, which can be prepared using only Hadamard and CNOT gates, and the phase gate becomes the two-rebit \emph{real} Clifford gate~\cite{Tournaire2026dlatticedefect}
\begin{align}
  S_j^{\mathrm{RE}}&=\mathrm{CNOT}_{j,I/R}\,\mathrm{CZ}_{j,I/R},\nonumber\\
  \mathrm{CZ}_{j,I/R}&=H_{I/R}\,\mathrm{CNOT}_{j,I/R}\,H_{I/R},
  \label{eq:S_rebit}
\end{align}
with $j$ the control and $I/R$ the target of both CNOTs. 
No magic state enters anywhere. Our compilation applies the plain CNOT first and the Hadamard-conjugated one second, with the final Hadamard on $I/R$ absorbed into the readout basis. As an operator, with the CNOT acting first, this is $\mathrm{CZ}_{j,I/R}\mathrm{CNOT}_{j,I/R}=(S_j^{\mathrm{RE}})^\dagger$, the encoded $\bar{S}^\dagger$. Since $\bar{S}^\dagger=\bar{S}\bar{Z}$, the two differ by a logical Pauli $\bar{Z}_j$, which the classical frame absorbs.

We compile it with the computational rebit $j$ primal-encoded and the $I/R$ rebit dual-encoded, so both CNOTs are mixed-sublattice braids, and the Hadamard on $I/R$ between them is a dislocation applied to its dual tubes (Fig.~\ref{fig:gate_geometry}(e)). In a mixed-sublattice braid, the dual qubit is the control (Sec.~\ref{subsec:logical_cnot}), so each braid realizes $\mathrm{CNOT}_{I/R,j}=(H_jH_{I/R})\mathrm{CNOT}_{j,I/R}(H_jH_{I/R})$. The Hadamards on $I/R$ are absorbed by its dual encoding, which exchanges its two sectors and is taken into account in the readouts (Sec.~\ref{subsec:s_results}). The Hadamards on $j$ before the first braid and after the second are not applied. The composite therefore realizes $\bar{S}$ up to a Hadamard frame on $j$, that is $\bar{H}_j\bar{S}\bar{H}_j$, which fixes $\bar{X}_j$ and maps $\bar{Z}_j$ to $\bar{Y}_j$ [Eq.~(\ref{eq:29})]. In our benchmarks $j$ is prepared and read in a Pauli basis, so the frame only exchanges its input and output bases. In a circuit, it is removed by a Hadamard on $j$ before and after the gate.

The rebit $\bar{S}$ is laid out by the same separation rules, with the target distance $T=\min(s_{\mathrm{intra}},4)$. Each braid is a primal loop of $j$ around the lower dual hole of $I/R$. The loop is open at one height. A chain across this opening, passing next to the hole, would close the loop together with a short arc of $j$ and undo the braid. That chain has length $2c+1$ at clearance $c$, so the loop keeps $c\ge(T-1)/2$ from the hole. The home column of $j$ leaves for each braid and rejoins it $T$ layers higher, so that a chain straight across the gap is $T$ long. The Hadamard on $I/R$ is the arch Hadamard of Sec.~\ref{subsec:logical_H} moved to the dual sublattice, with the same settings, and $T$ layers separate it from each braid. Its dislocation displaces the lattice only over a slab that contains $I/R$ and not $j$. Where the edge of that slab meets the cut, the displacement ends on a line, and that line ends short logical chains like a boundary. The tubes of $I/R$ and the home columns of $j$ therefore stay $T$ from it, which puts the two rebits at least $2T$ apart. With these rules, the stabilizer tracker certifies the $\bar{S}$ action of Sec.~\ref{subsec:s_results} at $d=6$, $9$ and $12$, the decoded pipeline is deterministic at $p=0$, and both runs of the gate have distances $2$, $3$ and $4$, the distance of the memory on the same lattice.

With $\{\bar{X},\bar{Z},\overline{\mathrm{CNOT}},\bar{H},\bar{S}\}$ realized as defect constructions, the full Clifford group is available with no magic-state overhead, with the CNOT, the Hadamard and $\bar{S}$ at the overall distance of the memory. A universal set also needs a non-Clifford gate such as $\bar{T}$. Below we outline how it can be added by magic-state injection and list the steps that remain open.

\subsection{Outlook: toward the $\bar{T}$ gate by magic-state injection}\label{subsec:magic_T}

The gate $\bar{T}=\mathrm{diag}(1,e^{i\pi/4})$ is not a Clifford operation. The gate is applied by teleportation~\cite{gottesman_chuang_1999_teleportation,zhou_leung_chuang_2000}, i.e., consuming one copy of the magic state $\ket{\bar{A}}=(\ket{\bar{0}}+e^{i\pi/4}\ket{\bar{1}})/\sqrt{2}$.
\begin{equation}
\begin{quantikz}[column sep=0.9em]
\lstick{$\ket{\bar{\psi}}$} & \ctrl{1} & & \gate{\bar{S}^{\,m}} & \rstick{$\bar{T}\ket{\bar{\psi}}$}\\
\lstick{$\ket{\bar{A}}$} & \targ{} & \meter{m} &&
\end{quantikz}
\label{eq:T_gadget}
\end{equation}
Here, a $\overline{\mathrm{CNOT}}$ from the data qubit onto the ancilla is followed by a $\bar{Z}$ readout of the ancilla. The outcome $m=0$ leaves $\bar{T}\ket{\bar{\psi}}$ directly, while $m=1$ leaves $\bar{T}^\dagger\ket{\bar{\psi}}$, repaired by the conditional $\bar{S}$ (since $\bar{S}\bar{T}^\dagger=\bar{T}$), which therefore fires on average half of the shots. Every Clifford ingredient of the gadget is already a defect construction in our library, with mutually consistent encodings. 
The CNOT is the all-primal braid of Sec.~\ref{subsec:logical_cnot} between the primal-encoded data qubit and the freshly injected primal-encoded ancilla, and the conditional $\bar{S}$ is the rebit composite of Sec.~\ref{subsec:logical_S}, whose computational rebit is that same primal-encoded data qubit. In the original proposal, the conditional $S$ itself consumed distilled $\ket{Y}$ ancillas, and the rebit $\bar{S}$ could remove that second distillation tower if the magic state is rebit-encoded (see below)~\cite{raussendorf_harrington_goyal_2007,Tournaire2026dlatticedefect}.

The magic state cannot be prepared by $X$/$Z$ boundary measurements and is instead \emph{injected} when the ancilla's defect pair is created~\cite{Tournaire2026dlatticedefect}. 
To inject a physical state into a logical qubit, we modify the defect geometry at the input boundary. Rather than having two open-ended tubes, we create the pair with the two columns that are joined on the input plane by a $Z$-measured connector containing a single-qubit gap. There, the punctual qubit $q^{\star}$ is measured in a freely chosen basis instead of $X$. The stabilizer tracker verifies that after the bulk measurements both $X_{q^\star}\bar{X}$ and $Z_{q^\star}\bar{Z}$ stabilize the state of $q^\star$ and the encoded qubit. These are the stabilizers of a Bell pair, establishing maximal entanglement between the physical and logical qubits. Then, any state of the single physical qubit $q^\star$ teleports into the logical qubit. When performing teleportation by measuring half of a Bell pair, the transferred state acquires a complex conjugation. Projecting $q^\star$ onto $\ket{\phi}$ leaves the logical qubit in $\ket{\bar{\phi}^{\,*}}$. The stabilizer tracker confirms this for $q^\star$ measured in $X$, $Y$ and $Z$, which prepares the corresponding logical eigenstates.

The price is that injection is \emph{not} topologically protected, since the measurement lines shrink to the single qubit $q^\star$ and the connector region has code distance one, allowing a single physical error to propagate into a logical error. The injected magic state therefore carries an error probability $p_A$, set by local physical rates, and is not suppressed by the code distance.

Three steps remain open. First, rebit $\bar S$ acts on rebit-encoded states, whose amplitudes are real and whose phases are carried by the shared $I/R$ rebit. A complex $\ket{\bar A}$ on a fresh ancilla is outside this encoding, so the phase of $\bar T$ must enter through the $I/R$ rebit, for example as a real non-Clifford gate on $j$ and $I/R$. Otherwise, the conditional $\bar S$ must consume distilled $\ket{\bar Y}$ states as in the original proposal. Second, homodyne detection of a GKP qubit reads only Pauli observables, therefore a magic state cannot be injected by measuring $q^\star$ in a non-Pauli basis. Instead, $q^\star$ would be prepared in a GKP magic state before the CZ gates and measured in $X$. Third, the injected state carries the unsuppressed error $p_A$ and must be distilled, for example by 15-to-1 distillation~\cite{bravyi_kitaev_2005_magic}, which we have not compiled or simulated. A noisy $\bar T$ is also beyond the stabilizer simulator used here.

\section{Theoretical Analysis of the Gate Logical Error Rates}\label{sec:theory_fidelity}

In this section, we derive leading-order, sub-threshold estimates of the logical error probabilities for the quantum memory, and the logical Pauli, CNOT and Hadamard gates of Sec.~\ref{sec:mbqc_model}. Our objective is to relate the logical error probabilities to the physical measurement error probability and the geometry of the gate implementation. 
Decoding is modeled as minimum-weight perfect matching on the check set of Sec.~\ref{subsec:stabilizers}. 

The analytical estimates depend on three parameters: (i) the transverse lattice size, $s_1=s_2=d$, from which the per-sector distances of Eq.~\eqref{eq:Id_two_distances} follow; (ii) the computational depth, $L$, defined as the number of $z$-layers separating the input and output planes; and (iii) the physical measurement error probability, $p$. The latter parameter represents the measurement error probabilities $e_{v,\lambda}$ derived in Eq.~\eqref{eq:pauli_errors}, which depend on the underlying optical noise parameter $\sigma_0$. To obtain analytical estimates, we assume that these probabilities are small and approximately uniform, allowing us to characterize them by a single parameter $p$. Since our numerical benchmarks probe logical errors through measurements in a specified logical basis, we derive error probability estimates separately for the two logical readout sectors: An $\bar{X}\!\to\!\bar{X}$ run measures only the $\bar{X}$ readout and a $\bar{Z}\!\to\!\bar{Z}$ run only $\bar{Z}$, so error budgets are stated per readout sector.

Central to our analysis is the {\it code distance}, defined as the minimum number of physical measurement errors that flip the logical readout without violating any stabilizer check. We determine this distance numerically for each gate implementation and lattice geometry using \texttt{Stim}~\cite{gidney_2021_stim}.
Specifically, Stim constructs a detector error model from the compiled circuit, associating a detector with each stabilizer check and a logical observable with each readout being tested. We then identify the shortest undetectable logical error composed of elementary errors that each flips at most two checks. This procedure yields the exact code distance when all elementary errors satisfy this condition and an upper bound otherwise. The construction of the detector error model also verifies that all stabilizer checks are deterministic in the absence of noise.

\subsection{Boundary effects of the RHG lattice: truncated checks at the time and side boundaries}
\label{subsec:time_boundary}
\label{subsec:side_boundary}

\begin{figure}[!t]
    \centering
    \includegraphics[width=1.0\linewidth]{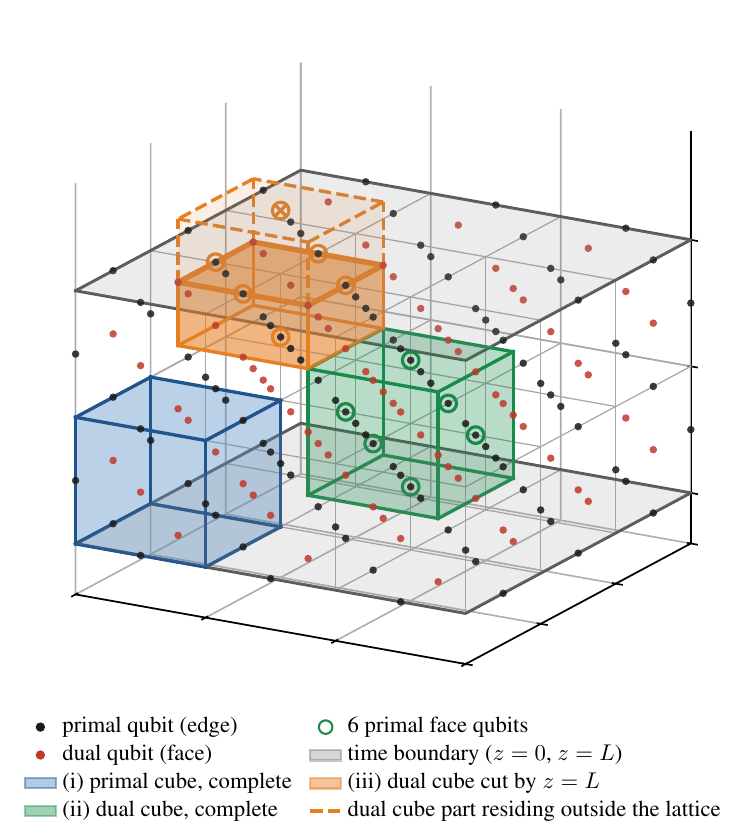}
    \caption{Checks at the time boundaries ($d{=}3$, $L{=}2$ block, no defect tubes; gray: the input and output planes). A primal cube (i) is complete in every layer, and a bulk dual cube (ii) checks its six primal face qubits (rings). The dual cube centered on the output plane (iii) is cut by it. Its part outside the lattice is dashed, and it keeps only five face qubits (the sixth, orange $\otimes$, lies outside the lattice).
    }
    \label{fig:time_boundary}
\end{figure}

The logical error probabilities derived in Secs.~\ref{subsec:id_scaling}-\ref{subsubsec:hadamard_scaling} depend on which error chains can terminate at the boundaries of the finite RHG lattice without producing a detectable syndrome. We therefore first establish the boundary conditions of our simulated lattice, paying attention to truncated stabilizer checks at the input, output, and side boundaries. These conditions determine the allowed endpoints of undetected error chains and consequently the logical code distances used in the following sections.

The finite lattice geometry truncates the cube checks at its boundaries~\cite{Zou_2026_algebraic_topology_principles}. In our MBQC model, the lattice consists of one input layer, one output layer, and $L-1$ bulk layers. At time boundaries, primal cubes, centered in half-integer $z$, are never cut. The dual cubes centered on the input plane $z=0$ and the output plane $z=L$ retain five of their six face qubits, or four or three where a time boundary meets one or two side faces. The product of the stabilizers of the surviving faces leaves no residual $Z$ factor, so each truncated star defines a stabilizer check, and the decoder uses it (Fig.~\ref{fig:time_boundary}). This cancellation follows from the connectivity of the finite cluster-state graph: the links extending beyond the lattice boundary are absent, and every remaining qubit contributes an even number of $Z$ factors to the stabilizer product.
An error on an input- or output-plane qubit, including the qubits of the readout representatives themselves, therefore flips two checks like any bulk error, and a temporal error chain is flagged where it meets a time boundary. For a $\bar{Z}$-basis readout, the output qubits are measured in $Z$. The truncated primal cubes just below the output plane then leave $Z$ factors on four output qubits, and their parity including those $Z$ outcomes again defines a check that flags flips of the readout qubits.

\begin{figure*}[!t]
    \centering
    \includegraphics[width=0.94\linewidth]{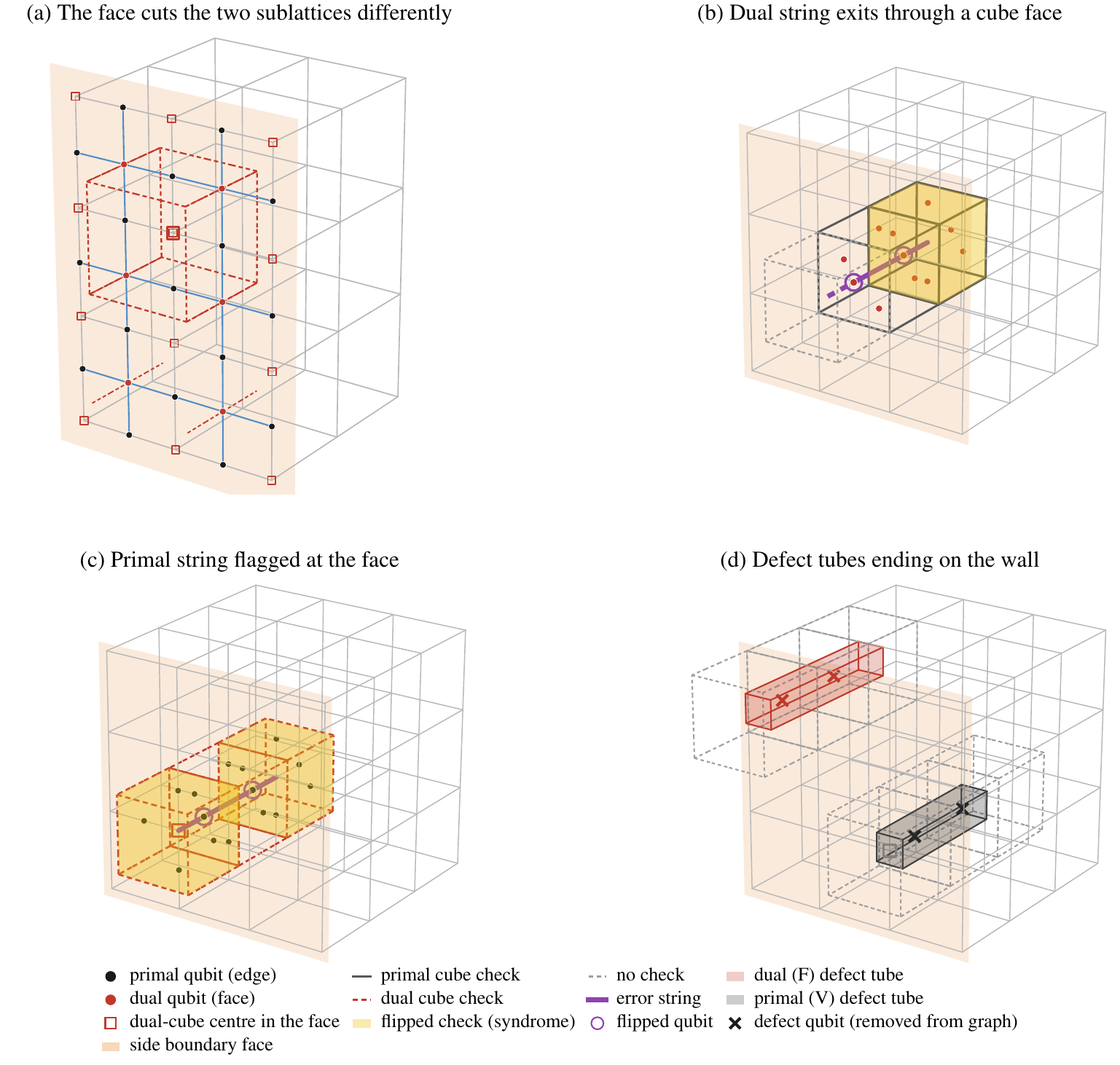}
    \caption{Stabilizer checks and error chains at the side boundaries 
    of the RHG lattice.  
    {\bf (a)} A side boundary at an integer coordinate plane, with its layer of weight-5 truncated dual cubes (empty squares). 
    {\bf (b)} A dual-sector error chain leaving the lattice through the face of a complete primal cube. 
    {\bf (c)} A primal-sector error chain terminating on the face at a truncated dual cube. 
    {\bf (d)} Defect tubes act as boundaries of the matching graph for error chains of their respective sublattice. Where a primal defect tube meets the side boundary, the corresponding in-face cube 
    loses a face qubit and no longer defines a stabilizer 
check. The defect tube qubits (crosses) are removed from the 
cluster-state graph before the application of the CZ gates.}
    \label{fig:side_boundary}
\end{figure*}

Unlike the time boundaries, which detect the endpoints of both error chains in both sectors, the side boundaries allow dual-sector chains to terminate without producing a syndrome (Fig.~\ref{fig:side_boundary}). This difference affects the logical code distances.

The four side faces $x\in\{0,s_1\}$, $y\in\{0,s_2\}$ lie at integer coordinates, which correspond to the cell-boundary planes of the primal sublattice and cell-center planes of the dual sublattice,  see Fig.~\ref{fig:side_boundary}(a). Primal cubes remain complete up to the face, so a dual-sector chain can leave the lattice through the face of the last primal cube without flipping its parity (producing 
a detectable syndrome), see Fig.~\ref{fig:side_boundary}(b). 
The check that would flag its endpoint lies outside the lattice. The dual cubes centered on a face retain five of their six faces and  again define valid checks, so a primal-sector chain that ends on the face is flagged, Fig.~\ref{fig:side_boundary}(c). The side faces are therefore open to dual-sector chains and closed to primal-sector chains, corresponding to the two boundary types of the surface code~\cite{dennis_kitaev_landahl_preskill_2002}.

\subsection{Identity gate: Quantum memory}
\label{subsec:id_scaling}

We begin by analyzing the simplest operation, the identity gate, in which a logical qubit is stored and propagated through the RHG lattice without undergoing a logical operation. The logical qubit is encoded in a pair of primal defect tubes, and its reliability is determined by the shortest undetectable error chains that can corrupt the logical observables. Using the boundary conditions established in Sec.~\ref{subsec:side_boundary} we identify these error paths and estimate the corresponding logical error probabilities.

\begin{figure*}[!t]
    \centering
    \includegraphics[width=0.8\linewidth]{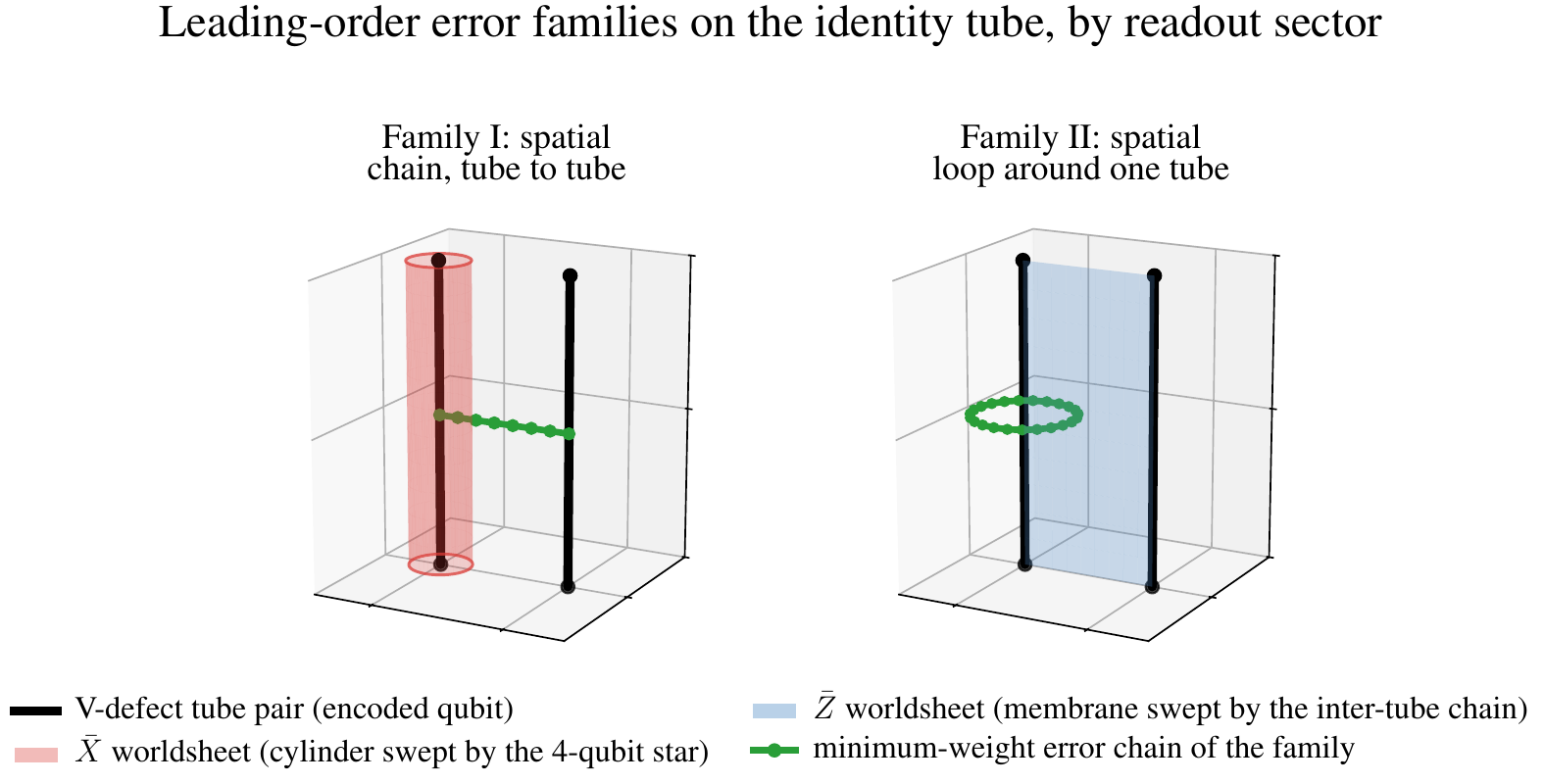}
    \caption{Two families of error chains responsible for leading-order logical failures in the quantum memory. Black: the pair of primal defect tubes encoding a logical qubit; 
    Red: the $\bar{X}$ worldsheet (a cylinder surrounding  one tube); 
    Blue: the $\bar{Z}$ worldsheet (a membrane spanning the two tubes); 
    Green: representative minimum-weight undetectable error chains, with their weights and multiplicities indicated.
    Family I corresponds to spatial chains connecting the two defect tubes and crossing the $\bar{X}$ worldsheet, thus flipping the $\bar{X}$ readout.  Family II corresponds to loops around a single defect tube and crossing the $\bar{Z}$ worldsheet, thus flipping the $\bar{Z}$ readout. The two families give rise to the leading order contributions in Eqs.~\eqref{eq:Id_scaling}--\eqref{eq:Id_scaling_Z}, respectively.}
    \label{fig:id_tube_families}
\end{figure*}

Let $N$ be the number of logical qubits in the register. The two tubes of a logical qubit (Sec.~\ref{sec:mbqc_model}) have a point-like ($1\times1$) cross-section and the separation $s_{\mathrm{intra}} \equiv y_2-y_1 = \lfloor s_2/3 \rfloor$. When extended along $z$, the $\bar{X}$ star traces a \emph{cylinder} around one tube, and the $\bar{Z}$ string of $s_{\mathrm{intra}}$ qubits traces a membrane spanned between the two tubes (Fig.~\ref{fig:id_tube_families}). An undetected error chain corrupts a readout when it crosses the corresponding worldsheet an odd number of times. Since time boundaries flag every chain that ends on them, undetected open chains can terminate only on defect tubes and, for dual-sector chains, on the side faces~\cite{dennis_kitaev_landahl_preskill_2002,raussendorf_harrington_goyal_2007}. The two sectors therefore have the code distances
\begin{equation}
d_{\bar{X}} \;=\; s_{\text{intra}},
    \qquad
    d_{\bar{Z}} \;=\; \text{perimeter of a single tube}.
    \label{eq:Id_two_distances}
\end{equation}
An $\bar{X}$-flipping chain is a primal-sector chain. It cannot end on a side face, so the shortest such chain joins the two tubes of the pair. A $\bar{Z}$-flipping chain is a dual-sector loop around a tube. For point-like tubes, the perimeter is fixed at $d_{\bar{Z}}=4$ at every lattice size, determined by the four qubits adjacent to the punctured column. Wider tubes would increase the code distance in proportion to their perimeter, but all tubes in this work are point-like, so the code distance in the $\bar{Z}$ sector does not scale with $d$ in this geometry. The code distances computed from the compiled memory circuits confirm both values, with $d_{\bar{X}}=2$, $3$ and $4$ for $d=6$, $9$ and $12$, respectively, and $d_{\bar{Z}}=4$ for every lattice size $d$ tested.

Two families of error chains give rise to the leading-error logical failures (Fig.~\ref{fig:id_tube_families}). Family I corresponds to a spatial chain in one $z$-slice that joins the two tubes. It crosses the $\bar{X}$ cylinder once, and minimum-weight matching misdecodes it once their number reaches $\lceil d_{\bar{X}}/2\rceil$~\cite{dennis_kitaev_landahl_preskill_2002, PhysRevA.86.032324}. Family II is its $\bar{Z}$-sector counterpart, a loop around one tube, for which decoding can fail when the number of errors reaches $\lceil d_{\bar{Z}}/2\rceil$ around one tube. Both types of failures can occur in any of the $L$ layers, so the logical error probabilities in the two sectors for an identity ({\rm Id}) operation are estimated as
\begin{align}
    P^{\mathrm{Id}}_{\bar{X}}
    \;&\approx\; A\, L
    \left( \tfrac{p}{p_{\mathrm{th}}} \right)^{\!\lceil d_{\bar{X}}/2 \rceil},
    \label{eq:Id_scaling}\\
    P^{\mathrm{Id}}_{\bar{Z}}
    \;&\approx\; B\, L
    \left( \tfrac{p}{p_{\mathrm{th}}} \right)^{\!\lceil d_{\bar{Z}}/2 \rceil},
    \label{eq:Id_scaling_Z}
\end{align}
where $A,B=\mathcal{O}(1)$ account for the multiplicity of error paths on the matching graph. Here, $P^{\mathrm{Id}}_{\bar{X}}$ ($P^{\mathrm{Id}}_{\bar{Z}}$) is the probability of an incorrect logical $\bar X$ ($\bar Z$) readout after the identity operation, $p$ is the physical error probability, and $p_{\mathrm{th}}$ is the RHG threshold for the chosen noise model and decoder~\cite{raussendorf_harrington_goyal_2007,PhysRevLett.98.190504,higgott_pymatching_2022}. 

Neither estimate includes an explicit term independent of $L$, because a single readout error is detected like any other error. Near the time boundaries, the truncated checks change the counting of short error chains, effectively shifting $L$ by a constant of order one. The noise model also introduces correlation between the measurement errors of neighboring modes (App.~\ref{app:noise_model}), which the decoder, using marginal rates, ignores. In the above estimates,
we assume that these correlations modify the coefficients
but not the exponents.

\subsection{Logical Pauli operators $\bar{X}$ and $\bar{Z}$}
\label{subsubsec:xz_scaling}

A frame-tracked Pauli operator requires no additional physical operations on the lattice  (Sec.~\ref{subsec:logical_X_Z}). For every $L$, the logical error probabilities are equal in all sectors,
\bea
P^{\bar{X}\text{-gate}} = P^{\bar{Z}\text{-gate}} = P^{\mathrm{Id}}, 
\eea
The equality is exact, i.e., it holds to all orders in the physical error rate $p$ and not only for the leading-order terms of Eqs.~\eqref{eq:Id_scaling} and~\eqref{eq:Id_scaling_Z}, because the lattice and the matching problem are unchanged. This is consistent with the $\bar{X}$ and $\bar{Z}$ rows of Table~\ref{tab:gate_success}.

In contrast, if we choose to implement the logical Pauli gates by a topological approach, we must account for the imperfections of the applied physical gates. The logical gate is then implemented by applying a physical Pauli gate to every qubit in the support of the logical operator in one $z$ slice. We call these the support qubits. For $\bar{Z}$, they are the $s_{\mathrm{intra}}$ qubits of the $Z$-string joining the two tubes, and for $\bar{X}$, they are the four qubits of the $X$-star around one tube. Suppose that each support qubit receives an extra single-qubit gate with failure probability $p_{\mathrm{gate}}$. This introduces additional errors in a single $z$ layer of a minimal error path. In that layer, the support qubits carry an elevated error rate, which we estimate phenomenologically as $p+p_{\mathrm{gate}}$ and assume to remain below threshold. The additional logical error probability, caused by physically implementing a logical Pauli gate, is thus estimated as
\begin{equation}
    \Delta P_{\bar{X}}
    \;\approx\;
    A\!\left[
    \left(\tfrac{p+p_{\mathrm{gate}}}{p_{\mathrm{th}}}\right)^{\!\lceil d_{\bar{X}}/2\rceil}
    \!-\left(\tfrac{p}{p_{\mathrm{th}}}\right)^{\!\lceil d_{\bar{X}}/2\rceil}
    \right]. \label{eq:pauli_gate_noise}
\end{equation}
This probability is exponentially suppressed when increasing $d_{\bar{X}}$ as is the bulk contribution.  The corresponding correction to the $\bar{Z}$ readout, arising from the physical implementation of $\bar{X}$, has the constant exponent $\lceil d_{\bar{Z}}/2\rceil=2$.

\subsection{Braided CNOT}\label{subsubsec:cnot_scaling}

The braid of Sec.~\ref{subsec:logical_cnot} occupies $\Lambda_{\mathrm{CNOT}}$ layers and involves  two logical qubits and the braiding dual tube. Its depth grows with the separation of the two qubits, because the ring must travel around the target at a fixed clearance (minimum separation). %
The proximity of defects of opposite-type shortens the code distance only if an error chain can wrap around one defect and terminate on the other. The clearance $\delta=3/2$ ensures that  every such error chain is at least as long as the memory's. The boundary padding similarly protects against error chains that terminate  on the lattice boundaries. With these clearances, the logical error probability retains the exponent of the quantum memory. %
For the joint $\bar{X}\!\to\!\bar{X}$ readout, whose success requires both readouts to be correct, the probability that at least one of the two logical $\bar X$ readouts is incorrect after the CNOT is estimated as
\begin{equation}
    P^{\mathrm{CNOT}}_{\bar{X}\bar{X}}
    \;\approx\;
    A \bigl( 2L + c_b\,\Lambda_{\mathrm{CNOT}} \bigr)
    \left( \tfrac{p}{p_{\mathrm{th}}} \right)^{\!\lceil d_{\bar{X}}/2 \rceil},
    \label{eq:cnot_scaling}
\end{equation}
where $c_b=\mathcal{O}(1)$ accounts for 
additional error paths associated with the braid,
and $L$ is the number of identity layers surrounding the gate. The factor $2L$ accounts for errors accumulated by the two logical qubits during the identity operation, while $c_b\Lambda_{\mathrm{CNOT}}$ 
accounts for the additional contribution from the braid.
Importantly, the braid preserves the logical error-suppression exponent
of the identity operation in the $\bar{X}$ sector.

In the $\bar{Z}$ sector, the braid preserves the quantum
memory's code distance $d_{\bar{Z}}=4$ for $d=9,12$,
while at $d=6$ the distance is reduced to $3$, as discussed
in Sec.~\ref{subsec:logical_cnot}. This reduction does not
change the corresponding leading-order error-suppression
exponent, since $\lceil d_{\bar{Z}}/2\rceil=2$ in both
cases. Moreover, the overall code distance of the CNOT
remains equal to that of the quantum memory for all
lattice sizes considered.

\subsection{Hadamard}
\label{subsubsec:hadamard_scaling}

The Hadamard gate of Sec.~\ref{subsec:logical_H} transforms $\bar{X}$ into $\bar{Z}$, and vice versa. It occupies $\Lambda_H=4$ layers at $d=6$ and $9$, and $5$ layers at $d=12$, and returns the logical qubit to its home columns. As a result, its bulk contribution to the logical error probability is that of the identity tube,  with the two sectors exchanged at the crossing. The decoder recovers the deformed cells at the cut and follows error chains through it. Since every qubit lies in a local stabilizer check (Sec.~\ref{subsec:logical_H}), the gate adds no additional terms linear in $p$. We thus estimate
\begin{align}
    P^{H}_{\bar{X}\to\bar{Z}}
    \;&\approx\;
    A\, L_{<}
    \left( \tfrac{p}{p_{\mathrm{th}}} \right)^{\!\lceil d_{\bar{X}}/2 \rceil}
    + B\, L_{>}
    \left( \tfrac{p}{p_{\mathrm{th}}} \right)^{\!\lceil d_{\bar{Z}}/2 \rceil},
    \label{eq:h_scaling_XZ}\\
   P^{H}_{\bar{Z}\to\bar{X}}
    \;&\approx\;
    B\, L_{<}
    \left( \tfrac{p}{p_{\mathrm{th}}} \right)^{\!\lceil d_{\bar{Z}}/2 \rceil}
    + A\, L_{>}
    \left( \tfrac{p}{p_{\mathrm{th}}} \right)^{\!\lceil d_{\bar{X}}/2 \rceil}.
    \label{eq:h_scaling_ZX}
\end{align}
Here, $P^{H}_{\bar{X}\to\bar{Z}}$ is the probability of an incorrect logical $\bar Z$ output readout when the Hadamard gate maps an input $\bar X$ observable to $\bar Z$. An analogous definition holds for $P^{H}_{\bar{Z}\to\bar{X}}$. $L_{<}$ ($L_{>}$) denotes  the number of layers below (above) the crossing. 
Thus, for either readout channel,
errors accumulate in both logical sectors during the
Hadamard operation, whereas for the quantum memory,
errors accumulate in a single sector for a given
readout basis.

\section{Fault-Tolerance Thresholds and Logical Gate Performance}
\label{sec:results}

In this section, we numerically investigate the fault-tolerant performance of the logical gates constructed in the preceding sections. Using the physical noise model developed in Sec.~\ref{sec:noise_model}, we simulate the implementation of quantum memory and logical Clifford gates on photonic cluster states. We evaluate the logical error probabilities by considering the accumulated physical noise arising from individual optical elements, followed by syndrome extraction and error correction. For each gate, we examine how the logical error probability depends on the noise parameter, lattice size, and temporal depth, and assess the conditions for fault tolerance.

We construct RHG lattices with transverse dimensions $s_1=s_2=d$. For the quantum memory, we consider lattice sizes $d=6,9,12,15$, while for the CNOT, Hadamard, and phase gates, we use $d=6,9,12$, with additional lattice padding as required by their respective gate geometries.
Measurement errors are sampled according to the GKP noise
model of Sec.~\ref{sec:noise_model} with noise parameter $\sigma_0$. Syndromes are decoded by minimum-weight perfect matching (with fixed edge weights, except in Sec.~\ref{subsec:soft_decoding}). A simulation run is \emph{successful} if the decoded logical readout agrees with the ideal outcome. 
The logical error probability is estimated as
$ \varepsilon=\frac{N_{\rm failed}}{N_{\rm shots}}$,
where $N_{\rm failed}$ is the number of unsuccessful
simulation shots and $N_{\rm shots}$ is the total number
of shots.

Unless stated otherwise, each data point is based on $10^3$ simulation shots, and the logical readout is performed in the $\bar{X}\!\to\!\bar{X}$ basis. Random guessing gives a logical error probability of $1/2$ for a single-qubit readout and $3/4$ for a two-qubit joint readout. We report thresholds in terms of both $\sigma_0$ and decibels, using Eq.~\eqref{eq:dB_convention}.
As a reference, $\sigma_0 = 0.06$, $0.07$, $0.08$, and $0.09$ correspond to $21.4$, $20.1$, $18.9$, and $17.9$~dB, respectively. 
All threshold estimates are reported with one-standard-deviation confidence intervals obtained by bootstrapping the simulation results. 
These intervals quantify only statistical uncertainty. Systematic uncertainties associated with the choice of fitting range are larger, as discussed in Sec.~\ref{secVIIA}.

\subsection{Quantum memory: identity layers}
\label{secVIIA}
\begin{figure*}[!t]
    \centering
    \includegraphics[width=1.0\textwidth]{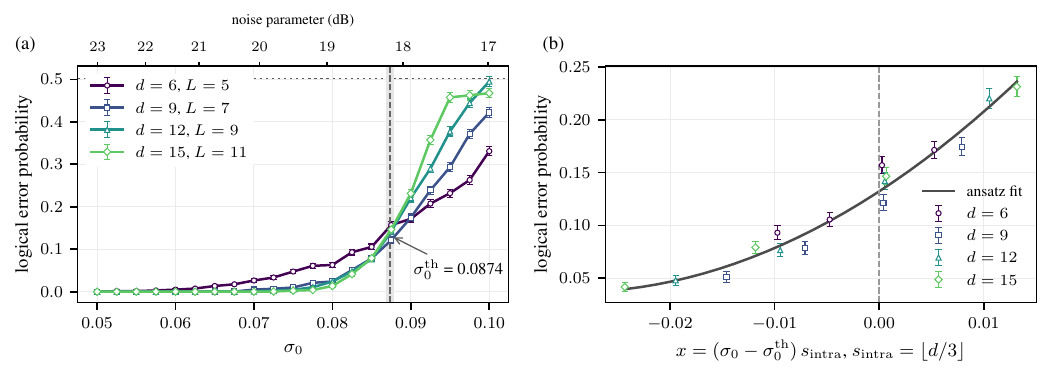}
    \caption{
Fault-tolerance threshold of the quantum memory with noiseless temporal boundaries, for $(d,L)=(6,5),(9,7),(12,9),(15,11)$, in the $\bar{X}\to\bar{X}$ channel with $2\times10^3$ shots per data point. {\bf (a) } Logical error probability as a function of the noise parameter $\sigma_0$. The dashed line and shaded region mark the fitted threshold and its 68\% bootstrap interval. {\bf  (b)} Finite-size scaling collapse against $x=(\sigma_0-\sigma_0^{\mathrm{th}})\,s_{\mathrm{intra}}$ over the fitting window.
    }
    \label{fig:memnbAR}
\end{figure*}

\begin{figure}[t]
    \centering
    \includegraphics[width=1.0\linewidth]{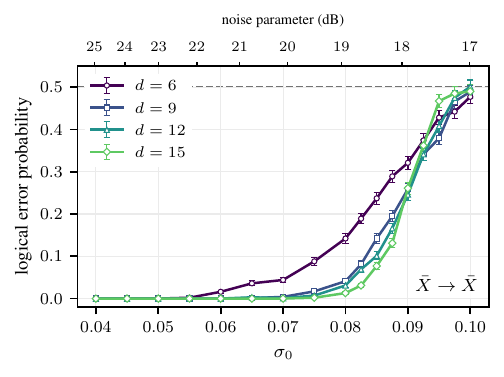}
\caption{%
{Logical error probability of quantum memory implemented over a fixed temporal depth of $L=10$ with noisy temporal boundaries for lattice sizes $d=6,9,12,15$. 
The identity operation is assessed in the $\bar X\rightarrow\bar X$ channel under GKP noise, using $10^3$ shots per data point. The dashed horizontal line indicates the random-guess error probability of $1/2$.
}}  
    \label{fig:mem1000}
\end{figure}

\begin{figure*}[!t]
    \centering
    \includegraphics[width=1.0\textwidth]{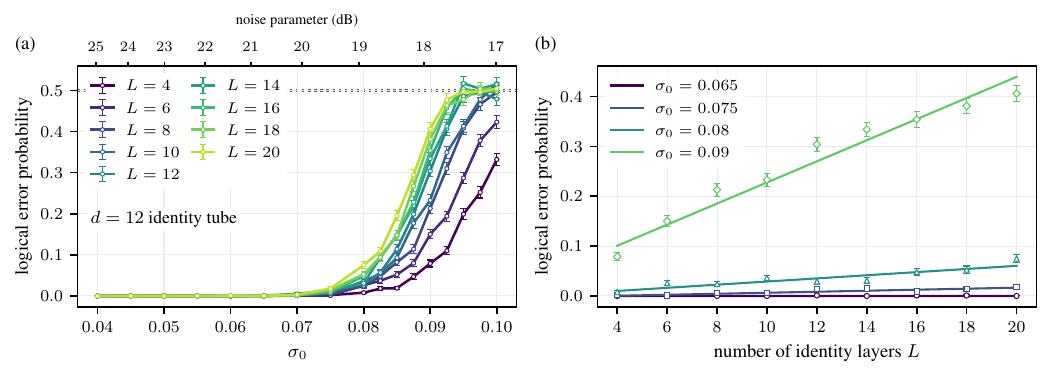}
    \caption{Logical error probability of the memory as a function of the temporal depth $L$, for a fixed lattice size $d=12$ in the $\bar X\to\bar X$ channel, with $10^3$ simulation shots per data point.
    {\bf (a)} Logical error probability versus $\sigma_0$ for depths $L\in[4,20]$.
    ({\bf b)} Logical error probability versus $L$ for selected values of $\sigma_0$, with linear fits.}
    \label{fig:memlayers12}
\end{figure*}

The memory benchmark is the identity tube, implemented over $L$ temporal layers ($\mathrm{Id}\times L$), with logical errors evaluated in the distance-scaled $\bar{X}\to\bar{X}$ channel. Since the error budget, Eq.~\eqref{eq:Id_scaling}, contains no term independent of $L$, identifying a fault-tolerance threshold requires a computational depth that grows with the lattice size. 
The cleanest threshold experiment also removes the noise from the time boundaries. To extract the bulk fault-tolerance threshold, we consider a family of lattices in which both the transverse dimensions and the temporal depth increase proportionally. Specifically, 
we consider a family of lattices with
$(d,L)=(6,5),(9,7),(12,9),(15,11)$.
The two temporal boundary half-layers are noiseless,
such that the effective noisy temporal depth is $L-1$.
The aspect ratio of the noisy portion of the lattice
is therefore fixed at $(L-1)/d=2/3$.
We sweep the noise parameter over $\sigma_0\in[0.05,0.10]$, using $2\times10^3$ simulation shots per data point. As shown in Fig.~\ref{fig:memnbAR}, these simulations clearly resolve the fault-tolerance transition.

We observe the following: below the crossing point, the logical error probability generally decreases with increasing lattice size $d$. This trend is particularly pronounced for $d=6$, which exhibits the highest logical error probability. The ordering of the curves for larger lattices is also maintained, except where the differences between neighboring sizes fall within statistical uncertainty, particularly near the crossing point and at very low logical error probabilities. For example, at $\sigma_0=0.075$, the logical error probability decreases from $4.8\times10^{-2}$ at $d=6$ to $1.0\times10^{-2}$, $4.5\times10^{-3}$, and $2.5\times10^{-3}$ at $d=9$, $12$, and $15$, respectively. The four curves cross at a logical error probability of approximately $0.13$, above which the ordering reverses, indicating that increasing the lattice size no longer improves error correction.
We simultaneously fit the success probabilities
$S=1-\varepsilon$ for the four lattice sizes to the
quadratic scaling ansatz $S=A+Bx+Cx^2$, with the
scaling variable
$x=(\sigma_0-\sigma_0^{\rm th})s_{\rm intra}$ where $s_{\rm intra}=\lfloor d/3\rfloor$.
Here, $A$, $B$, $C$, and $\sigma_0^{\rm th}$ are
common fitting parameters for all lattice sizes.
At $\sigma_0=\sigma_0^{\rm th}$, the scaling variable
vanishes and $S(\sigma_0^{\rm th},d)=A$, independent of $d$, identifying the common crossing point of the fitted curves.
This fit  yields the bulk threshold
\begin{equation}
    \sigma_0^{\mathrm{th,bulk}} = {0.0874 \pm 0.0003}
    \quad ({18.2}~\mathrm{dB}).
    \label{eq:mem_threshold_bulk}
\end{equation}
All six pairwise curve crossings fall within the range $\sigma_0 = 0.084$--$0.090$. The fitting window, $\sigma_0\in[0.0825,0.09]$, was selected according to a criterion established before the data were analyzed: It contains the points for which the logical error probabilities for every lattice size lie between $0.02$ and $0.30$. Fitting over the entire grid yields a threshold of $0.0860$. 

An additional independent estimate for the bulk threshold is obtained by propagating the bulk RHG measurement-error threshold $p_{\mathrm{th}}\approx2.9\%$~\cite{raussendorf_harrington_goyal_2006_ftoqc} through the noise map of Eq.~\eqref{eq:p_theta}, using the bulk variance $\tfrac{67}{3}\,\sigma_0^{2}$ for $X$-measured qubits (see Sec.~\ref{sec:noise_model}). This approach predicts $\sigma_0^{\mathrm{th}}=0.086\pm0.002$ ($18.3$~dB), without fitting the logical error data. 
The numerically extracted bulk threshold of Fig.~\ref{fig:memnbAR} agrees with this independent prediction to within $2\%$.

Having established the bulk fault-tolerance threshold, we now examine the quantum memory at a {\it fixed} depth $L=10$ with noisy temporal boundaries, thus including the noise of initialization and readout (Fig.~\ref{fig:mem1000}). This setting serves as the reference for the logical gates studied in the following subsections. The logical error probability remains below $0.01$ for every lattice size $d$ up to $\sigma_0=0.055$. Below the crossing point, the curves for the four lattice sizes separate clearly. At $\sigma_0=0.08$, the error probability falls from $0.14$ at $d=6$ to $0.041$, $0.031$ and $0.013$ at $d=9$, $12$ and $15$, respectively. The curves approach the random-guess value of $1/2$ near $\sigma_0\approx0.10$. 
To estimate the operational threshold, we again
fit the success probabilities $S=1-\varepsilon$ for the
four lattice sizes to the quadratic scaling ansatz
with common fitting parameters for all lattice sizes.
Applying the finite-size scaling expression over the window $\sigma_0\in[0.0825,0.0875]$, selected based on the same criteria as described above, yields the operational threshold 
\begin{equation}
    \sigma_0^{\mathrm{th}} = {0.0930\pm0.0006}
    \quad ({17.6}~\mathrm{dB}).
    \label{eq:mem_threshold}
\end{equation}
This fitting window contains only three grid points. As a check that does not rely on a fitted scaling form, we locate the crossing of each of the six pairs of curves directly, obtaining a combined estimate of $0.091 \pm 0.002$. This crossing point need not coincide with the bulk threshold of Eq.~\eqref{eq:mem_threshold_bulk}. 
In conventional finite-size scaling, all lattice
dimensions increase proportionally with $d$, as in
the family of lattices considered in Fig.~\ref{fig:memnbAR}, where the depth $L$ increases with $d$. Here, however, all four lattice sizes have the same depth, $L=10$. The $d=6$ lattice is therefore more than twice as deep as its counterpart in the aspect-ratio family, which increases its logical error probability and shifts its crossings with the larger lattices to higher values of $\sigma_0$.

In terms of hardware requirements, the bulk threshold of Eq.~\eqref{eq:mem_threshold_bulk} corresponds to $18.2$~dB of the noise parameter per optical element, approximately $3$~dB beyond the best reported squeezed-vacuum source of $15$~dB~\cite{PhysRevLett.117.110801}.

In Fig.~\ref{fig:memlayers12}, the logical error probability is analyzed once again as a function of the physical noise parameter, while
varying the temporal depth $L$. The observed behavior is consistent with Eq.~\eqref{eq:Id_scaling}: Simulations at $d=12$, spanning $L=4$-$20$ with $10^3$ shots per data point, shows that the logical error probability increases approximately linearly with $L$ in the regime where this dependence can be reliably resolved.
The fitted logical error probability per layer (slope) is $1.0(2)\times10^{-3}$ at $\sigma_0=0.075$, $3.2(3)\times10^{-3}$ at $\sigma_0=0.08$, and $2.1(1)\times10^{-2}$ at $\sigma_0=0.09$.
At $\sigma_0=0.065$, only three runs out of 9000 fail,
preventing us from getting a reliable determination of the slope.
The observed dependence of the logical error probability
on temporal depth further motivates extracting the bulk
fault-tolerance threshold from the scaled-depth family
of Fig.~\ref{fig:memnbAR}, rather than from a fixed-depth family.

\subsection{Quantum memory with analog and correlation-aware decoding}\label{subsec:soft_decoding}

\begin{table}[t]
\caption{Thresholds $\sigma_0^{\mathrm{th}}$ of the quantum memory for the three choices of matching weights, with the noise parameter in dB in brackets and $68\%$ bootstrap intervals. For the correlation-aware weights with noiseless boundaries, we give the interval within which the ordering of the curves with $d$ reverses. Periodic: defect-free lattice with periodic boundaries.}
\label{tab:decoders}
\footnotesize\setlength{\tabcolsep}{2.5pt}
\begin{ruledtabular}
\begin{tabular}{lccc}
Weights & Noiseless boundaries & $L=10$ & Periodic \\
\hline
Fixed & $0.0876(7)$ [18.1] & $0.0944(15)$ [17.5] & $0.0857(1)$ [18.3] \\
Analog & $0.0998(9)$ [17.0] & $0.1044(8)$ [16.6] & $0.0985(1)$ [17.1] \\
Correlation-aware & $0.100$--$0.105$ & -- & $0.1034(1)$ [16.7] \\
\end{tabular}
\end{ruledtabular}
\end{table}

The decoder used so far assigns every qubit a fixed weight, $\log[(1-e_v)/e_v]$ (Sec.~\ref{subsec:stabilizers}). However, it ignores two pieces of information that do no require additional measurements: (i) the distance of each homodyne value from the nearest GKP peak, which indicates how reliable that outcome is~\cite{Fukui2018,bourassa_blueprint_2021,PRXQuantum.2.040353}, and (ii) the correlations that the CZ gates create between measurement outcomes (App.~\ref{app:noise_model}). Here we incorporate both into the matching weights and apply the resulting decoding schemes to the quantum memory of Sec.~\ref{secVIIA}. The lattices, noise model, checks and matching algorithm remain unchanged, and the gate benchmarks of the following sections retain the fixed weights.

For the \emph{analog weights}, let $r_v$ be the distance of the homodyne value of qubit $v$ from the nearest GKP peak, $|r_v|\le\ell_\theta/2$, with $\sigma_{v,\theta}$ and $\ell_\theta$ as in Eq.~\eqref{eq:p_theta}. The log-likelihood ratio between a correct and a flipped outcome,
\begin{equation}
    \Lambda_v(r_v) = \ln
    \frac{\sum_{n\,\mathrm{even}}\exp\!\left[-(r_v+n\ell_\theta)^2/2\sigma^2_{v,\theta}\right]}
         {\sum_{n\,\mathrm{odd}}\exp\!\left[-(r_v+n\ell_\theta)^2/2\sigma^2_{v,\theta}\right]},
    \label{eq:analog_llr}
\end{equation}
replaces the fixed weight in each simulation shot. 

The \emph{correlation-aware weights} further refine the analog weight by accounting for correlations between measurement outcomes.
Let $z_v$ be the displacement of the quadrature $u_\theta$ that qubit $v$ measures, and let $\Sigma_{vu}$ be the covariance of $z_v$ and $z_u$, obtained from $\Sigma_G$ of Eq.~\eqref{eq:Sigma_final}. We call two $X$-measured qubits \emph{partners} if $\Sigma_{vu}\neq0$. In the bulk, every $X$-measured qubit has twelve partners, the qubits with which it shares a neighbor and hence a noise term (with an average correlation coefficient
of 0.14). For each qubit $v$, we condition on the set $N_v$ of qubits that are at most two partner steps away from $v$, that is, its twelve partners and their partners. In the bulk, $N_v$ contains $62$ qubits. Given the displacements $z_u$ with $u\in N_v$, the displacement $z_v$ is a Gaussian with mean $\sum_{u\in N_v} B_{vu}z_u$ and variance $\kappa_v$, where
\begin{equation}
    B_{v,N_v} = \Sigma_{v,N_v}\,\Sigma_{N_v,N_v}^{-1},
    \qquad
    \kappa_v = \sigma^2_{v,\theta} - B_{v,N_v}\,\Sigma_{N_v,v} .
    \label{eq:conditional_gaussian}
\end{equation}
The row vector $B_{v,N_v}$ contains the regression coefficients of $z_v$ on the displacements in $N_v$, and $\kappa_v<\sigma^2_{v,\theta}$ is the conditional variance. Since the displacements $z_u$ are not known, we replace them by the estimates $\hat z_u=r_u+s_u\ell_\theta P_u$, where $P_u$ is the flip probability of outcome $u$ after five iterations of belief propagation on the checks, and $s_u=\pm1$ is the direction of the more likely flip. We then re-evaluate Eq.~\eqref{eq:analog_llr} with $r_v$ replaced by $r_v-\sum_{u\in N_v} B_{vu}\hat z_u$ and $\sigma^2_{v,\theta}$ by $\kappa_v+\sum_{u\in N_v} B_{vu}^2\,\ell_\theta^2\,P_u(1-P_u)$. We repeat this update three times. The final values $|\Lambda_v|$ are used as the matching weights, and outcomes with $\Lambda_v<0$ are flipped before matching.

Table~\ref{tab:decoders} summarizes the resulting thresholds. These results are obtained from separate simulation runs, which, for fixed weights, reproduce Figs.~\ref{fig:memnbAR} and~\ref{fig:mem1000} within their statistical errors. Each data point of the noiseless-boundary family is based on $2\times10^3$ shots for $d=6$ and $9$, $10^3$ for $d=12$ and $500$ for $d=15$, and each point at $L=10$ uses $10^3$ shots. 
In the lattice family with noiseless temporal boundaries, analog weights lower the logical error probability at $\sigma_0=0.085$ from $0.109$, $0.081$ and $0.075$ to $0.014$, $0.004$ and zero observed failures in $10^3$ runs for $d=6$, $9$ and $12$, respectively. 
The analog weights increase the bulk threshold from
$0.0876\pm0.0007$ to $0.0998\pm0.0009$, that is reducing the corresponding noise from $18.1$ to $17.0$~dB. Although the fitting window of the latter threshold contains only two grid values of $\sigma_0$,  all six pairwise crossings lie between $0.098$ and $0.100$. At the fixed depth $L=10$, a logical error probability of $10^{-2}$ is reached with a noise parameter $1.3$ to $1.4$~dB lower for $d=9$ and $12$.

We compared the correlation-aware weights with the analog weights shot by shot, using the same noise realizations, with $2\times10^3$, $10^3$ and $400$ shots per data point for $d=6$, $9$ and $12$, respectively. For these lattice sizes and $\sigma_0\in[0.085,0.11]$, the correlation aware weights reduce the logical error probability by a factor between $1.6$ and $3.4$. This improvement  corresponds to a reduction of $0.4$~dB (median) in the noise parameter at a fixed logical error probability. The logical error probability decreases with increasing
$d$ at $\sigma_0=0.10$ and grows with $d$ at $\sigma_0=0.105$, which brackets the threshold. However, the number of simulation shots is too small to extract a  threshold fit. Simulations of the defect-free lattice with periodic boundaries, under the same noise model and for linear sizes of $6$ to $14$ unit cells, yield the thresholds $0.0857$, $0.0985$ and $0.1034$ for the three choices of weights: the fixed, analog and correlation-aware weights, respectively. These results are consistent with the estimates obtained above and with the estimate $0.086\pm0.002$ of Sec.~\ref{secVIIA}.

Taken together, the two refinements to the decoding procedure reduce  the bulk noise requirement of the quantum memory from $18.2$~dB to approximately $16.7$~dB through classical processing alone, provided that the homodyne values are recorded rather than only their binned outcomes. A systematic study of such decoding schemes, including their application to logical gates, goes beyond the scope of this work.

\subsection{CNOT and Pauli gates}\label{subsec:cnot_results}

\begin{figure*}[hbpt]
    \centering
    \includegraphics[width=0.48\linewidth]{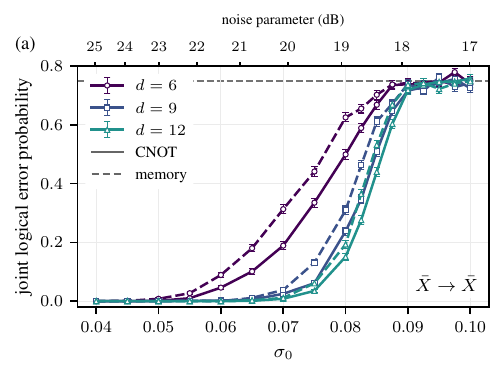}\hfill
    \includegraphics[width=0.48\linewidth]{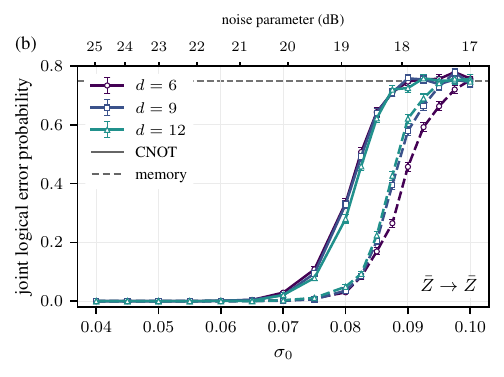}
    \caption{Joint logical error probability of the braided CNOT gate (solid) compared with the two-qubit quantum memory (dashed) as a function of the physical noise parameter $\sigma_0$. The joint logical error probability is defined as the
probability that at least one of the two decoded logical
readouts is incorrect. Both operations are implemented on lattices 
of the same dimensions and temporal depth ($L=31$). %
Results are shown for $d=6$, 9 and 12, with $10^3$ simulation shots per data point. 
{\bf (a) } $\bar{X}\to\bar{X}$ sector. 
{\bf (b)} $\bar{Z}\to\bar{Z}$ sector. 
The horizontal gray line marks the 
joint logical error probability of $3/4$, corresponding to independent
random guessing of the two logical readouts.}
    \label{fig:cnotft}
\end{figure*}

The braided CNOT is characterized by the \emph{joint} logical error probability of the two output qubits, defined as the probability that at least one logical readout is incorrect. For uniformly random, independent readouts, this probability approaches $3/4$. 
In Fig.~\ref{fig:cnotft}, we benchmark the braided CNOT gate as constructed in Sec.~\ref{subsec:logical_cnot} in both logical sectors using lattice size of $d=6$, $9$ and $12$, and with the noise parameters $\sigma_0\in[0.04,0.10]$, with $10^3$ simulation shots per data point. We compare the logical error probabilities with those of a two-qubit 
quantum memory when implemented with the same depth ($31$ layers) and on the same padded lattice.

In the $\bar{X}\!\to\!\bar{X}$ sector (Fig.~\ref{fig:cnotft}(a)), the logical error probability decreases with increasing lattice size $d$ below the crossing point. At $\sigma_0=0.075$, the CNOT error probabilities are $0.335$, $0.061$ and $0.035$ for $d=6$, $9$ and $12$, respectively, compared with the values of $0.441$, $0.131$ and $0.061$ obtained for the corresponding quantum memory. Since this memory stores two logical qubits for $31$ layers and is scored jointly, its logical error probability is higher than that of the single-qubit, $L=10$ memory of Fig.~\ref{fig:mem1000}. For example, at $\sigma_0=0.075$, the single-qubit value of $0.088$ at $d=6$ gives an estimated joint error probability of $1-(1-0.088)^{2\times31/10}\approx0.44$, consistent with the simulation result. Part of the control qubit defect trajectory is occupied by the braid, which leaves fewer minimum-weight logical errors than in the corresponding quantum memory. This advantage over the memory depends on the removal of the defect qubits (Sec.~\ref{subsec:kept_tubes}).

In the $\bar{Z}\!\to\!\bar{Z}$ sector (Fig.~\ref{fig:cnotft}(b)), the CNOT logical error probabilities at physical noise level $\sigma_0=0.075$
are found to be $0.108$, $0.094$ and $0.079$,
for $d=6$, 9, and 12, respectively. This should be contrasted with the error probability of at most $0.011$ for the memory operation. Furthermore, the CNOT error probability decreases very slowly with increasing $d$.
At $d=9$ and $12$, the $\bar{Z}$-sector distance equals that of the memory, indicating that the enhanced logical error probability does not arise from shorter logical error paths. To identify the origin of these failures, we generated noise realizations independently of the simulation pipeline, decoded them using the same matching algorithm, and examined the residual errors in failed runs. We found that the failures appear in two narrow regions, as identified in Sec.~\ref{subsubsec:cnot_scaling}: the strip between the braid ring and the lattice boundary, and the gap between the ring and the holes. Importantly, the widths of these regions do not grow with $d$. Near the fault-tolerance threshold, the logical error probability depends not only on the minimum length of an error path but also on the number of possible logical error paths. To test the effect of these geometric constraints, we increased the width of the boundary strip by two cells at $d=9$. At $\sigma_0=0.075$, we found that this modification approximately halved the $\bar{Z}\!\to\!\bar{Z}$ error probabilities of the two qubits, reducing them from $0.064$ and $0.082$ to $0.032$ and $0.038$, respectively. Therefore, these results suggest that increasing the minimum separation proportionally with $d$ could improve logical error suppression, although this scaling has not yet been tested numerically.

Table~\ref{tab:gate_success} also lists the frame-tracked $\bar{X}$ and $\bar{Z}$ gates of Sec.~\ref{subsec:logical_X_Z} implemented at $L=3$. Their logical error probabilities are consistent with those of the identity tube, although no separate identity benchmark was performed at this depth.

\subsection{Dislocation Hadamard with arch}\label{subsec:arch_results}

\begin{figure*}[hbpt]
\includegraphics[width=0.48\linewidth]{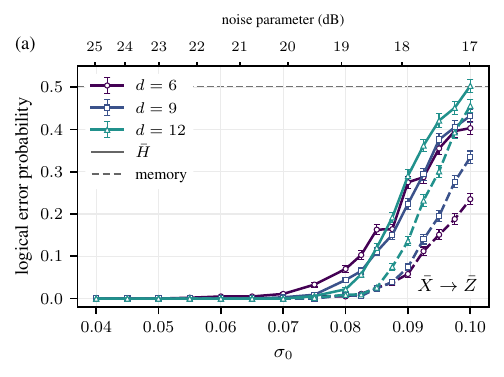}\hfill
\includegraphics[width=0.48\linewidth]{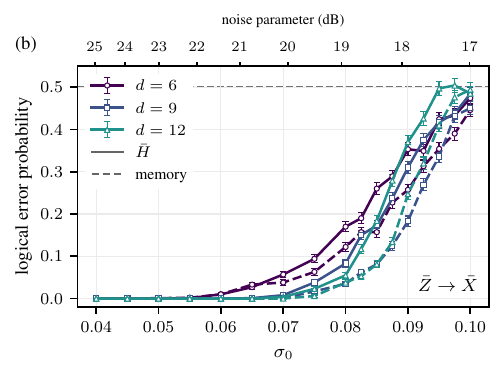}
    \caption{Logical error probability of the arch Hadamard gate (solid) compared to the quantum memory gate (dashed) as a function of the physical noise parameter $\sigma_0$.
  The two operations are implemented on lattices of the same dimensions and temporal depth, using the same  output measurement basis. Results are presented for lattice sizes $d=6$, 9, and 12, with $10^3$ simulation shots per data point.
 {\bf (a)}~$\bar{X}\to\bar{Z}$ compared with memory $\bar{Z}\to\bar{Z}$.
 {\bf (b)}~$\bar{Z}\to\bar{X}$ compared with memory $\bar{X}\to\bar{X}$.
}
    \label{fig:archH1000}
\end{figure*}

In Fig.~\ref{fig:archH1000}, we present the benchmark results for the arch Hadamard, which was described in  Sec.~\ref{subsec:logical_H}.
We use lattice sizes $d=6$, $9$ and $12$, noise parameter $\sigma_0\in[0.04,0.10]$ and $10^3$ simulation shots per data point. 
We compare the logical Hadamard with a quantum memory of the same depth, using the same output measurement basis.

We study the Hadamard in both directions, (a) $\bar X\to\bar Z$ and (b) $\bar Z\to\bar X$.
In both cases, the logical error probability decreases with the lattice size $d$ in the low-noise regime below threshold. 
Specifically, at the noise parameter $\sigma_0=0.075$, the $\bar{X}\!\to\!\bar{Z}$ error probability is $0.033$, $0.009$ and $0.006$ for $d=6$, $9$ and $12$, respectively, and the $\bar{Z}\!\to\!\bar{X}$ error probability is $0.094$, $0.038$ and $0.023$, respectively. 

The $\bar{X}\!\to\!\bar{Z}$ error probabilities exceed those of the corresponding $\bar Z\to\bar Z$ quantum memory ($0.006$, $0.000$, and $0.002$). This difference can be attributed to the greater noise sensitivity of the logical $\bar X$ sector. While the memory preserves the logical $\bar Z$ observable throughout the computation, the Hadamard propagates information through the noise-sensitive $\bar X$ sector before converting it to $\bar Z$, as described by Eq.~\eqref{eq:h_scaling_XZ}. The $\bar{Z}$ sector is less sensitive to noise than the $\bar X$ sector for two reasons. First, its logical error paths are loops around a single defect tube, whose length of $4$ exceeds the $\bar X$-sector code distance at $d=6$ and $9$. Second, these loops also run through qubits adjacent to a defect tube, which participate in fewer CZ gates because the defect tube qubits are removed (Sec.~\ref{subsec:defect_tubes}). As a result, these qubits are therefore less noisy in our model (Sec.~\ref{subsec:kept_tubes}).

Similarly, the $\bar{Z}\!\to\!\bar{X}$ operation has higher logical error probabilities than the $\bar{X}\!\to\!\bar{X}$ control ($0.063$, $0.017$ and $0.006$), by factors ranging between $1.5$ and $4$. This excess noise is not accounted for by the leading-order budget of Eq.~\eqref{eq:h_scaling_ZX}.

\begin{figure}[hbpt]
    \centering
\includegraphics[width=\linewidth]{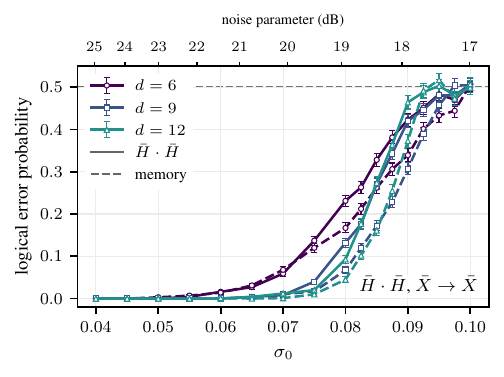}
    \caption{
    Logical error probability of two consecutive Hadamard
gates, $\bar{H}\cdot\bar{H}=\mathrm{Id}$ (solid),
and the corresponding single-qubit quantum memory
(dashed) as a function of the physical noise
parameter $\sigma_0$.
Both operations are implemented on lattices of the same
dimensions and temporal depth and are benchmarked in
the $\bar{X}\to\bar{X}$ sector.
Results are presented for lattice sizes $d=6$, 9, and 12,
with temporal depths $L=11$, 12, and 16, respectively,
and $10^3$ simulation shots per data point.}
    \label{fig:archHH}
\end{figure}

To distinguish errors associated with the Hadamard gate construction from those arising from the change in logical readout basis, we also simulate two consecutive Hadamard gates, $\bar H\cdot\bar H=\mathrm{Id}$, as shown in Fig.~\ref{fig:archHH}. The two successive dislocations return the logical qubit to its original basis, allowing a direct comparison with a quantum memory of the same temporal depth and lattice geometry. Any excess error relative to the memory is therefore attributed to the additional error mechanisms introduced by the Hadamard construction with its added volume.

In the $\bar X\to\bar X$ sector, at $\sigma_0=0.075$, the logical error probabilities are $0.137$, $0.040$, and $0.020$ for $d=6$, $9$, and $12$, respectively, compared with $0.120$, $0.017$, and $0.010$ for the corresponding quantum memory. Thus, the logical error probability decreases with increasing lattice size and remains within a factor of approximately two to three of the memory benchmark. At $\sigma_0=0.06$ ($21.4$~dB), both directions of the Hadamard gate (Fig.~\ref{fig:archH1000}) and the two consecutive Hadamard gates $\bar{H}\bar{H}$ (Fig.~\ref{fig:archHH}) have logical error probabilities of at most $0.016$ at every simulated lattice size.

\subsection{The rebit phase gate under noise}
\label{subsec:s_results}

\begin{figure*}[hbpt]
    \centering
\includegraphics[width=0.48\linewidth]{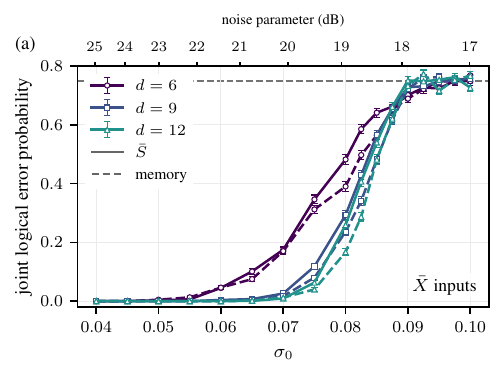}\hfill
\includegraphics[width=0.48\linewidth]{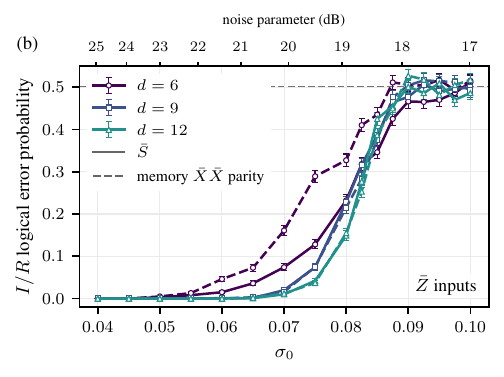}
\caption{Logical error probabilities for the rebit phase gate $\bar S$ under GKP noise (solid) and the corresponding two-qubit quantum memory (dashed) as a function of the physical noise parameter $\sigma_0$. The gate and memory are implemented on lattices of the same dimensions and temporal depth. Results are presented for lattice sizes $d=6$, 9, and 12,
with temporal depths $L=15$, 21, and 26, respectively,
and $10^3$ simulation shots per data point.
{\bf (a)} For $\bar X$-basis inputs, the joint two-rebit logical error probability is compared with that of a two-qubit quantum memory (dashed) implemented on the same lattice and with the same temporal depth. {\bf (b)} For $\bar Z$-basis inputs, the logical error probability associated with the $I/R$ rebit is compared with the $\bar X_j\bar X_{I/R}$ parity error of the corresponding memory (dashed).}
    \label{fig:rebit_s_dual_1000}
\end{figure*}

The rebit phase gate is not a new primitive. It is a concatenation of two mixed-sublattice braids, which implement CNOT gates, and a Hadamard (Sec.~\ref{subsec:logical_S}). 

Recall that the phase gate $S$ transforms the Pauli operators according to $SXS^\dagger=Y$ and $SZS^\dagger=Z$. To verify the logical implementation, we therefore check the transformations of both Pauli generators. Since the transformation of $\bar X$ involves a $\bar Y$ operator, which cannot be directly determined from measurements in a single product basis of $\bar X$ and $\bar Z$, we verify this transformation through a stabilizer-membership test, using the input configurations described below.

We simulate the composite $\bar{S}$ gate of Sec.~\ref{subsec:logical_S} with the computational rebit $j$ primal-encoded and the shared $I/R$ rebit dual-encoded, consistent with the register convention used throughout this paper. The gate consists of a braid, an arch Hadamard and a second braid acting on the pair $(j, I/R)$ (Fig.~\ref{fig:gate_geometry}(e)). We use the same decoding as for the other logical gates, providing, to our knowledge, the first noisy benchmark of a magic-state-free defect-based phase gate. Both conjugate input configurations have a logical error probability $\le0.01$ at $\sigma_0\le0.055$ ($22.2$~dB) at every simulated lattice size.

We simulate the logical gate for $d=6$, $9$, and $12$, using lattices of $12\times7$, $16\times11$, and $22\times14$ cells, with $15$, $21$, and $26$ temporal layers, respectively, following the construction rules of Sec.~\ref{subsec:logical_S}. In this implementation, the $I/R$ rebit is dual-encoded, and the Hadamard operations on $j$ are absorbed into its input and output bases. Both modifications exchange the $\bar X$ and $\bar Z$ sectors. The realized transformations are therefore those of Eq.~\eqref{eq:S_rebit} with $\bar X\leftrightarrow\bar Z$ on both rebits, followed by the Hadamard operation on $I/R$, which is absorbed into the readout.
Up to signs fixed by the Pauli frame, the resulting
transformations are
\begin{equation}
    \begin{aligned}
        \bar X_j &\mapsto \bar X_j,\\
\bar Z_j &\mapsto (\bar X\bar Z)_j\otimes(\bar X\bar Z)_{I/R},
\\
\bar X_{I/R} &\mapsto \bar X_j\bar Z_{I/R},
\\
\bar Z_{I/R} &\mapsto \bar X_j\bar X_{I/R}.
\label{eq:29}
    \end{aligned}
\end{equation}
The last two transformations reflect the CZ/CNOT coupling and the absorbed Hadamard operation.

To verify these transformations, we consider two complementary input configurations. In the first configuration, both rebits are prepared in the logical $\bar X$ basis. The output state is then stabilized by the operators $\bar X_j$ and $\bar X_j\bar Z_{I/R}$. Their products generate an equivalent stabilizer group containing the two single-rebit observables $\bar X_j$ and $\bar Z_{I/R}$, both of which can be measured directly. We compare the measured eigenvalues of these two observables with the values predicted by Pauli-frame tracking.

In the second configuration, both rebits are prepared in the logical $\bar Z$ basis. The transformation of $\bar Z_j$ involves a $\bar Y\otimes\bar Y$ operator, which cannot be directly verified using product measurements in the $\bar X$ and $\bar Z$ bases. Instead, this transformation is verified exactly through stabilizer membership. As a result, the logical error probability associated with this transformation cannot be directly evaluated in this configuration.
We therefore evaluate the remaining measurable transformation, $\bar Z_{I/R}\mapsto\bar X_j\bar X_{I/R}$, by comparing the measured parity of the two output rebits with its predicted value.

Note that the two input configurations probe different logical error probabilities: a joint two-rebit error
probability for $\bar{X}$-basis inputs and a parity
error probability for $\bar{Z}$-basis inputs.
For both configurations, we use $10^3$ simulation shots per data point. As a reference, we simulate a two-qubit ($N=2$) quantum memory on a lattice with the same dimensions and temporal depth as the phase gate. For the second configuration, the relevant memory benchmark is the $\bar X_j\bar X_{I/R}$ parity, matching the observable measured at the output of the phase gate. 

Figure~\ref{fig:rebit_s_dual_1000} presents the results for both input configurations. In both cases, the logical error probability decreases with increasing $d$ in the low-noise regime, below threshold. 
For $\bar X$-basis inputs, at $\sigma_0=0.075$, the joint logical error probabilities are $0.346$, $0.118$, and $0.063$ for $d=6$, $9$, and $12$, respectively, compared with $0.312$, $0.080$, and $0.040$ for the corresponding quantum memory. 
At the lower noise parameter $\sigma_0=0.06$, the logical error probabilities of the gate decrease to $0.045$, $0.004$, and $0.000$, closely matching the memory values of $0.046$, $0.000$, and $0.000$. For $\bar Z$-basis inputs, the $I/R$ logical error probabilities at $\sigma_0=0.075$ are $0.128$, $0.074$, and $0.042$, compared with $0.289$, $0.075$, and $0.037$ for the corresponding memory-parity benchmark. 
Overall, the phase gate exhibits error suppression with increasing lattice size with performance comparable to the corresponding memory benchmarks, with a moderate excess error in the joint $\bar X$-input benchmark at $\sigma_0=0.075$.

\begin{table}[t]
\caption{
Logical error probabilities ($1-$success) at two representative values of the physical noise parameter, $\sigma_0=0.06$ / $0.075$ (protected / sub-threshold), reported in each entry. The column $L$  is the benchmarked temporal depth in $z$-layers. %
Each logical error is estimated from $10^3$ simulation shots for the quantum memory, CNOT, Hadamard and $\bar{S}$ rows, and from $200$ shots for the $\bar{X}$ and $\bar{Z}$ gates, whose resolution is therefore $1/200=0.005$. The CNOT benchmarks and the first $\bar{S}$ row report joint two-qubit logical error probabilities (coin-flip ceiling $3/4$; all others are at $1/2$). A value of 0.000 indicates that no logical failures were observed. The CNOT, Hadamard and $\bar{S}$ gates are benchmarked for lattice sizes up to $d=12$.}
\label{tab:gate_success}
\footnotesize\setlength{\tabcolsep}{2.5pt}
\begin{ruledtabular}
\begin{tabular}{lccccc}
Gate & $L$ & $d=6$ & $d=9$ & $d=12$ & $d=15$ \\
\hline
Memory (Id$^{10}$) & 10 & {.016/.088} & {.000/.017} & {.000/.007} & {.000/.002} \\
$\bar{X}$ & 3 & {.015/.010} & {.000/.005} & {.000/.010} & {.000/.000} \\
$\bar{Z}$ & 3 & {.000/.020} & {.000/.005} & {.000/.005} & {.000/.000} \\
CNOT $\bar{X}\!\to\!\bar{X}$ (joint) 
& {31} 
& .046/.335 & .002/.061 & .000/.035 
& -- \\
CNOT $\bar{Z}\!\to\!\bar{Z}$ (joint) 
& 31 & {.001/.108} & .001/.094 & .001/.079 & -- \\
$\bar{H}$: $\bar{X}\!\to\!\bar{Z}$ & {7, 7, 9} & {.005/.033} & {.000/.009} & {.000/.006} & -- \\
$\bar{H}$: $\bar{Z}\!\to\!\bar{X}$ & {7, 7, 9} & {.010/.094} & {.000/.038} & {.000/.023} & -- \\
$\bar{H}\cdot\bar{H}$ & {11, 12, 16} & {.016/.137} & {.000/.040} & {.000/.020} & -- \\
{$\bar{S}$, $\bar{X}$ in (joint)} & {15, 21, 26} & {.045/.346} & {.004/.118} & {.000/.063} & -- \\
{$\bar{S}$, $\bar{Z}$ in ($I/R$)} & {15, 21, 26} & {.015/.128} & {.001/.074} & {.000/.042} & -- \\
\end{tabular}
\end{ruledtabular}
\end{table}

\subsection{Defect qubits measured in $Z$}\label{subsec:kept_tubes}

Our construction removes the defect qubits before applying the CZ gates (Sec.~\ref{subsec:defect_tubes}). In the absence of noise, this procedure is equivalent to measuring the defect qubits in the $Z$ basis, up to Pauli-frame corrections. However, removing the defect qubits reduces the noise accumulated by neighboring qubits, which
participate in fewer CZ gates.
Their $p$ variance is $17.4\,\sigma_0^2$ compared with the bulk value $22.3\,\sigma_0^2$. At $\sigma_0=0.075$, their $X$-measurement error probability falls from $1.2\times10^{-2}$ to $4.8\times10^{-3}$. To quantify the effect of this construction, we repeated the benchmarks of this section while retaining the defect qubits in the cluster state and measuring them in the $Z$ basis, thus we include their CZ and readout noise. Table~\ref{tab:kept_tubes}  compares the logical error probabilities of the two implementations at $\sigma_0=0.075$.

The largest change is observed for the $\bar Z\to\bar Z$ quantum memory, whose logical error increases about tenfold, to $0.10$ for every lattice size $d$. Its logical errors are loops of length $4$ around a single tube that runs through the qubits next to it.
The logical error probability is therefore particularly sensitive to the noise accumulated by these qubits.
When the defect qubits are retained and measured, the logical error probability of the memory in the $\bar{Z}$ sector exceeds that in the $\bar{X}$ sector at $d=12$. In contrast, the logical error probability of the $\bar{X}\to\bar{X}$ memory increases by at most a factor of 1.3.
For the logical gates, the error probabilities increase by factors between approximately $1.1$ and $3$ across the two logical sectors.
The braids and dislocations bring additional regions of the lattice into proximity with the defects, making the gates sensitive to the noise
of the qubits adjacent to the defects. As a result, the braided CNOT no longer outperforms the quantum memory in the $\bar{X}$ sector at $d=12$ (Sec.~\ref{subsec:cnot_results}). Nevertheless, the logical gates still improve with increasing lattice size $d$ when operating below threshold. Thus, our qualitative  conclusions regarding error suppression remain unchanged. The absolute logical error probabilities reported in Table~\ref{tab:gate_success} correspond to a scheme that removes the defect qubits.

These results highlight the importance of the physical implementation of lattice defects: removing defect qubits prior to entanglement, rather than subsequently measuring them in the $Z$ basis, can substantially reduce logical error probabilities without modifying
the ideal logical operation.
\begin{table}[t]
\caption{Logical error probabilities ($1-$success) at $\sigma_0=0.075$ for two implementations of lattice defects. In each entry, the first value corresponds to removing the defect qubits prior to applying the CZ gates (as in Table~\ref{tab:gate_success}).
The second value corresponds to retaining the defect qubits in the cluster state and subsequently measuring them in the $Z$ basis.
Each logical error probability is estimated from $10^3$ simulation shots.
The memory benchmarks correspond to two-qubit memory of the CNOT benchmark ($31$ temporal layers, joint logical readout).}
\label{tab:kept_tubes}
\footnotesize\setlength{\tabcolsep}{2.5pt}
\begin{ruledtabular}
\begin{tabular}{lccc}
Gate & $d=6$ & $d=9$ & $d=12$ \\
\hline
Memory $\bar{X}\!\to\!\bar{X}$ (joint) & .441/.468 & .131/.162 & .061/.066 \\
Memory $\bar{Z}\!\to\!\bar{Z}$ (joint) & .009/.111 & .006/.101 & .011/.100 \\
CNOT $\bar{X}\!\to\!\bar{X}$ (joint) & .335/.437 & .061/.153 & .035/.094 \\
CNOT $\bar{Z}\!\to\!\bar{Z}$ (joint) & .108/.238 & .094/.179 & .079/.161 \\
$\bar{H}$: $\bar{X}\!\to\!\bar{Z}$ & .033/.070 & .009/.029 & .006/.013 \\
$\bar{H}$: $\bar{Z}\!\to\!\bar{X}$ & .094/.127 & .038/.055 & .023/.032 \\
$\bar{H}\cdot\bar{H}$ & .137/.180 & .040/.089 & .020/.050 \\
$\bar{S}$, $\bar{X}$ in (joint) & .346/.374 & .118/.163 & .063/.086 \\
$\bar{S}$, $\bar{Z}$ in ($I/R$) & .128/.219 & .074/.136 & .042/.064 \\
\end{tabular}
\end{ruledtabular}
\end{table}

\section{Resource overhead}
\label{subsec:overhead}

We now use the logical memory benchmarks of Sec.~\ref{sec:results} to estimate the physical resources needed to achieve a target logical error probability. Our approach consists of two steps: We first develop a model for how the logical error probability depends on the lattice size and the physical noise parameter, using simulations of a single logical qubit ($N=1$, stored for $L=10$ identity layers) at $d=6,9,12,15$. We then use this model to estimate the lattice size and number of physical qubits required to achieve a target logical error probability per gate.

We approximate the logical error probability as the sum of two contributions,
\begin{equation}
\begin{aligned}
      1-S(d,\sigma_0) &= F(\sigma_0) + L\,\varepsilon_{\mathrm{layer}}, \\
  \varepsilon_{\mathrm{layer}} &= B\,\bigl(\sigma_0/\sigma_0^{\mathrm{th}}\bigr)^{a\,s_{\mathrm{intra}}}.
\end{aligned}
\label{eq:overhead_fit}
\end{equation}
Here, $S(d,\sigma_0)$ is the logical success probability.
The first contribution, $F(\sigma_0)$, describes errors associated with the noisy input and readout boundaries. The second term $L\varepsilon_{\mathrm{layer}}$ describes errors accumulated in the bulk. 
Here, $\varepsilon_{\mathrm{layer}}$ is the logical error probability per temporal layer from the bulk, motivated by  Eq.~\eqref{eq:Id_scaling}. 
The bulk contribution depends on the code distance and it decreases as the lattice size increases below threshold. We fix the threshold at $\sigma_{0\mathrm{th}}=0.093$, as determined in Eq.~\eqref{eq:mem_threshold}, and introduce two fitting parameters: $B$, the logical error probability per layer at threshold, and the exponent $a$, which controls how rapidly this probability decreases with increasing code distance. We fit the model to the quantum memory simulations over the range $\sigma_0\in[0.075,0.0875]$, where the logical error probabilities for all simulated lattice distances lie between 0.002 and 0.30. The lower bound here is smaller than that used in the threshold fits of Sec.~\ref{secVIIA}, allowing us to include data at low logical error probabilities that characterize error suppression with increasing lattice size.
The fit yields $B=0.054$ and $a=4.95$, with a weighted $\chi^2$ per degree of freedom of 2.7, indicating some scatter beyond the statistical uncertainties.

\begin{figure}[hbpt]
\centering
\includegraphics[width=\linewidth]{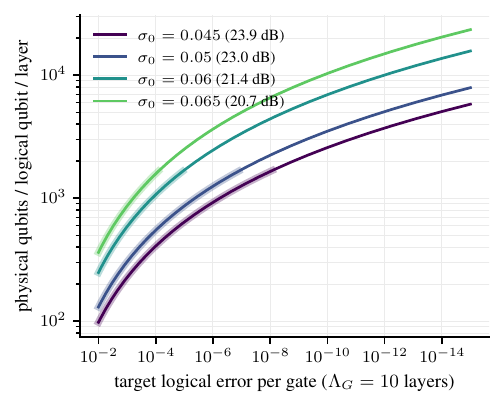}
\caption{Estimated number of physical qubits per logical qubit and temporal layer needed to reach a target logical error probability per gate, for a gate depth of $\Lambda_G=10$ layers. Estimates are based on the sub-threshold fit to quantum memory simulations, Eq.~\eqref{eq:overhead_fit} %
with $B=0.054$, $a=4.95$, $\sigma_0^{\mathrm{th}}=0.093$, 
and the physical qubit footprint $7d^2{+}7.1d{-}3$. Thick curve segments mark the range $d\le15$ covered by memory simulations. Thin segments are extrapolations to values of the noise parameter below the fitting range.
}
    \label{fig:overhead1000}
\end{figure}

In the second step, we use the fitted model to estimate the physical resources needed to achieve a target logical error probability per gate. We assume a representative gate depth of $\Lambda_G=10$ layers and determine the lattice size $d$ for which $\Lambda_G\varepsilon_{\mathrm{layer}}$ reaches the target logical error probability. Since the effective code distance $s_{\mathrm{intra}}=\lfloor d/3\rfloor$ is an integer, we round the required lattice size up to the next multiple of three. We then convert this size into a physical-qubit count using the measured footprint of $7d^2+7.1d-3$ physical qubits per logical qubit and temporal layer. The resulting estimates are shown in Fig.~\ref{fig:overhead1000}. The thicker curve segments mark lattice sizes within the simulated range $d\leq15$. Even these segments involve extrapolation to smaller values of the noise parameter, $\sigma_0\leq0.065$, below the fitting range.

Based on our fitting, at a noise parameter of 21.4 dB ($\sigma_0=0.06$), achieving a logical error probability of $10^{-6}$ per gate requires a lattice size of $d=21$, corresponding to approximately $3.2\times10^3$ physical qubits per logical qubit and temporal layer. Since the fit is based on $\bar{X}\to\bar{X}$ memory
benchmarks, these estimates account only for the logical $\bar X$ errors, whose code distance $d_{\bar X}=\lfloor d/3\rfloor$ grows with the lattice size $d$. The $\bar Z$ sector has a fixed code distance, $d_{\bar Z}=4$ at every $d$ (Eq.~\eqref{eq:Id_two_distances}), and errors in this sector are not included. Reducing the physical noise to 23.9 dB ($\sigma_0=0.045$) reduces the estimated required lattice size to $d=12$, corresponding approximately to $1.1\times10^3$ physical qubits per logical qubit and temporal layer. 
For the more demanding target of a logical error probability of $10^{-10}$ per gate, the required lattice size increases to $d=33$ at $\sigma_0=0.06$ and to $d=21$ at $\sigma_0=0.045$, corresponding
to approximately $7.9\times10^3$ and $3.2\times10^3$ physical qubits per logical qubit and temporal layer, respectively.
These estimates illustrate the substantial reduction in physical-qubit overhead that can be achieved by reducing the physical noise.

We note that these resource estimates depend on the choice of the fitting window. Shifting the fitting window by one or two grid steps yields values of $a$ between $4.2$ and $5.4$. As a result, at $\sigma_0=0.06$, the estimated lattice size required to reach a logical error probability of $10^{-6}$ varies between $d=18$ and $d=24$.

These resource estimates provide a reference for the $\bar{X}$ sector of the logical gates in our library. However, because the $\bar{Z}$ sector retains a fixed code distance, increasing the lattice size
alone does not suppress errors in both logical
sectors. Scalable error suppression across the {\it full} gate library therefore requires protecting both sectors as the lattice size increases.

\section{Discussion}
\label{sec:discussion}

Fault tolerance quantum computing requires that logical gates, and not only memories, have errors that decrease as the code grows. In photonic measurement-based quantum computing, this requirement takes a specific form, because logical operations are implemented by measuring a large entangled resource state rather than by applying unitary gates.

Here, we addressed this requirement for photonic quantum computing based on the three-dimensional RHG cluster state. We constructed a complete defect-based logical gate library, including Pauli operations, a braided CNOT, a dislocation Hadamard, a magic-state-free rebit phase gate, and state injection as the starting point for a non-Clifford gate. We verified the noise-free action of each Clifford gate using exact stabilizer simulations, testing either the full logical channel 
or the action of the gate on complementary logical input
configurations.
We further determined the code distances and benchmarked the logical gates under a physically motivated optical noise model. Together, these steps provide a systematic framework for constructing, verifying, and evaluating fault-tolerant logical gates in fault tolerant photonic quantum processors.

Earlier theoretical studies of GKP-encoded cluster states established squeezing thresholds for several photonic architectures~\cite{Fukui2018, bourassa_blueprint_2021, PRXQuantum.2.040353, Andersen-PRX21}. In particular, Ref.~\cite{bourassa_blueprint_2021} proposed a scalable architecture based on the three-dimensional RHG lattice, and Ref.~\cite{PhysRevLett.130.110602} developed a noise model that followed the GKP noise through the preparation, entangling and measurement stages of a photonic circuit. 
Our work builds on these advances. We constructed and simulated a logical gate set on the three-dimensional RHG architecture of Ref.~\cite{bourassa_blueprint_2021} using the physically motivated noise model of Ref.~\cite{PhysRevLett.130.110602}. We thus extend the analysis beyond quantum memory to assess the performance of logical operations in a photonic quantum processor.  

Direct comparisons of squeezing thresholds with previous work remain difficult because noise models and decoding procedures differ. For example, the decoder used in our gate benchmarks is not correlation-aware (Sec.~\ref{subsec:soft_decoding}). For quantum memory,  we quantified the benefits of incorporating additional information into
the decoding procedure. 
Analog matching lowers the bulk requirement on the noise parameter from $18.2$~dB to $17.0$~dB, with an additional improvement of approximately $0.4$~dB when noise correlations are included.

Our analysis highlights important requirements for validating defect-based logical gates. First, the correct logical action of a gate must
be established beyond its action in a single logical basis.
Second, correct logical action does not guarantee protection against errors. We designed the defect geometries to preserve the overall code distance of the corresponding quantum memory and confirmed this through exact distance calculations.
We propose combining logical verification, code-distance calculations, and noisy benchmarks in complementary logical bases as a systematic approach for assessing the correctness and fault-tolerance performance of defect-based logical gates in topological cluster states.

With noiseless temporal boundaries, we obtain a bulk fault-tolerance threshold for the quantum memory at a noise parameter of approximately $18.2$~dB per optical element (Fig.~\ref{fig:memnbAR}). This threshold agrees with the value predicted by propagating the known bulk threshold of the RHG lattice through our physical noise model, confirming that the requirement is primarily dictated by the bulk lattice rather than by its boundaries. 
This squeezing level is beyond the best squeezing demonstrated experimentally~\cite{PhysRevLett.117.110801}, pointing to the challenge of achieving fault tolerance with current optical technology. Below threshold, the benchmarked logical gates exhibit error suppression with increasing lattice size in the logical sector whose code distance
grows with the lattice size.
For example, at a noise parameter $21.4$~dB, we estimate that achieving a bulk logical error probability of $10^{-6}$ per gate in this sector requires approximately $3.2\times10^3$ physical qubits per logical qubit and temporal layer
(Fig.~\ref{fig:overhead1000}).

Several limitations remain. First, the overall code distance in the $\bar{Z}$ sector is determined by the perimeter of a single defect tube and it does not increase with the lattice size. Therefore, increasing the lattice size suppresses logica errors only in the $\bar{X}$ sector, while the $\bar{Z}$ sector ultimately limits the performance of a general logical computation. Second, near threshold, the $\bar{Z}\!\to\!\bar{Z}$ error probability of the CNOT and the $\bar{Z}\!\to\!\bar{X}$ error probability of the Hadamard  exceed those of their corresponding quantum memories, although the Hadamard keeps the memory's distance in both sectors and the CNOT does so at $d\ge9$. For the CNOT, we traced these failures to narrow regions between the dual ring, the defect tubes and the lattice boundaries, regions whose widths do not grow as the lattice size $d$ is increased (Sec.~\ref{subsec:cnot_results}). Similarly, the arch of the Hadamard is also a dual loop with clearances of a fixed width, therefore the same mechanism may affect it, contributing to excess logical errors, although we have not established it. Finally, our numerical benchmarks are limited to moderate lattice sizes, and the stand-alone Hadamard was simulated only for a single logical qubit.
Increasing the cross-section of the defect tubes would allow the $\bar{Z}$ distance to grow, while increasing the minimum separation between defects and boundaries could reduce the excess logical errors observed for the CNOT and Hadamard gates.
These are the natural next simulation steps towards achieving scalable error suppression in both logical sectors. 

In sum, our work connects physical noise in photonic devices to the 
performance of encoded logical operations. Moving beyond quantum-memory benchmarks to explicit logical gate construction, verification, and resource analysis, we establish a quantitative framework and requirements that guide the development of scalable fault-tolerant photonic quantum processors.

\section*{Data availability}
The simulation code, the data shown in the figures and the scripts that produce the figures are available at \url{https://github.com/JGarwola/MBQC} (release v1.1).

\begin{acknowledgments}
DS acknowledges support from an NSERC Discovery Grant.
JG is supported through the Ontario Graduate Scholarship, the Lachlan Gilchrist Fellowship and the research project: ``Quantum Software Consortium: Exploring Distributed Quantum Solutions for Canada" (QSC). QSC is financed under the National Sciences and Engineering Research Council of Canada (NSERC) Alliance Consortia Quantum Grants \#ALLRP587590-23. 
YZ's work at the University of Toronto was supported by the QSC. 
\end{acknowledgments}

\onecolumngrid

\appendix

\section{Noisy photonic circuit error model}
\label{app:noise_model}

In this Appendix, we develop the physical noise model used to simulate logical operations on photonic cluster states. We first describe how measurement errors in MBQC translate into effective Pauli errors on the logical qubits. We then model imperfections in individual optical operations as Gaussian displacement noise, deriving the corresponding covariance matrices for controlled-phase gates, squeezing operations, and phase shifts. Finally, we combine these contributions with GKP state-preparation and measurement noise, propagate the errors through the cluster-state generation circuit, and calculate the resulting GKP measurement-error probabilities, culminating with 
Eq.~\eqref{eq:p_theta} of the main text.

An introduction to MBQC can be found in Ref. \cite{jozsa2005introductionmeasurementbasedquantum}. 
In order to model a noisy implementation of a logical circuit on the quantum processor, we have to (i) prepare the cluster state, (ii) choose a measurement pattern $M$ that implements a logical circuit $U$, and (iii) dress all physical gates with Gaussian noise channels $\epsilon(\rho)$ to create a noisy measurement pattern $M_\epsilon(\rho)=M(\epsilon(\rho))$. To begin with, formally, we define an {\it ideal} (noiseless) measurement implementation as the following quantum channel
\begin{equation}
    \begin{aligned}
        \mathcal{M}(\rho) = \sum_{\vec{s}} \left( \Pi_{\vec{s}} \otimes \boldsymbol{1}_{O} \right) \rho \left( \Pi^\dagger_{\vec{s}} \otimes \boldsymbol{1}_{O} \right),
    \end{aligned}
\end{equation}
where $\boldsymbol{1}_{O}$ is the identity operator in the unmeasured output qubits, $\vec{s}$ denotes the measurement outcomes on the qubits in $O^c$ (a set containing all qubits that are measured according to the prescribed measurement pattern),  and $s_j\in\{0,1\}$. The projection operators are
\begin{equation}
    \begin{aligned}
        \Pi_{\vec{s}} = \bigotimes_{j=1}^{|O^c|} \left( \frac{1+(-1)^{s_j}P_j}{2} \right),
    \end{aligned}
\end{equation}
with $P_j\in\{X_j,Y_j,Z_j\}$ as single-qubit Pauli operators.
This ideal measurement channel on the qubits in $O^c$ can be seen as an implementation of a transformation $U$ on the output qubits,
\begin{equation}
    \begin{aligned}
        M(\rho_G) = \sum_{\vec{s}} 
    \Pi_{\vec{s}} \otimes \left( U_{\Sigma(\vec{s})} U | \psi_{\text{in}}  \rangle \langle \psi_{\text{in}} |U^\dagger U_{\Sigma(\vec{s})}^\dagger \right),
    \end{aligned}
\end{equation}
where $\rho_G = |\psi_G\rangle\langle\psi_G|$ is the cluster state of Eq.~\eqref{eq:cluster}, prepared with input state $|\psi_{\mathrm{in}}\rangle$ on the input qubits $I$. The operators $U_\Sigma(\vec{s})$ represent measurement-dependent Pauli byproducts acting on the output qubits, based on the measured qubit outcomes $\vec{s}$ \cite{PhysRevLett.86.5188}. These byproduct operators can accumulate when implementing a series of gates $g_1,g_2\dots$ and when they are commuted through the operators $U$ associated with each gate. 

We now extend this description to the noisy case, where physical errors occurring during the computation give rise to an effective error channel acting on the ideal output state. Following Ref. \cite{PhysRevLett.130.110602} we write
\begin{equation}
    \begin{aligned}
        M_\epsilon(\rho_G) &= M\left( \sum_\mu p_\mu K_\mu \rho_G K^\dagger_\mu \right) \\ &= \tilde{\epsilon}(M(\rho_G)) \\ &= \sum_\mu p_\mu \left( \mathbf{1}_{|O^c|} \otimes K_{\mu,O} U_{\Sigma(\vec{r}_\mu)} \right) M (\rho_G) \left( \mathbf{1}_{|O^c|} \otimes K_{\mu,O} U_{\Sigma(\vec{r}_\mu)} \right)^\dagger, \label{eq:error_rho_cs}
    \end{aligned}
\end{equation}
In the first line, we express the physical noise channel $\epsilon$ in its Kraus representation. The vector $\vec r_\mu$ identifies the measurement outcomes flipped by the error $K_\mu$, such that $\vec s_\mu=\vec s+\vec r_\mu$. Equation \eqref{eq:error_rho_cs} shows that the noisy computation can be represented as an ideal measurement process followed by an effective error channel $\tilde\epsilon$. This channel accounts for both errors acting on the output qubits, represented by $K_{\mu,O}$, and changes in the measurement-dependent Pauli byproducts, represented by $U_\Sigma(\vec r_\mu)$. At the logical level, we model this effective noise as a Pauli error channel accompanying each ideal $n$-qubit gate
\begin{equation}
    \begin{aligned}
        \tilde{\epsilon}(\rho) = \sum_{P\in \mathcal{P}_n} p_{P} P \rho P.
    \end{aligned}
\end{equation}
Here, $\mathcal{P}_n$ denotes the set of $n$-qubit Pauli strings,
$p_P\geq 0$ is the probability of a particular Pauli error and $\sum_{P \in \mathcal P_n} p_P=1$. For example, a noisy single-qubit gate with symmetric Pauli noise (identical for $X$, $Z$, and $Y$ gates) can be modeled by an ideal gate followed by a depolarizing error channel,
\begin{equation}
    \begin{aligned}
        \tilde{\epsilon}(\rho) = (1-p) {\rho} + \frac{p}{3} \sum_{P\in \mathcal{P}_1 \backslash \boldsymbol{1}} P \rho P.
    \end{aligned}
\end{equation}
Here $p$ is the total probability of a Pauli error, so that each non-identity Pauli occurs with $p_P=p/3$. In this work, we consider only one- and two-qubit logical gates. In practice, we find byproduct operators with the flow condition formalism \cite{PhysRevA.74.052310}, as shown in Eq.~\eqref{eq:adaptive_measurement}. 
The weights of different Pauli errors, $p_{P}$, can be determined from the physical gate models discussed below and using Eq.~\eqref{eq:p_theta} in the main text. 

\subsection{Gaussian representation of gate noise}

All physical error sources in this work are modeled as random displacements of optical quadratures, drawn from Gaussian distributions with different covariance matrices. Each displacement error can be described as a noise channel
\begin{equation}
    \begin{aligned}
        \mathcal{G}[\Sigma,0](\hat{\rho})=\int d^2 \xi P(\xi) \hat{D}(\xi) \hat{\rho} \hat{D}(\xi)^\dagger,  \label{eq:noisy_GKP}
    \end{aligned}
\end{equation}
where the displacement operator is $\hat{D}(\xi) = \exp \big( i (\xi_p{\hat{x}} - {\xi_x} \hat{p}) \big)$ for $\xi=({\xi_x},\xi_p)^T$. 
The displacement amplitudes follow a Gaussian probability distribution, characterized by the covariance matrix $\Sigma$,
\begin{equation}
    \begin{aligned}
        P(\xi) = \frac{1}{2\pi \sqrt{\det \Sigma}} \exp \left( -\frac{1}{2} \xi^T \Sigma^{-1} \xi \right).
    \end{aligned}
\end{equation}
We now move on to determining covariance matrices, characterizing noise during all stages of the MBQC scheme as described in Sec.~\ref{sec:noise_model}. In the derivation we follow Refs. \cite{PhysRevA.101.012316,PhysRevLett.130.110602}. A more elaborate noise model can be found in Ref.~\cite{garner2025exactefficientstabilizersimulation}. We model every optical element as its ideal Gaussian unitary accompanied by photon loss and gain, and determine in turn the resulting Gaussian displacement error for the entangling gate, the squeezer, and the phase shift.

We describe the action of Gaussian channels on the quadrature covariance matrix $\Sigma$, whose elements are defined as $\Sigma_{ij}=\langle\{\Delta r_i,\Delta r_j\}\rangle/2$, where $\Delta r_i=r_i-\langle r_i\rangle$ and $\mathbf r=(x_1,\ldots,x_n,p_1,\ldots,p_n)^T$. Under a Gaussian channel, the covariance matrix transforms as
\bea
\Sigma\longrightarrow T\Sigma T^T+N,
\eea
where $T$ describes the deterministic transformation of the quadratures and $N$ is the covariance matrix of the added Gaussian noise. For an ideal Gaussian unitary operation, $N=0$. For two successive Gaussian channels, the combined transformation is characterized by
\bea
T_{\mathrm{tot}}=T_2T_1,\,\,\,\,\,\
N_{\mathrm{tot}}=T_2N_1T_2^T+N_2,
\eea
where channel 1 acts first. 
After $N$ steps of a channel with identical characteristic matrices, starting from covariance $\Sigma_0$ and with an error $N_{\rm err}$, the covariance becomes
\bea
\Sigma \rightarrow
T^N \Sigma (T^N)^T
+ \sum_{k=0}^{N-1} T^k N_{\mathrm{err}} (T^k)^T.
\eea
The first term describes the ideal operation of the initial covariance matrix. The second describes the accumulated noise.
We use this formalism below to characterize the noise associated with the controlled-phase, squeezing, and phase-shift operations.

\subsection{Controlled-phase gate noise}

The cluster state is entangled with the continuous-variable controlled-phase gate $CZ_{1,2}=\exp(i x_1 x_2)$, where $x_n$ and $p_n$ are the position and momentum quadratures of mode $n$. In the Heisenberg picture, this gate maps $p_1\rightarrow p_1+x_2$ and $p_2\rightarrow p_2+x_1$, leaving both position quadratures unchanged. We model the gate as a single optical element and absorb all imperfections of its physical realization into one effective noise rate. By the Bloch--Messiah decomposition, this gate can be built from passive linear optics and two single-mode squeezers of strength $s=(1+\sqrt{5})/2$~\cite{RevModPhys.84.621}.

We write the gate as the evolution $\exp(i g \Delta t\, x_1 x_2)$ over the operation time $\Delta t$, with coupling strength $g=1/\Delta t$. This unitary is replaced by the CPTP map, $\exp(\mathcal{L}_{CZ}\Delta t)$, with the generator
\begin{equation}
    \begin{aligned}
        \mathcal{L}_{CZ}[\rho] &= ig[x_1 x_2,\rho] + \kappa \sum_{n=1}^2 \left( \mathcal{D}(a_n) + \mathcal{D}(a^\dagger_n) \right)[\rho] \\
        &= \mathcal{V}_{CZ}[\rho] + \mathcal{L}_{\text{err}}[\rho].
    \end{aligned}
\end{equation}
We denote by $\mathcal{V}_{CZ}[\rho]$ the coherent part of the map and by $\mathcal{L}_{\text{err}}[\rho]$ the dissipator. The Lindblad dissipators $\mathcal{D}(A)[\rho] = A\rho A^\dagger - \frac{1}{2}\{ A^\dagger A,\rho \}$ correspond to photon loss and gain with equal rates $\kappa$. We use the same symbol $\kappa$ for the noise rate of each gate, but noise level may differ from gate to gate. Since the loss and gain rates are equal, their drift terms cancel, and the noise channel only adds isotropic noise. The dynamical map can be evaluated using Trotter's formula, separating the ideal coherent evolution from the noise,
\begin{equation}
    \exp(\mathcal{L}_{CZ}\Delta t) = \lim_{N\rightarrow\infty} \left[ \exp\left(\mathcal{L}_{\text{err}} \frac{\Delta t}{N}\right) \exp\left(\mathcal{V}_{CZ}\frac{\Delta t}{N}\right) \right]^N.
\end{equation}
with $N$ the number of Trotter steps
with each step consisting of a fraction of the ideal gate evolution followed by a Gaussian noise channel.
In the quadrature ordering $r = (x_1, \; x_2, \; p_1, \; p_2)^T$ the two evolutions (ideal and noisy) have the characteristic matrices
\begin{equation}
    \begin{aligned}
        T_{CZ} &= \begin{pmatrix}
            1 & 0 & 0 & 0 \\
            0 & 1 & 0 & 0 \\
            0 & 1/N & 1 & 0 \\
            1/N & 0 & 0 & 1
        \end{pmatrix}, \; N_{CZ} = \boldsymbol{0}, \\
        T_{\text{err}} &= \boldsymbol{1}, \; N_{\text{err}} = \frac{\kappa \Delta t}{N} \boldsymbol{1}.
    \end{aligned}
\end{equation}
After $N$ steps, the quadratures transform as
\begin{equation}
    r \rightarrow (T_{CZ})^N r = (x_1, \; x_2, \; p_1+x_2, \; p_2+x_1)^T ,
\end{equation}
and the covariance matrix transforms as $\Sigma \rightarrow (T_{CZ})^N \Sigma ((T_{CZ})^N)^T + \bar{\Sigma}_N$. The accumulated noise is
\begin{equation}
    \begin{aligned}
        \bar{\Sigma}_N &= \sum_{k=0}^{N-1} (T_{CZ})^k N_{\text{err}} ((T_{CZ})^k)^T \\
        &\xrightarrow{N\rightarrow \infty} \kappa \Delta t \int_0^1 \begin{pmatrix}
            \boldsymbol{1} & u J \\
            u J & (1+u^2)\boldsymbol{1}
        \end{pmatrix} \mathrm{d}u \\
        &= \kappa \Delta t \begin{pmatrix}
            1 & 0 & 0 & 1/2 \\
            0 & 1 & 1/2 & 0 \\
            0 & 1/2 & 4/3 & 0 \\
            1/2 & 0 & 0 & 4/3
        \end{pmatrix},
    \end{aligned}
\end{equation}
where $J=\begin{pmatrix} 0 & 1 \\ 1 & 0 \end{pmatrix}$ exchanges the two modes. The momentum variances exceed the position variances because position noise added early in the gate is copied into the partner's momentum by the rest of the evolution.

In other words, the noisy CZ gate is equivalent to an ideal CZ transformation followed by correlated Gaussian displacement errors, $x_i \rightarrow x_i + \xi_x^i$ and $p_i \rightarrow p_i + \xi_p^i$ for $i \in \{1,2\}$. The four displacement variables separate into two statistically independent pairs, $(\xi_{x}^1,\xi_{p}^2)$ and $(\xi_{x}^2,\xi_{p}^1)$, each drawn from a zero-mean bivariate Gaussian distribution $\mathcal{N}(0,\Sigma_{CZ})$ with covariance matrix
\begin{equation}
    \Sigma_{CZ} = \sigma^2_{CZ} \begin{pmatrix}
        1 & 1/2 \\
        1/2 & 4/3
    \end{pmatrix} ,
\end{equation}
and the variance is given by the photon loss rate and the gate time, $\sigma^2_{CZ} = \kappa \Delta t = \kappa / g$.

\subsection{Squeezing operation noise}

Single-mode squeezing operations are used in the macronode circuits described in App.~\ref{app:macronodes}. The squeezing operator is defined as
\begin{equation}
    \begin{aligned}
        S(s) &= \exp \left( i \ln(s) \{x,p\}/2 \right) \\
        &= \exp \left( \ln(s) (a^2 - a^{\dagger 2})/2 \right).
    \end{aligned}
\end{equation}
Here, $x=(a^\dagger+a)/\sqrt{2}$ and $p=i(a^\dagger-a)/\sqrt{2}$. The squeezing parameter satisfies $s>0$, and $\{x,p\}=xp+px$ denotes the anticommutator. In the Heisenberg picture, $S(s)$ transforms $x \rightarrow s^{-1}x$ and $p \rightarrow s\,p$.
As in the $CZ$ gate, we model imperfections during the squeezing operation using photon loss and gain at equal rates $\kappa$. The corresponding dynamical generator is
\begin{equation}
    \begin{aligned}
        \mathcal{L}_{S}[\rho] &= i\frac{g\ln (s)}{2} [xp+px,\rho] + \kappa \left( \mathcal{D}(a) + \mathcal{D}(a^\dagger) \right) [\rho] \\
        &= \mathcal{V}_{S}[\rho] + \mathcal{L}_{\text{err}}[\rho],
    \end{aligned}
\end{equation}
where $g=1/\Delta t$ as before, so that $\exp(\mathcal{V}_S \Delta t)$ reproduces the ideal gate, $S(s)$. To determine the cumulative effect of squeezing and dissipation, we divide the gate evolution into $N$ Trotter steps,
\begin{equation}
    \exp(\mathcal{L}_{S}\Delta t) = \lim_{N\rightarrow\infty} \left[ \exp\left(\mathcal{L}_{\text{err}} \frac{\Delta t}{N}\right) \exp\left(\mathcal{V}_{S}\frac{\Delta t}{N}\right) \right]^N .
\end{equation}
Each step consists of an ideal squeezing operation followed by a Gaussian noise channel. The noise introduced at each step is subsequently transformed by the remaining squeezing operations. The two factors are Gaussian channels with characteristic matrices
\begin{equation}
    \begin{aligned}
        T_S &= \operatorname{diag}\left(s^{-1/N}, \; s^{1/N}\right), \; N_S = \boldsymbol{0}, \\
        T_{\text{err}} &= \boldsymbol{1}, \; N_{\text{err}} = \frac{\kappa \Delta t}{N} \boldsymbol{1}.
    \end{aligned}
\end{equation}
Both are exact for any $N$. Since the loss and gain rates are equal, their drift terms cancel and the noise channel only adds isotropic noise. Using the Gaussian-channel composition rule, the quadrature operators after $N$ steps transform as
\begin{equation}
    r \rightarrow (T_{S})^N r = (s^{-1} x, \; s p)^T,
\end{equation}
and the covariance matrix transforms as
\begin{equation}
    \begin{aligned}
        \Sigma &\rightarrow (T_{S})^N \Sigma ((T_{S})^N)^T + \sum_{k=0}^{N-1} (T_{S})^k N_{\text{err}} ((T_{S})^k)^T \\
        &= (T_{S})^N \Sigma ((T_{S})^N)^T + \frac{\kappa \Delta t}{N} \sum_{k=0}^{N-1} \operatorname{diag}\left(s^{-2k/N}, \; s^{2k/N}\right) \\
        &\xrightarrow{N\rightarrow \infty} (T_{S})^N \Sigma ((T_{S})^N)^T + \kappa \Delta t \int_0^1 \operatorname{diag}\left(s^{-2u}, \; s^{2u}\right) \mathrm{d}u \\
        &= (T_{S})^N \Sigma ((T_{S})^N)^T + \kappa \Delta t \, \frac{\sinh(\ln s)}{\ln s} \begin{pmatrix}
            s^{-1} & 0 \\
            0 & s
        \end{pmatrix}.
    \end{aligned}
\end{equation}
The prefactor $\sinh(\ln s)/\ln s = (s-s^{-1})/(2\ln s)$ tends to $1$ as $s \rightarrow 1$ and grows with the squeezing strength. It reflects that noise added early in the gate is further squeezed or antisqueezed by the rest of the evolution.

The resulting noisy squeezing operation can therefore be represented as an ideal squeezing gate followed by a random Gaussian displacement, $x \rightarrow x + \xi_x$ and $p \rightarrow p + \xi_p$. This representation is exact, because a Gaussian channel with $T=\boldsymbol{1}$ and a positive semidefinite noise matrix is a random Gaussian displacement. The displacement errors are sampled from a zero-mean Gaussian distribution, $(\xi_x,\xi_p)^T\sim\mathcal N(0,\Sigma_S)$, with covariance matrix $\Sigma_S=\sigma_S^2\operatorname{diag}(s^{-1},s)$, where
\begin{equation}
    \sigma_S^2=\kappa\Delta t \, \frac{\sinh(\ln s)}{\ln s}.
\end{equation}

As expected, we find that the squeezing operation transforms an initially isotropic noise into an anisotropic noise, with different variances in the two quadratures. For $s>1$, the accumulated noise is reduced in the squeezed $x$ quadrature and enhanced in the antisqueezed $p$ quadrature. The overall noise strength also increases with squeezing, due to amplification of errors introduced during the gate.

\subsection{Phase shift gate noise}

The phase-shift operator is $R(\theta) = \exp \left( i\theta a^\dagger a \right)$. In the Heisenberg picture this gate rotates the quadratures as $x \rightarrow x\cos\theta - p\sin\theta$ and $p \rightarrow x\sin\theta + p\cos\theta$. Following the same steps as for the squeezer, we consider the generator
\begin{equation}
    \begin{aligned}
        \mathcal{L}_{R}[\rho] &= i\frac{g\theta}{2} [x^2+p^2,\rho] + \kappa \left( \mathcal{D}(a) + \mathcal{D}(a^\dagger) \right) [\rho] \\
        &= \mathcal{V}_{R}[\rho] + \mathcal{L}_{\text{err}}[\rho],
    \end{aligned}
\end{equation}
with $g=1/\Delta t$. Since $x^2+p^2 = 2a^\dagger a + 1$, the coherent part $\exp(\mathcal{V}_R \Delta t)$ reproduces $R(\theta)$ up to a global phase. Trotterization leads to the characteristic matrices
\begin{equation}
    \begin{aligned}
        T_{R} &= \begin{pmatrix}
            \cos(\theta/N) & -\sin(\theta/N) \\
            \sin(\theta/N) & \cos(\theta/N)
        \end{pmatrix}, \; N_{R} = \boldsymbol{0}, \\
        T_{\text{err}} &= \boldsymbol{1}, \; N_{\text{err}} = \frac{\kappa \Delta t}{N} \boldsymbol{1}.
    \end{aligned}
\end{equation}
Here $N$ is the number of Trotter steps, whereas $N_R$ and $N_{\text{err}}$ are the added-noise matrices. The covariance matrix transforms as
\begin{equation}
    \begin{aligned}
        \Sigma &\rightarrow (T_{R})^N \Sigma ((T_{R})^N)^T + \sum_{k=0}^{N-1} (T_{R})^k N_{\text{err}} ((T_{R})^k)^T \\
        &= (T_{R})^N \Sigma ((T_{R})^N)^T + \kappa \Delta t \, \boldsymbol{1}.
    \end{aligned}
\end{equation}
The noise term does not depend on $\theta$ or $N$, because $T_R$ is orthogonal and isotropic noise is invariant under rotations. The ideal phase-shift gate is therefore followed by a random Gaussian displacement error, analogous to the one for the squeezer, with covariance matrix $\Sigma_{R} = \sigma^2_{R} \, \boldsymbol{1},\; \sigma^2_{R} = \kappa \Delta t$.

\subsection {Initial state preparation noise}

Having characterized the Gaussian noise introduced by the individual optical gates, we now consider imperfections in the initial state used to prepare the full cluster state. We represent these imperfections as random Gaussian displacements  with a covariance matrix $\Sigma_0$. The joint state of the optical modes leaving the sources is then given by
\begin{equation}
    \begin{aligned}
        \rho_0 &= \mathcal{G}[\Sigma_0,0] \left( \bigotimes_{v\in V} | +_v \rangle \langle +_v | \right) \\
        &= \frac{1}{(2\pi)^n \sqrt{\det \Sigma_0}} \int d^{2n} \xi \, \exp \left( -\frac{1}{2} \xi^T \Sigma_0^{-1} \xi \right) D(\xi) \left( \bigotimes_{v\in V} | +_v \rangle \langle +_v | \right) D^\dagger(\xi),
    \end{aligned}
\end{equation}
where $\mathcal{G}[\Sigma,0]$ denotes the random Gaussian displacement channel with covariance matrix $\Sigma$ and zero mean. Here $n=|V|$ is the number of optical modes, $r =(x_1,\dots,x_n,p_1,\dots,p_n)^T$ is the vector of quadrature operators, and $\xi = (\xi_{x_1}, \dots, \xi_{x_n},\xi_{p_1},\dots ,\xi_{p_n})^T$ is the corresponding displacement vector. $\Sigma_0$ describes the noise of the initial, unentangled optical modes.
The displacement operator is $D(\xi) = \exp (-i\xi^T \Omega r)$, so that $D^\dagger(\xi)\, r\, D(\xi) = r + \xi$. Here
\begin{equation}
    \Omega = \begin{pmatrix} 0 & \boldsymbol{1}_n \\ -\boldsymbol{1}_n & 0 \end{pmatrix}
\end{equation}
is the symplectic form, with $[r_j, r_k] = i\Omega_{jk}$. The covariance matrix $\Sigma_0$ is, up to a reordering of the quadratures, a direct sum of the single-mode matrices $\Sigma_{\text{gkp}}$ and $\Sigma_p$ from Sec.~\ref{sec:noise_model}, depending on which state was generated in each source.

In our model, the sources emit the GKP state $|0\rangle$ of Eq.~\eqref{eq:gkp_delta}, and a phase shift $R(\pi/2)$ turns it into $|+\rangle$ before the entangling gates. This rotation leaves the isotropic covariance $\Sigma_{\text{gkp}}$ unchanged and adds the isotropic error $\Sigma_R=\sigma_R^2\boldsymbol{1}$ derived above. We include it in $\Sigma_0$, so that a GKP mode enters the entangling stage with covariance $\Sigma_{\text{gkp}}+\sigma_R^2\boldsymbol{1}$.

\subsection {Combined noise from preparation, building the cluster state, and measurements imperfections}

Having characterized the noise associated with individual optical operations, we now combine state-preparation, gate, and measurement errors to determine the effective noise affecting the cluster-state measurements. We first propagate the Gaussian displacement errors through the entangling circuit and calculate their accumulated covariance matrix. We then use the variance along each measured quadrature to determine the corresponding GKP measurement-error probability.

To prepare the cluster state on a graph $G$, we apply a noisy controlled-phase gate $CZ_{i,j}$ along each edge $(i,j) \in E$. By propagating the noise introduced by these gates through the entangling circuit, we can express the resulting state as an ideal cluster state followed by an effective Gaussian noise channel:
\begin{equation}
    \rho_{G} = \mathcal{G}[\Sigma_{G}, 0] \Big( U_{E} \bigotimes_{v\in V} |+_v\rangle\langle +_v| \, U^\dagger_{E} \Big), \qquad U_E=\prod_{(i,j)\in E} CZ_{i,j} .
\end{equation}
$\rho_G$ is the effective state seen by the homodyne detectors, since $\Sigma_G$ also includes the measurement noise introduced below. It also includes the preparation noise $\Sigma_0$ of Eq.~(A28), propagated through the entangling gates, so the noise of $\rho_0$ is not applied a second time. The total noise covariance $\Sigma_G$ is found by repeatedly applying the identity
\begin{equation}
    \mathcal{G}[\Sigma_U,0]\Big( U \mathcal{G}[\Sigma,0](\rho) U^\dagger \Big) = \mathcal{G}[T_U \Sigma T_U^T+\Sigma_U,0](U \rho U^\dagger),
    \label{eq:A31}
\end{equation}
where $T_U$ is the characteristic matrix of the ideal unitary $U$, defined by $U^\dagger r U = T_U r$, and $\Sigma_U$ is the covariance matrix of the noise introduced by the gate.
Equation \eqref{eq:A31} describes how the accumulated noise is transformed by the ideal operation and combined with the noise introduced by that operation ~\cite{RevModPhys.84.621}.

Since all CZ gates commute, the characteristic ideal transformation matrix $U_E$ does not depend on the order in which the gates are applied. Its characteristic matrix is therefore determined solely by the graph adjacency matrix $A_G$,
\begin{equation}
    T_E = \prod_{(i,j)\in E} T_{CZ_{i,j}} = \begin{pmatrix} \boldsymbol{1} & 0 \\ A_G & \boldsymbol{1} \end{pmatrix},
\end{equation}
The accumulated noise, however, depends on the gate ordering since errors introduced by one gate propagate through subsequent gates. 
Starting from the preparation error matrix $\Sigma_0$, the covariance after the entangling stage is
\begin{equation}
    \begin{aligned}
        \Sigma_{0,E} &= T_{E} \Sigma_0 T_{E}^T + \tilde{\Sigma}_{E}, \\
        \tilde{\Sigma}_{E} &= \sum_{e\in E} T_{>e}\, \Sigma^{(e)}_{CZ}\, T_{>e}^T, \qquad
        T_{>e} = \begin{pmatrix} \boldsymbol{1} & 0 \\ A_{>e} & \boldsymbol{1} \end{pmatrix}. \label{eq:CS_characteristic}
    \end{aligned}
\end{equation}
Here $\Sigma^{(e)}_{CZ}$ is the noise covariance matrix of the gate on edge $e=(i,j)$. It contains the two covariance blocks $\Sigma_{CZ}$ acting on the quadrature pairs $(x_i,p_j)$ and $(x_j,p_i)$, with all other entries set to zero.  
The matrix $A_{>e}$ is the adjacency matrix, describing  the edges whose gates are applied after the gate on $e$, so $T_{>e}$ propagates that error through all subsequent gates. Unlike the ideal transformation $T_E$, the sum $\tilde{\Sigma}_{E}$ depends on the order in which gates are applied. This is because a gate $CZ_{v,w}$ adds $x_w$ to $p_v$, so it copies into $p_v$ every position error that earlier gates on mode $w$ have left on $x_w$. Because of this error propagation, and because the CZ noise already correlates two modes, the total covariance matrix $\tilde{\Sigma}_{E}$ cannot be expressed as a direct sum of independent single-mode covariances.

Despite these correlations, the diagonal elements of $\Sigma_{0,E}$, which determine the noise variance of each quadrature, can be obtained analytically. This simplification follows from the fact that CZ gates leave the position quadratures unchanged. 
Assuming an initial isotropic covariance $\sigma_P^2 I$ for each mode, a gate-noise variance $\sigma_{CZ}^2$, and denoting by $\deg(v)$ the number of neighbors of mode $v$, we obtain
\begin{equation}
    \begin{aligned}
        \left(\Sigma_{0,E}\right)_{x_v x_v} &= \sigma_P^2 + \deg(v)\, \sigma_{CZ}^2 , \\
        \left(\Sigma_{0,E}\right)_{p_v p_v} &= \left(1+\deg(v)\right) \sigma_P^2 + \left(\tfrac{4}{3}\deg(v) + n_v\right) \sigma_{CZ}^2 ,
    \end{aligned}\label{eq:mode_variances}
\end{equation}
and $\left(\Sigma_{0,E}\right)_{x_v p_v}=0$. 
The momentum variance contains contributions from the initial noise of mode $v$, the position noise of its neighbors, and noise introduced by the entangling gates. Each gate involving $v$ contributes $\sigma_{CZ}^2$ to its position variance and $4\sigma_{CZ}^2/3$ to its momentum variance. Additional momentum noise arises from errors introduced by earlier gates acting on neighboring modes. The number of these contributions is counted by
\begin{equation}
    \begin{aligned}
        n_v = \sum_{w\in \mathrm{nbh}(v)} \big|\{\, & u\in \mathrm{nbh}(w)\setminus\{v\} \,: \\
        & CZ_{w,u} \text{ acts before } CZ_{v,w} \,\}\big| ,
    \end{aligned}
\end{equation}
i.e., the number of gates on a neighbor $w$ that act before the gate joining $w$ to $v$. The correlated part of $\Sigma_{CZ}$ does not contribute to these diagonal elements, since it could reach the momentum $p_v$ only if the gate on the same edge acted a second time.

In a physical device, the CZ gates are applied in rounds, and each mode takes part in at most one gate per round. The RHG graph is bipartite with a maximum degree four, so four rounds suffice. Take a bulk mode $v$ such that $v$ and all its neighbors have degree four, and let each of them take part in one gate in every round. If $CZ_{v,w}$ acts in round $r$, the three other gates on $w$ occupy the other three rounds, and $r-1$ of them act earlier. Summing over the four edges of $v$ gives $n_v=0+1+2+3=6$ for any such schedule. For a random gate order, $n_v$ instead varies between $0$ and $12$ around the same mean, and the per-mode variances fluctuate accordingly. For a four-round schedule, modes near the lattice boundary have fewer neighbors and therefore smaller variances than the bulk modes.

Finally, the covariance is modified by errors due to imperfect homodyne measurement as
\begin{equation}
    \begin{aligned}
        \Sigma_{0,E} \rightarrow \Sigma_G= \Sigma_{0,E} + \sigma_m^2 \boldsymbol{1}. \label{eq:Sigma_final}
    \end{aligned}
\end{equation}
Here, we model measurement noise as an independent isotropic displacement on every quadrature. 
With all elementary variances equal to $\sigma_0^2$, the GKP preparation and phase shift give $\sigma_P^2=2\sigma_0^2$, and Eqs.~\eqref{eq:mode_variances} and \eqref{eq:Sigma_final} give for a bulk mode with a four-round schedule
\begin{equation}
    \left(\Sigma_{G}\right)_{x_v x_v} = 7\,\sigma_0^2 , \qquad
    \left(\Sigma_{G}\right)_{p_v p_v} = \tfrac{67}{3}\,\sigma_0^2 \approx 22.3\,\sigma_0^2 . \label{eq:bulk_variances}
\end{equation}
 The effective noise thus depends on the measurement basis.
An $X$ measurement probes the $p$ quadrature and therefore sees the largest noise, $\sigma_{\mathrm{eff}}\approx4.7\,\sigma_0$. The $Z$ measurement  reads the $x$ quadrature and experiences the smallest noise $\sigma_{\mathrm{eff}}\approx2.6\,\sigma_0$. A $Y$ measurement probes the rotated quadrature $u_{\pi/4}=(x+p)/\sqrt{2}$, with a variance $\tfrac{44}{3}\sigma_0^2$ corresponding to $\sigma_{\mathrm{eff}}\approx3.8\,\sigma_0$.

Having combined the contributions from state preparation, optical gates, and homodyne detection, we now relate the accumulated Gaussian displacement noise to the probability of a GKP measurement error. 
A measurement in the basis set by $\theta$ reads the quadrature $u_\theta=\cos(\theta)\,x+\sin(\theta)\,p$, with $\theta=\pi/2$, $\pi/4$, and $0$ for $X$, $Y$, and $Z$, respectively [Eq.~\eqref{eq:pauli_errors}]. For an ideal square-lattice GKP state, the outcome is decoded by assigning it to the nearest peak along $u_\theta$. Neighboring peaks of opposite logical value are separated by $\ell_\theta$, with $\ell_0=\ell_{\pi/2}=\sqrt{\pi}$ and $\ell_{\pi/4}=\sqrt{\pi/2}$. A logical error occurs when the displacement shifts the outcome into a region associated with the opposite logical value. For a shift $\xi$ along $u_\theta$, this happens when $|\xi - 2m\ell_\theta| > \ell_\theta/2$ for every integer $m$, i.e., when $\xi$ lies closer to an odd multiple of $\ell_\theta$ than to an even one.

Denoting by $\sigma^2=\vec{v}_\theta^T\Sigma_{G,v}\vec{v}_\theta$ the total noise variance along the measured quadrature, including preparation, gate, and measurement noise, and assuming zero-mean Gaussian displacement noise, the error probability is obtained by integrating the Gaussian distribution over the intervals corresponding to incorrect decoding:
\begin{equation}
    \begin{aligned}
        p_{\text{err}}(\sigma^2) = \frac{1}{\sqrt{2\pi \sigma^2}} \sum_{n\in \mathbb{Z}} \int_{(2n+1/2){\ell_\theta}}^{(2n+3/2){\ell_\theta}}\exp \left(  -\frac{\xi^2}{2\sigma^2}\right)d\xi, \label{eq:p_err}
    \end{aligned}
\end{equation}
which is Eq.~\eqref{eq:p_theta} of the main text.

In the next section, we present an example analysis of $p_{\text{err}}$ for an RHG lattice macronode. For simplicity, we assume that the displacement variances of all optical elements and the measurement are equal to $\sigma_0^2$. Even for this simple circuit, we observe that the scaling of the bit-flip error probability varies between modes and depends on the choice of measurement basis.

\section{Macronode RHG lattice cluster state}\label{app:macronodes}

In this Appendix, we extend the Gaussian noise model developed in App.~\ref{app:noise_model} to photonic architectures based on macronodes. Macronodes provide redundancy against probabilistic GKP state-preparation failures by replacing each node of the RHG lattice with multiple optical modes. We examine how different beam-splitter configurations used to construct these macronodes affect the Gaussian displacement noise. By comparing the resulting quadrature variances and GKP measurement-error probabilities, we assess the sensitivity of the physical noise to the choice of optical circuit. Our analysis focuses on noise accumulation {\it before} satellite-mode measurements.

\subsection{Macronode construction of the RHG cluster state}

\begin{figure*}[t]
\centering
\includegraphics[width=\textwidth]{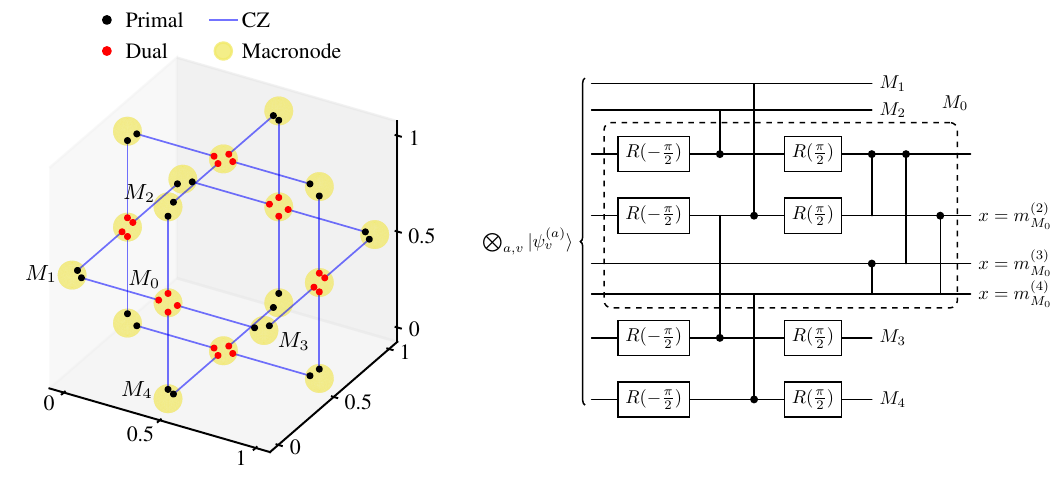}
\caption{(Left) Schematic of an RHG lattice unit cell constructed from macronodes (yellow spheres). Black and red dots represent primal and dual qubits, respectively. Blue lines represent entanglement between macronodes. (Right) Optical circuit representation of a single macronode $M_0$ (dashed box) on an RHG lattice, connected to modes in four neighboring macronodes. The index $a$ labels a mode within a macronode, and $v$ represents a node of the original RHG graph. The state $|\psi_v^{(a)}\rangle$ can be either a GKP state or a squeezed vacuum state. The three measurement outcomes, $m_{M_0}^{(2)}$, $m_{M_0}^{(3)}$, and $m_{M_0}^{(4)}$, correspond to measurements of the three satellite modes of $M_0$. Its central mode remains unmeasured.
}
\label{fig:macronode_lattice}\label{fig:macronode_circ}
\end{figure*}

To mitigate state-preparation failures and the resulting swap-out errors with a GKP state replaced by a Gaussian state, 
photonic MBQC architectures employ so-called {\it macronodes}, in which each node of the target graph state is represented by several optical modes. Here, instead of assigning a single mode of light per node, one uses $n$ modes, where $n$ is the number of edges connected to that node. Each macronode consists of one central mode and $n-1$ satellite modes, as illustrated in Fig.~\ref{fig:macronode_lattice}. 
The modes are entangled within each macronode, while connections between macronodes reproduce the connectivity of the target graph. The satellite modes are all measured, leaving an effective state on the central mode, up to measurement-dependent corrections.
As shown in Ref. \cite{PRXQuantum.2.040353}, this procedure guarantees that, if at least one of the modes in a macronode is a GKP state, the state of the central mode after measuring the satellite modes encodes a useful qubit. This procedure, with node redundancy, dramatically reduces the effective swap-out probability of the circuit.

Several optical circuits can be used to entangle the modes within a macronode, raising the question of how their different configurations affect the accumulated noise, assuming the noise model from App.~\ref{app:noise_model}. In Ref. \cite{PhysRevLett.134.100602}, the authors describe four such constructions using linear optics. 
Before comparing different types of macronodes, we focus on the macronode construction of Ref.~\cite{PRXQuantum.2.040353}. Since we are working with the RHG lattice, each macronode contains four optical modes, comprising one central mode and  three satellite modes. 
The corresponding entangling circuit and satellite-mode measurements are illustrated in Fig.~\ref{fig:macronode_circ}.

Following Gaussian Boson Sampling (GBS) \cite{PhysRevLett.119.170501}, each optical mode is injected with an input state, either a GKP state, $|\psi_{v}^{(a)}\rangle = |\mu_{\text{gkp}}^\Delta\rangle$, or a momentum-squeezed vacuum state, $|0\rangle_p$, depending on the swap-out probability in Eq.~\eqref{eq:p_GKP}. 
The modes are then entangled within each macronode, and neighboring macronodes are connected through beam splitters to reproduce the connectivity of the RHG lattice. Assuming ideal gates, the resulting state can be written as
\begin{equation}
    \begin{aligned}
        |\psi_{G,m}\rangle &= \prod_v \hat{X}_v^{(2)} \hat{X}_v^{(3)} \hat{X}_v^{(4)} \prod_{(a,b)} \hat{B}_{a,b} \prod_{\langle v,w \rangle} \hat{B}'_{v,w} \bigotimes_{a,v} |\psi_v^{(a)}\rangle,
        \label{eq:macronode_CS}
    \end{aligned}
\end{equation}
where $a\in\{1,2,3,4\}$ indexes modes in a macronode, and $v$ labels the RHG lattice macronodes. Here, $\hat B_{a,b}$ denotes a beam splitter operator acting on two modes within a macronode, while $\hat B'_{v,w}$ denotes the phase-shift dressed beam splitter connecting modes of neighboring macronodes, as defined below. The operators $\hat X_v^{(2)},\hat X_v^{(3)}$, and $\hat X_v^{(4)}$ represent measurements of the three satellite modes of macronode $v$. The product over pairs $(a,b)$ is taken over pairs of modes within a single macronode as shown in Fig.~\ref{fig:macronode_circ}, while the product over $\langle v,w\rangle$ describes the connections between neighboring macronodes. The inter-macronode beam splitter is additionally supplemented by phase-shift operators
\begin{equation}
    \begin{aligned}
        \hat{B}'_{v,w} &= \hat{R}(-\pi/2)_w \hat{B}_{v,w} \hat{R}(\pi/2)_w .
    \end{aligned}
\end{equation}
The phase-shift dressed beam splitter is still a passive optical transformation, and it is not itself a controlled-phase gate, CZ. Instead, the controlled-phase couplings of the RHG cluster state emerge only after the satellite modes are measured, up to measurement-dependent displacements, phase shifts, and single-mode squeezing ~\cite{PRXQuantum.2.040353}.

\subsection{Gaussian noise}

We now examine how the macronode construction modifies the propagation of Gaussian displacement noise. Following the approach developed in App.~\ref{app:noise_model}, we characterize the optical circuit by its overall ideal transformation matrix  $T_{G,m}$ on $|\psi_{G,m}\rangle$, and the accumulated noise covariance matrix $\widetilde{\Sigma}_{G,m}$:
\begin{equation}
    \begin{aligned}
        T_{G,m} &= \prod_{(a,b)} T_{B_{a,b}} \prod_{\langle v ,w \rangle} T_{B'_{v,w}}, \\
        \tilde{\Sigma}_{G,m} &= {\tilde{\Sigma}_{B} + \tilde{\Sigma}_R}, \label{eq:CS_characteristic_macronode}
    \end{aligned}
\end{equation}
where $\tilde{\Sigma}_{B}$ and $\tilde{\Sigma}_{R}$ collect the propagated errors of the beam splitters and the phase shifts. Since a beam splitter is a passive optical transformation, its characteristic matrix is orthogonal. Following the argument developed for phase shifts in App.~\ref{app:noise_model}, the resulting displacement noise is isotropic, with a covariance matrix
 $\Sigma_B=\sigma_B^2\boldsymbol{1}$
on each of the two modes. Using the convention 
$x_v\rightarrow(x_v+x_w)/\sqrt{2}$, $x_w\rightarrow(x_w-x_v)/\sqrt{2}$ for $\hat{B}_{v,w}$, with analogous transformations for the momentum quadratures, the characteristic matrix of the phase-shift-dressed beam splitter takes the form
\begin{equation}
    \begin{aligned}
        T_{B'} &= \frac{1}{\sqrt{2}} \begin{pmatrix}
            1 & 0 & 0 & {-1} \\
            0 & 1 & {-1} & 0 \\
            0 & 1 & 1 & 0 \\
            1 & 0 & 0 & 1
        \end{pmatrix}.
    \end{aligned}
\end{equation}
Its lower-left block has the structure of the controlled-phase coupling $T_{CZ}$ of App.~\ref{app:noise_model}. The upper-right block, absent from a controlled-phase gate, keeps $T_{B'}$ orthogonal and symplectic. After measuring the satellite modes, and assuming ideal optical gates, this procedure is equivalent to preparing the RHG cluster state, up to measurement-dependent phase shifts and single-mode squeezing operations, as demonstrated in \cite{PRXQuantum.2.040353}. 

\begin{figure*}[t]
    \centering
    \includegraphics[width=1.0\textwidth]{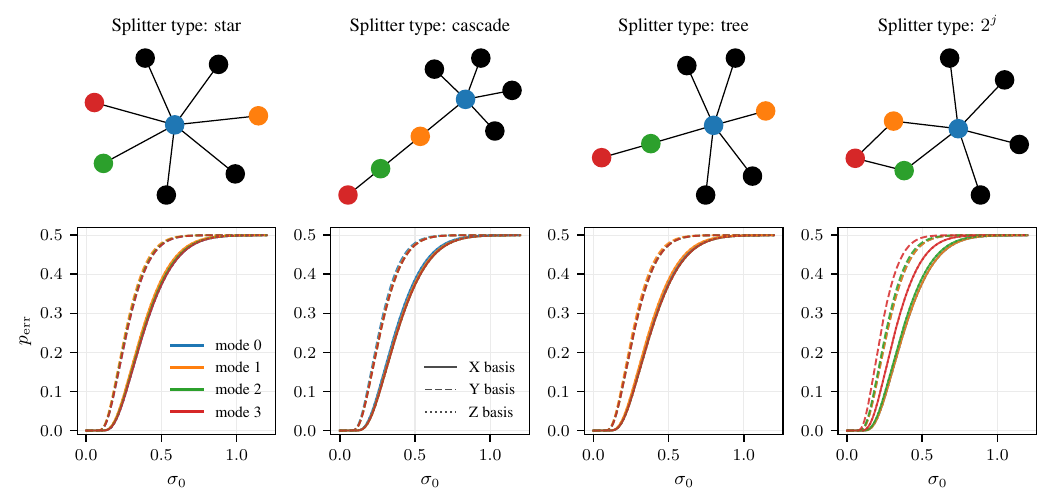}
    \caption{Measurement error probabilities of the modes of a single macronode for four macronode configurations. The upper row displays four different graphs of the resource state, where colored nodes represent the central (blue) and satellite (other) modes of a single macronode. Black nodes represent central nodes of other macronodes. 
    The lower row presents the measurement error probabilities as a function of the physical noise parameter $\sigma_0$ for each optical mode;
    colors match graph colors. Here, the $X$ and $Z$ curves for error probabilities coincide.}
    \label{fig:splitter_types}
\end{figure*}
\subsection{Comparison of macronode configurations}

We now use the noise model developed in App.~\ref{app:noise_model} to analyze the distribution of measurement-error probabilities across different macronodes.

In Fig.~\ref{fig:splitter_types}, we compare the 
measurement error probabilities for four macronode configurations, each containing $n=4$ optical modes.
We consider a simplified scenario in which the central macronode is connected to single modes rather than to other macronodes. 
Noise introduced by each optical element is propagated through all subsequent operations in the order of the edges in each graph. Since beam splitters and phase shifts are passive transformations and the noise introduced by each element is assumed to be isotropic,  the accumulated noise covariance of each mode also remains isotropic.
As a result, the $X$ and $Z$ error probabilities are identical, and the $Y$-measurement error probability is larger only because of the narrower GKP decoding interval. 

The beam splitters redistribute the accumulated noise among the optical modes without amplifying its total variance. As a result, the four configurations give similar per-mode variances, ranging between $4.1\,\sigma_0^2$ and $5.9\,\sigma_0^2$. The star configuration produces the lowest central-mode variance ($4.10\,\sigma_0^2$), and the cascade configuration produces the highest ($4.41\,\sigma_0^2$). In the $2^j$ configuration, one satellite mode is markedly noisier ($5.91\,\sigma_0^2$). 
Therefore, within this element-noise model, the choice of macronode configurations has only a modest effect on the measurement error probabilities. 
A complete comparison of the configurations would also need to account for the measurement of the satellite modes and their effects on the effective noise of the remaining central mode. This task is left for future work.

\section{Table of symbols}\label{app:notation}

Table~\ref{tab:notation} collects the recurring symbols, defined in the paper, grouped by the sections that introduce them. Symbols confined to a single derivation, in particular the per-element covariance matrices of Apps.~\ref{app:noise_model}--\ref{app:macronodes}, are defined where they appear.

\begingroup
\squeezetable
\begin{table}[!ht]
\caption{Recurring symbols used throughout the paper, grouped by the sections that introduce them.}
\label{tab:notation}
\begin{ruledtabular}
\begin{tabular}{lp{0.27\textwidth}lp{0.27\textwidth}}
Symbol & Meaning & Symbol & Meaning \\
\hline
\multicolumn{2}{l}{\emph{Cluster state and MBQC (Secs.~\ref{sec:MBQC},~\ref{sec:mbqc_model})}} &
\multicolumn{2}{l}{\emph{Topological code and distances (Secs.~\ref{sec:error_correction},~\ref{sec:theory_fidelity})}} \\
$G=(V,E)$ & cluster-state graph: qubit set $V$, edge set $E$ &
$\bar{X},\bar{Z},\bar{H},\dots$ & bars denote logical operators and gates; physical operators carry no bar \\
$I$, $B$, $O$ & input, bulk, and output subsets of $V$; $O^c$: all measured qubits &
$A_v$, $B_f$; $\partial$, $\delta$ & vertex and face stabilizers; cellular boundary and coboundary maps \\
$K_v$ & cluster stabilizer $X_v\prod_{w\in\text{nbh}(v)}Z_w$ &
$H_k(M;\mathbb{Z}_2)$, $b_k$ & $\mathbb{Z}_2$ homology group and Betti number of the manifold $M$ \\
$M$, $\lambda(v)$ & measurement pattern; basis in which qubit $v$ is measured &
$d$ & transverse lattice size, $s_1=s_2=d$ (not the code distance) \\
$U_g$, $U_\Sigma$ & compiled logical gate; Pauli byproduct operator &
$p_{\mathrm{th}}$ & threshold per-measurement error rate \\
$(s_1,s_2,s_3)$ & RHG unit cells in the three directions; the third ($z$) is simulated time &
$s_{\mathrm{intra}}$ & intra-pair tube separation, $\lfloor s_2/3\rfloor$ \\
primal/dual; $V$/$F$ & the two interpenetrating sublattices; the corresponding (vertex-/face-type) encoding labels &
{$c_b$} & {the CNOT braid's extra exposed volume, Eq.~\eqref{eq:cnot_scaling}} \\
$N$ & number of logical qubits in the register &
$d_{\bar{X}}$, $d_{\bar{Z}}$ & per-sector distances: {$s_{\mathrm{intra}}$}; single-tube perimeter ($=4$) \\
$L$ & $z$-layers between input and output planes ($L_<$, $L_>$: below/above the Hadamard crossing) &
 & \\
\multicolumn{2}{l}{\emph{Photonic noise model (Sec.~\ref{sec:noise_model}, App.~\ref{app:noise_model})}} &
\multicolumn{2}{l}{\emph{Gate constructions and benchmarks (Secs.~\ref{sec:mbqc_model}--\ref{sec:results})}} \\
$\Delta$ & GKP squeezing parameter of the approximate state $\ket{\mu_{\text{gkp}}^\Delta}$ &
$W$; core & dislocation cut membrane; {its bounding edge, the core line} \\
$\mathcal{G}[\Sigma,0]$ & Gaussian displacement channel of covariance $\Sigma$ and zero mean &
{$\delta$} & {clearance of the CNOT braid's dual ring from the primal holes} \\
$\Sigma_G$, $\Sigma_v$ & accumulated preparation covariance; reduced per-qubit covariance &
$j$, $I/R$ & computational rebit and shared ancillary rebit of the rebit encoding \\
$\sigma_m$ & homodyne-detector noise standard deviation &
$q^\star$ & punctual qubit of state injection \\
$\sigma_0$ & noise parameter, the common per-element displacement noise (squeezing plus loss) &
$\ket{\bar{A}}$, $p_A$ & magic state $(\ket{\bar{0}}+e^{i\pi/4}\ket{\bar{1}})/\sqrt{2}$; injected-state error rate \\
$\sigma_{\mathrm{eff}}$ & accumulated noise at a measurement, {${\approx}4.7\,\sigma_0$ (bulk $X$), $2.6\,\sigma_0$ (bulk $Z$)} &
$\Lambda_G$ & depth of gate $G$ in layers: {$\Lambda_H=4$ ($5$ at $d=12$); $\Lambda_S$ and $\Lambda_{\mathrm{CNOT}}$ grow with the qubit separation} \\
$e_{v,X}$, $e_{v,Y}$, $e_{v,Z}$; $p$ & Pauli flip rates of qubit $v$; generic small per-measurement rate &
 & \\
$p_{\mathrm{fail}}$, $n$ & single-GBS failure probability; multiplexed candidate states ($n=4$) &
$P^{g}_{\text{sector}}$; {$A$, $B$}, $c_b$ & per-readout-sector logical-error budget of gate $g$; its $\mathcal{O}(1)$ path-counting prefactors \\
$\kappa$, $\Delta t$ & photon-loss rate and element operation time, $\sigma^2=\kappa\Delta t$ &
$\varepsilon$ & logical error probability, $1-(\text{success fraction})$ \\
$s\,[\mathrm{dB}]$ & squeezing in decibels, Eq.~\eqref{eq:dB_convention} &
$\sigma_0^{\mathrm{th}}$, $\sigma_0^{\mathrm{th,bulk}}$ & fitted operational and bulk (perfect-boundary) thresholds \\
$p_{v,\mathrm{err}}(\theta)$ & GKP bin-flip probability along the $\theta$-quadrature, Eq.~\eqref{eq:p_theta} &
$x$; $B$, $a$ & scaling variable $(\sigma_0-\sigma_0^{\mathrm{th}})\,s_{\mathrm{intra}}$; sub-threshold fit constants \\
\end{tabular}
\end{ruledtabular}
\end{table}
\endgroup

\twocolumngrid

\bibliography{bib}
\end{document}